\documentclass[12 pt]{article}
\pdfoutput=1 
\usepackage{mathrsfs}
\usepackage{jheppub}
\usepackage{mathtools,leftindex,tensor}
\usepackage[version=4]{mhchem}
\usepackage{amssymb}
\usepackage[labelfont=bf]{caption}
\usepackage{dsfont}
\usepackage{tikz}
\usepackage{amsmath}
\usepackage{tikz}
\definecolor{TypeZeroAChartRule}{gray}{0.74}
\definecolor{TypeZeroAChartBand}{gray}{0.93}
\definecolor{TypeZeroAChartHard}{gray}{0.89}

\tikzset{
  type0a chart drawing/.style={x=1pt,y=1pt,scale=.77,transform shape,
    draw=black,line width=.85pt,line cap=round,line join=round},
  type0a chart vertex/.style={inner sep=0pt,minimum size=18pt,
    line width=.9pt,text=black,font=\normalsize},
  type0a chart regular/.style={type0a chart vertex,circle,draw=black,fill=white},
  type0a chart hard/.style={type0a chart vertex,rectangle,draw=black,fill=TypeZeroAChartHard},
  type0a chart leg/.style={inner sep=1.55pt,outer sep=0pt,text=black,font=\normalsize}
}
\newcommand{\TypeZeroARegularVertex}[4]{\node[type0a chart regular] (#1) at (#2,#3) {$#4$};}
\newcommand{\TypeZeroAHardVertex}[4]{\node[type0a chart hard] (#1) at (#2,#3) {$#4$};}
\newcommand{\TypeZeroAMarkedLeg}[4]{%
  \node[type0a chart leg] (#1#4) at (#2,#3) {$#4$};%
  \draw (#1)--(#1#4);%
}
\newcommand{\TypeZeroAStableGraph}[1]{%
  \begin{tikzpicture}[type0a chart drawing]
    \path[use as bounding box] (-64,-21) rectangle (64,21);
    #1
  \end{tikzpicture}%
}

\newlength{\TypeZeroAGraphWidth}
\newlength{\TypeZeroARowHeight}
\newsavebox{\TypeZeroAGraphBox}
\newsavebox{\TypeZeroAWeightBox}
\newcommand{\TypeZeroAChartRule}{%
  \nointerlineskip{\color{TypeZeroAChartRule}\hrule height .4pt}\nointerlineskip
}
\newcommand{\TypeZeroAChartHeader}{%
  \par\nointerlineskip\hrule height .65pt\nointerlineskip
  \hbox to \linewidth{%
    \small\bfseries
    \vbox to 19pt{\vfil\hbox to \TypeZeroAGraphWidth{\hfil Stable graph\hfil}\vfil}%
    \vbox to 19pt{\vfil
      \hbox to \dimexpr\linewidth-\TypeZeroAGraphWidth\relax{\hfil Contribution to the differential coefficient\hfil}%
    \vfil}%
  }%
  \TypeZeroAChartRule
}
\newcommand{\TypeZeroAChartGroup}[3]{%
  \nointerlineskip
  \hbox to \linewidth{%
    \rlap{\color{TypeZeroAChartBand}\rule{\linewidth}{18pt}}%
    \vbox to 18pt{\vfil
      \hbox to \linewidth{\kern7pt\strut $#1$\enspace
        {\small\bfseries #2}\hfil{\footnotesize #3}\kern7pt}%
    \vfil}%
  }%
  \TypeZeroAChartRule
}
\newcommand{\TypeZeroAChartRow}[3][37pt]{%
  \nointerlineskip
  \sbox{\TypeZeroAGraphBox}{#2}%
  \sbox{\TypeZeroAWeightBox}{$\displaystyle #3$}%
  \setlength{\TypeZeroARowHeight}{#1}%
  \ifdim\dimexpr\ht\TypeZeroAWeightBox+\dp\TypeZeroAWeightBox+6pt\relax>\TypeZeroARowHeight
    \setlength{\TypeZeroARowHeight}{\dimexpr\ht\TypeZeroAWeightBox+\dp\TypeZeroAWeightBox+6pt\relax}%
  \fi
  \hbox to \linewidth{%
    \vbox to \TypeZeroARowHeight{\vfil\hbox to \TypeZeroAGraphWidth{\hfil\usebox{\TypeZeroAGraphBox}\hfil}\vfil}%
    {\color{TypeZeroAChartRule}\vrule width .4pt height \TypeZeroARowHeight depth 0pt}%
    \vbox to \TypeZeroARowHeight{\vfil
      \hbox to \dimexpr\linewidth-\TypeZeroAGraphWidth-.4pt\relax{\hfil\usebox{\TypeZeroAWeightBox}\hfil}%
    \vfil}%
  }%
  \TypeZeroAChartRule
}
\newcommand{\TypeZeroAChartKey}{%
  {\small\noindent
    \tikz[baseline=-.6ex]{\node[type0a chart regular,minimum size=7pt] {}; }\enspace
    Regular branch point \(\mathbfcal{R}\)\quad
    \tikz[baseline=-.6ex]{\node[type0a chart hard,minimum size=7pt] {}; }\enspace
    Hard edge \(\mathbfcal{H}\)\quad
    Vertex number \(=\) genus\par}%
  \vspace{4pt}%
}
\newcommand{\TypeZeroAChartNote}[1]{%
  \vspace{4pt}{\footnotesize\raggedright #1\par}%
}

\newcommand{\TypeZeroASphereChart}{%
\begin{table}[!tbp]
\centering\small
\begin{minipage}{\linewidth}
\TypeZeroAChartKey
\TypeZeroAChartHeader
\TypeZeroAChartGroup{\omega^A_{0,3}}{Sphere three-point}{\eqref{eq:w03}}
\TypeZeroAChartRow[35pt]{\TypeZeroAStableGraph{%
  \TypeZeroARegularVertex{a}{0}{0}{0}
  \TypeZeroAMarkedLeg{a}{24}{14}{1}
  \TypeZeroAMarkedLeg{a}{-29}{0}{2}
  \TypeZeroAMarkedLeg{a}{24}{-14}{3}
}}{-\frac{1}{\mathcal{C}}\sum_{a\in\mathbfcal{R}} F_L(a)}

\TypeZeroAChartGroup{\omega^A_{0,4}}{Sphere four-point}{\eqref{eq:w04}}
\TypeZeroAChartRow[35pt]{\TypeZeroAStableGraph{%
  \TypeZeroARegularVertex{a}{0}{0}{0}
  \TypeZeroAMarkedLeg{a}{-25}{14}{1}
  \TypeZeroAMarkedLeg{a}{-25}{-14}{2}
  \TypeZeroAMarkedLeg{a}{25}{14}{3}
  \TypeZeroAMarkedLeg{a}{25}{-14}{4}
}}{\frac{1}{\mathcal{C}^2}\sum_{a\in\mathbfcal{R}}F_L(a)\left[1+3\sum_{i\in L} f_i(a)\right]}
\TypeZeroAChartRow{\TypeZeroAStableGraph{%
  \TypeZeroARegularVertex{a}{-19}{0}{0}
  \TypeZeroARegularVertex{c}{19}{0}{0}
  \draw (a)--(c);
  \TypeZeroAMarkedLeg{a}{-45}{13}{1}
  \TypeZeroAMarkedLeg{a}{-45}{-13}{2}
  \TypeZeroAMarkedLeg{c}{45}{13}{3}
  \TypeZeroAMarkedLeg{c}{45}{-13}{4}
}}{\frac{1}{\mathcal{C}^2}\sum_{\substack{I\sqcup J=L\; (2\mid 2)\\ 1\in I}}
      \sum_{\substack{a,c\in\mathbfcal{R}\\a\ne c}}
      \frac{F_I(a)F_J(c)}{(a-c)^2}}

\TypeZeroAChartGroup{\omega^A_{0,5}}{Sphere five-point}{\eqref{eq:omega5}--\eqref{eq:W5}}
\TypeZeroAChartRow[37pt]{\TypeZeroAStableGraph{%
  \TypeZeroARegularVertex{a}{0}{-2}{0}
  \TypeZeroAMarkedLeg{a}{0}{18}{0}
  \TypeZeroAMarkedLeg{a}{-27}{9}{1}
  \TypeZeroAMarkedLeg{a}{-24}{-15}{2}
  \TypeZeroAMarkedLeg{a}{24}{-15}{3}
  \TypeZeroAMarkedLeg{a}{27}{9}{4}
}}{-\frac{1}{\mathcal{C}^3}\sum_{a\in\mathbfcal{R}}F_L(a)\biggl[\frac{7}{3}
      +9\sum_{i\in L}f_i(a)+15\sum_{i\in L}f_i(a)^2
      +18\sum_{i<j} f_i(a)f_j(a)\biggr]}
\TypeZeroAChartRow[39pt]{\TypeZeroAStableGraph{%
  \TypeZeroARegularVertex{a}{-20}{0}{0}
  \TypeZeroARegularVertex{c}{20}{0}{0}
  \draw (a)--(c);
  \TypeZeroAMarkedLeg{a}{-45}{13}{0}
  \TypeZeroAMarkedLeg{a}{-45}{-13}{1}
  \TypeZeroAMarkedLeg{c}{42}{14}{2}
  \TypeZeroAMarkedLeg{c}{49}{0}{3}
  \TypeZeroAMarkedLeg{c}{42}{-14}{4}
}}{-\frac{1}{\mathcal{C}^3}\sum_{\substack{I\subset L\\ |I|=2}}
      \sum_{\substack{a,c\in\mathbfcal{R}\\a\ne c}} F_I(a)F_{I^c}(c)
      \left[\frac{1+3\sum_{j\in I^c}f_j(c)}{(a-c)^2}+\frac{3}{(a-c)^4}\right]}
\TypeZeroAChartRow{\TypeZeroAStableGraph{%
  \TypeZeroARegularVertex{a}{-33}{-2}{0}
  \TypeZeroARegularVertex{c}{0}{-2}{0}
  \TypeZeroARegularVertex{d}{33}{-2}{0}
  \draw (a)--(c)--(d);
  \TypeZeroAMarkedLeg{a}{-57}{10}{0}
  \TypeZeroAMarkedLeg{a}{-57}{-14}{1}
  \TypeZeroAMarkedLeg{c}{0}{18}{2}
  \TypeZeroAMarkedLeg{d}{57}{10}{3}
  \TypeZeroAMarkedLeg{d}{57}{-14}{4}
}}{-\frac{1}{\mathcal{C}^3}\sum_{\{I,J\}\in M}
      \sum_{\substack{a,c,d\in\mathbfcal{R}\\a\ne c,\;c\ne d}}
      \frac{F_I(a) f_k(c) F_J(d)}{(a-c)^2(c-d)^2}}
\TypeZeroAChartNote{The \(2\mid2\) split counts the three pairings once, with \(1\in I\).
    For five legs, \(I^c=L\setminus I\), \(M\) consists of unordered disjoint pairs of two-element subsets, and \(k\) is the remaining mark. In the chain, \(a=d\) is allowed.}
\end{minipage}
\caption{Stable-graph contributions to the sphere spectral differentials. Each row gives the coefficient of
    \(\prod_{i\in L}\mathrm{d}z_i\), where \(L\) is the set of marked legs,
    \(f_i(u)=(z_i-u)^{-2}\) and \(F_I(u)=\prod_{i\in I}f_i(u)\).}
\label{tab:type0a-sphere-graphs}
\end{table}%
}

\newcommand{\TypeZeroATorusChart}{%
\begin{table}[!tbp]
\centering\small
\begin{minipage}{\linewidth}
\TypeZeroAChartKey
\TypeZeroAChartHeader
\TypeZeroAChartGroup{\omega^A_{1,1}}{Torus one-point}{\eqref{eq:w11}}
\TypeZeroAChartRow[35pt]{\TypeZeroAStableGraph{%
  \TypeZeroARegularVertex{a}{-10}{0}{1}
  \TypeZeroAMarkedLeg{a}{22}{0}{1}
}}{-\frac{1}{8\mathcal{C}}\sum_{a\in\mathbfcal{R}}\left[f_1(a)^2+\frac{f_1(a)}{3}\right]}
\TypeZeroAChartRow[35pt]{\TypeZeroAStableGraph{%
  \TypeZeroAHardVertex{b}{-10}{0}{1}
  \TypeZeroAMarkedLeg{b}{22}{0}{1}
}}{-\frac{1}{8\mathcal{C}}\sum_{b\in\mathbfcal{H}}f_1(b)}
\TypeZeroAChartRow[35pt]{\TypeZeroAStableGraph{%
  \TypeZeroARegularVertex{a}{0}{0}{0}
  \TypeZeroAMarkedLeg{a}{29}{0}{1}
  \draw (a.148) .. controls (-21,13) and (-33,13) .. (-33,0)
                 .. controls (-33,-13) and (-21,-13) .. (a.212);
}}{0\qquad\text{(regular part of the same-branch edge)}}

\TypeZeroAChartGroup{\omega^A_{1,2}}{Torus two-point}{\eqref{eq:w12final}}
\TypeZeroAChartRow[41pt]{\TypeZeroAStableGraph{%
  \TypeZeroARegularVertex{a}{0}{0}{1}
  \TypeZeroAMarkedLeg{a}{-29}{0}{1}
  \TypeZeroAMarkedLeg{a}{29}{0}{2}
}}{\frac{1}{8\mathcal{C}^2}\sum_{a\in\mathbfcal{R}}F_L(a)
      \left[\begin{aligned}
        &5\big(f_1(a)^2+f_2(a)^2\big)+3 f_1(a)f_2(a)\\[-1pt]
        &\quad+2\big(f_1(a)+f_2(a)\big)+\tfrac{4}{9}
      \end{aligned}\right]}
\TypeZeroAChartRow[35pt]{\TypeZeroAStableGraph{%
  \TypeZeroAHardVertex{b}{0}{0}{1}
  \TypeZeroAMarkedLeg{b}{-29}{0}{1}
  \TypeZeroAMarkedLeg{b}{29}{0}{2}
}}{\frac{1}{8\mathcal{C}^2}\sum_{b\in\mathbfcal{H}} F_L(b)}
\TypeZeroAChartRow{\TypeZeroAStableGraph{%
  \TypeZeroARegularVertex{a}{-12}{0}{0}
  \TypeZeroARegularVertex{c}{24}{0}{1}
  \draw (a)--(c);
  \TypeZeroAMarkedLeg{a}{-38}{13}{1}
  \TypeZeroAMarkedLeg{a}{-38}{-13}{2}
}}{\frac{1}{8\mathcal{C}^2}\sum_{\substack{a,c\in\mathbfcal{R}\\a\ne c}}F_L(a)
      \left[\frac{1}{(a-c)^4}+\frac{1}{3(a-c)^2}\right]}
\TypeZeroAChartRow{\TypeZeroAStableGraph{%
  \TypeZeroARegularVertex{a}{-12}{0}{0}
  \TypeZeroAHardVertex{b}{24}{0}{1}
  \draw (a)--(b);
  \TypeZeroAMarkedLeg{a}{-38}{13}{1}
  \TypeZeroAMarkedLeg{a}{-38}{-13}{2}
}}{\frac{1}{8\mathcal{C}^2}\sum_{\substack{a\in\mathbfcal{R}\\b\in\mathbfcal{H}}}\frac{F_L(a)}{(a-b)^2}}
\TypeZeroAChartRow{\TypeZeroAStableGraph{%
  \TypeZeroARegularVertex{a}{-20}{0}{0}
  \TypeZeroARegularVertex{c}{20}{0}{0}
  \draw (a.25)--(c.155);
  \draw (a.335)--(c.205);
  \TypeZeroAMarkedLeg{a}{-47}{0}{1}
  \TypeZeroAMarkedLeg{c}{47}{0}{2}
}}{\frac{1}{2\mathcal{C}^2}\sum_{\substack{a,c\in\mathbfcal{R}\\ a\ne c}}
      \frac{f_1(a)f_2(c)}{(a-c)^4}}
\TypeZeroAChartNote{In the local coordinate \(w=z-u\), the pole of the same-branch bidifferential enters the local genus-one weights.}
\end{minipage}
\caption{Stable-graph contributions to the torus one- and two-point differentials. The coefficient notation is as in Table~\ref{tab:type0a-sphere-graphs}.}
\label{tab:type0a-torus-graphs}
\end{table}%
}

\usetikzlibrary{calc}

\usepackage{amsmath}
\usepackage{bbm}
\usepackage{amsfonts}
\usepackage{orcidlink}
\usepackage{multicol} \usepackage{multirow}
\usepackage{physics}
\usepackage[most]{tcolorbox}
\usepackage{amsmath}
\usepackage{caption}
\usepackage{subcaption,longtable,stmaryrd}
\usepackage{slashed}
\usepackage{bigints}
\usepackage{cancel}
\usepackage{multicol}
\usepackage{blindtext}
\usepackage{tikz}
\usepackage{enumitem}
\usepackage[customcolors,shade]{hf-tikz}
\usepackage{graphicx}
\usepackage{cancel}

\DeclareMathAlphabet\mathbfcal{OMS}{cmsy}{b}{n}
\DeclareSymbolFont{usualmathcal}{OMS}{cmsy}{m}{n}
\DeclareSymbolFontAlphabet{\mathcal}{usualmathcal}
\DeclareSymbolFont{rmlargesymbols}{OMX}{mdbch}{m}{n}
\DeclareMathSymbol{\rmintop}{\mathop}{rmlargesymbols}{82}
\DeclareMathSymbol{\rmointop}{\mathop}{rmlargesymbols}{72}

\definecolor{mygray}{gray}{0.5}

\usepackage{microtype}
\usetikzlibrary{arrows.meta,positioning}
\definecolor{linkgreen}{rgb}{0,0.45,0.22}
\newcommand{\Rreg}{\textcolor{brown}{\mathbfcal{R}}}
\newcommand{\Hhard}{\textcolor{blue}{\mathbfcal{H}}}
\newcommand{\Vall}{\mathbfcal{V}}
\hypersetup{citecolor=linkgreen,linkcolor=linkgreen,urlcolor=linkgreen,
  anchorcolor=linkgreen,filecolor=linkgreen,menucolor=linkgreen,pagecolor=linkgreen}
\AtBeginDocument{\hypersetup{citecolor=linkgreen,linkcolor=linkgreen,urlcolor=linkgreen,
  anchorcolor=linkgreen,filecolor=linkgreen,menucolor=linkgreen,pagecolor=linkgreen}}
\newif\ifreview \reviewtrue
\ifdefined\finalcopy \reviewfalse \fi
\ifreview
  
\else
  
\fi
\newcommand{\ncite}[1]{\cite{#1}}
\definecolor{notation}{rgb}{0.58,0,0.62}
\ifreview\else\fi

\AtBeginDocument{\let\origcite\cite\renewcommand{\cite}[1]{{\color{linkgreen}\origcite{#1}}}}
\title{{Adding edges to type-0A superstrings I: The matrix integral}}
\author[a]{Saptaswa Ghosh\,\orcidlink{0000-0002-0237-7042}}
\author[b]{and Sounak Pal\,\orcidlink{0000-0002-2250-0466}}
\affiliation[a]{Centre for High Energy Physics, Indian Institute of Science,
C.V. Raman Avenue, Bangalore 560012, India.}
\affiliation[b]{Indian Institute of Technology, Gandhinagar, Gujarat-382055, India}

\emailAdd{saptaswag@iisc.ac.in}
\emailAdd{palsounak@iitgn.ac.in}
\abstract{We construct a zero-dimensional matrix integral for two-dimensional superstring theory with matter central charge $(c_{\mathrm m}=\tfrac{3}{2})$ on time-independent backgrounds. In terms of a covering coordinate \(z\), the spectral curve takes the form $x(z)=\cos^{2}z$ and $y(z)=\sqrt{2}\tan z$ at zero RR flux. We compute the spectral differentials by topological recursion and obtain the closed-string amplitudes from their residues. This construction allows us to explore a proposed resurgent triality among the closed-string worldsheet theory, its dual matrix quantum mechanics, and the zero-dimensional matrix integral. At genus one, the residues at the regular points and the hard edges give a closed expression for the one-point amplitude. We independently compute the corresponding torus one-point amplitude for a Neveu–Schwarz–Neveu–Schwarz (NS-NS) state by implementing the type 0A Gliozzi–Scherk–Olive (GSO) projection in the worldsheet spin-structure sum. We isolate the contribution of the unique odd spin structure, for which the worldsheet fermions are periodic around both cycles of the torus. Matching the worldsheet amplitude to the matrix-integral prediction fixes the combination of worldsheet normalization constants that multiplies this odd-spin contribution.}
\begin{document}
\maketitle
\flushbottom
\section{Introduction}

Two-dimensional type~0A string theory has a well-established dual in matrix quantum mechanics (MQM)~\ncite{Douglas:2003up}. We ask whether a zero-dimensional matrix integral can also reproduce its scattering amplitudes on a time-independent background. One precedent is the Virasoro minimal string, which couples spacelike and timelike Liouville theories on the worldsheet and admits a double-scaled matrix-integral description~\ncite{Collier:2023cyw}. Away from the double-scaling limit, closed-string worldsheet duals have recently been derived for interacting Hermitian one-matrix models with a one-cut spectral curve, and conjectured for an arbitrary number of cuts~\ncite{Giacchetto:2026gpq}. This conjecture is explicitly tested for two-cut matrix models, whose spectral curve has genus one, in~\ncite{Pal:2026mzs}. The timelike Liouville wall also appears in two-dimensional string cosmology~\ncite{Rodriguez:2023kkl,Rodriguez:2023wun}. For scattering, the closest precedent is the bosonic $c=1$ string \ncite{Christian:2026maj,Collier:2026pxi} \footnote{Interested readers are encouraged to see \ncite{Klebanov:1991qa,Ginsparg:1993is,Jevicki:1993qn,Polchinski:1994mb,Martinec:2004td} for detailed reviews on two dimensional string theory.}. In \ncite{Collier:2026pxi} it obtained its perturbative amplitudes from a matrix integral with
spectral curve $x_{\rm bos}(z)=2\sqrt{2}\cos z$ and
$y_{\rm bos}(z)=\sin z$. Their construction expresses the amplitudes in terms of intersection numbers on moduli spaces of curves and yields a Mirzakhani-type recursion~\ncite{Mirzakhani:2006fta,Eynard:2007fi} with explicit results at genus one~\ncite{Collier:2026pxi}.\\ \par

The distinction between the two type~0 theories is particularly transparent in
MQM \ncite{Balthazar:2022atu,Takayanagi:2003sm,Douglas:2003up,DeWolfe:2003qf,Takayanagi:2005tq,Ginsparg:1993is}. In the perturbative vacuum of the bosonic $c=1$ string, fermions fill one side of an inverted harmonic oscillator~\ncite{Brezin:1989ss,Ginsparg:1990as,Gross:1990ay,Parisi:1989dka}. In the symmetric type~0B vacuum, they fill both sides to the same Fermi energy \ncite{Takayanagi:2003sm,Douglas:2003up,Balthazar:2022atu}. Fluctuations of the two Fermi surfaces decouple in perturbation theory, and scattering on either side reproduces a
copy of the bosonic $S$-matrix after the momenta and external states are normalized consistently~\ncite{DeWolfe:2003qf,Balthazar:2022atu}. This perturbative decoupling motivates the conjecture that the $c=1$ topological recursion
applies to each type~0B sector~\ncite{Collier:2026pxi}.\\ \par

In type~0A, the fermions move on the half-line $\lambda>0$. Their potential contains the inverse-square term $(q^2-\tfrac14)/(2\lambda^2)$, where $q$
denotes the Ramond--Ramond (RR) flux~\ncite{Douglas:2003up}. Even at $q=0$, the attractive term $-1/(8\lambda^2)$ changes the single-fermion reflection coefficient from which the collective scattering amplitudes are built~\ncite{Moore:1991zv,DeWolfe:2003qf}. On the worldsheet, the distinction arises from the two choices of diagonal Gliozzi--Scherk--Olive (GSO) projection \ncite{Gliozzi:1976qd,Dixon:1986iz,Seiberg:1986by,Bischoff:1994kb}. For external Neveu--Schwarz--Neveu--Schwarz (NS--NS) states in the flux-free background, the sphere has a unique spin structure, and the tree amplitudes agree after
matching normalizations. The first possible difference occurs at genus one.
The two projections assign opposite signs to the odd spin structure, for which the worldsheet fermions are periodic around both cycles of the torus~\ncite{Seiberg:1986by}. Even in the bosonic theory, a direct calculation of the torus two-point amplitude involves integrals over the torus modulus, the separation of the insertions, and the intermediate Liouville momenta. The worldsheet integral has been evaluated analytically at a resonance momentum and numerically at more general kinematics~\ncite{Balthazar:2017mxh,Christian:2026maj}. In the type~0 string, the free timelike boson and its Majorana superpartner form a matter multiplet with
$c_{\rm m}=3/2$\ncite{Kutasov:1990ua,DiFrancesco:1991daf,Douglas:2003up,Nakayama:2004vk}. The interacting correlators come from spacelike $\mathcal{N}=1$ super-Liouville theory~\ncite{Distler:1989nt,Belavin:2007gz} and are assembled from its three-point structure constants~\ncite{Rashkov:1996np,Poghossian:1996agj}, the supersymmetric analogues of the DOZZ constants~\ncite{Dorn:1994xn,Zamolodchikov:1995aa}, and
super-Virasoro conformal blocks~\ncite{Hadasz:2006qb,Hadasz:2007nt,Belavin:2007eq,Christian:2026ipi}. Direct worldsheet calculations using these ingredients have reproduced the type~0B sphere three- and four-point amplitudes~\ncite{Balthazar:2022atu}.\\ \par

At fixed spin structure, the superstring amplitude also requires integration over the odd moduli of the punctured super Riemann surface~\ncite{Witten:2012ga,Witten:2012bh}. Locally, a choice of gauge represents these Grassmann integrals by insertions of picture-changing operators (PCOs) \ncite{Friedan:1985ge,Verlinde:1987sd,Belopolsky:1997jz,Witten:2012bh}, leaving an integral over the ordinary moduli. A choice of PCO positions that avoids spurious poles on one patch can encounter them on another~\ncite{Verlinde:1987sd,Sen:2015hia}. When different local choices are needed, vertical integration \ncite{Sen:2014pia,Sen:2015hia,deLacroix:2017lif} supplies the overlap terms by varying the PCO positions at fixed bosonic moduli. This prescription, developed for off-shell superstring amplitudes, gives a consistent way to assemble the local integrals into an on-shell amplitude.
\begin{figure}[tbp]
    \centering
    \begin{tikzpicture}[
        box/.style={draw=black!80, line width=.6pt, rounded corners=5pt, align=center,
                    inner xsep=7pt, inner ysep=8pt, text width=5.5cm},
        lab/.style={font=\footnotesize, align=center, text=black!85},
        link/.style={{Stealth[length=2.2mm]}-{Stealth[length=2.2mm]}, line width=.6pt, draw=black!80}]
      \node[box, fill=black!14, text width=6.6cm] (ws) at (0,4.4)
        {{\small\textbf{Worldsheet theory}}\\[3pt]
         {\small $(X^0,\psi^0)$ $+$ $\mathcal N=1$ Liouville $+$ ghosts,}\\ {\small type 0A GSO projection}};
      \node[box, fill=black!6] (mqm) at (-4.55,0)
        {{\small\textbf{Matrix quantum mechanics}}\\[3pt]
         {\small $V^{0A}(\lambda)=-\dfrac{\lambda^2}{8}+\dfrac{q^2-\frac14}{2\lambda^2}$}};
      \node[box, fill=black!6] (mi) at (4.55,0)
        {{\small\textbf{Matrix integral}}\\[3pt]
         {\small $x(z)=\cos^2 z,\quad y(z)=\sqrt2\tan z$}};
      \draw[link] ([xshift=-15mm,yshift=-1.5mm]ws.south) -- node[lab, anchor=east, xshift=-14pt] {sphere\\ $1\to2$,\ $1\to3$}
                  ([xshift=4mm,yshift=1.5mm]mqm.north);
      \draw[link] ([xshift=15mm,yshift=-1.5mm]ws.south) -- node[lab, anchor=west, xshift=14pt] {sphere $1\to4$,\\ torus one-point}
                  ([xshift=-4mm,yshift=1.5mm]mi.north);
      \draw[link] ([xshift=1.5mm]mqm.east) -- node[lab, below=3pt] {tree level\\ and one loop} ([xshift=-1.5mm]mi.west);
    \end{tikzpicture}
    \caption{{The triality of the worldsheet theory, MQM and the matrix integral for the type~0A string. Each edge lists the amplitudes which are compared in this paper.}}
    \label{fig:1}
\end{figure}
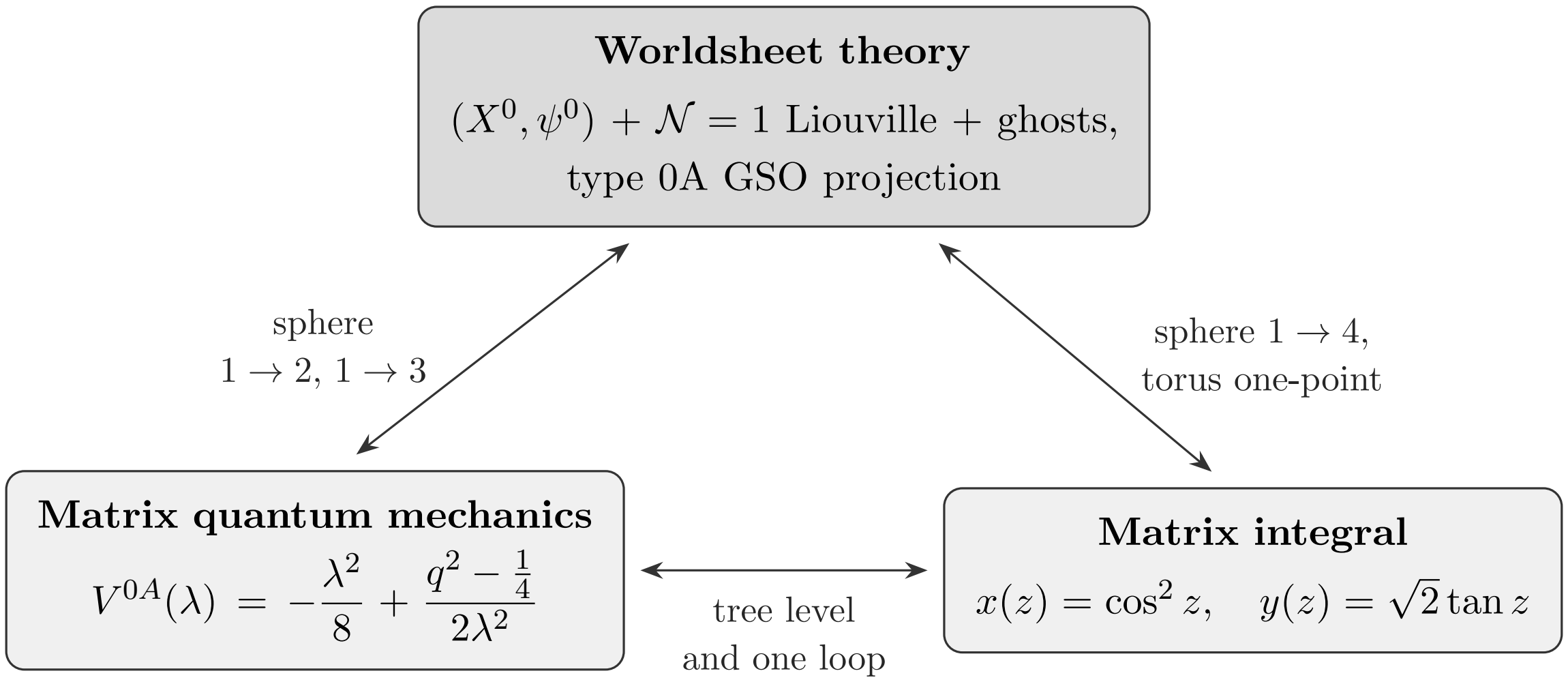The proven triality of worldsheet theory, MQM and the matrix integral is extended to superstring case for the type-0A theory. Figure~\ref{fig:1} depicts the proposed triality relating the $(c=3/2)$ worldsheet theory, matrix quantum mechanics (MQM), and a matrix integral. The worldsheet–MQM duality was first conjectured in the early 1990s and has since been extensively tested~\ncite{Klebanov:1991qa,Ginsparg:1993is,Moore:1991zv,DiFrancesco:1991ocm,Balthazar:2017mxh,Balthazar:2019rnh}. In~\ncite{Alexandrov:2004ks,Alexandrov:2004ip} the connection between MQM and the matrix integral was anticipated {for the bosonic $c=1$ string} by extracting a spectral curve from the FZZT disk amplitude. We derive the matrix integral and its topological recursion directly from the worldsheet theory. Our starting point is the $c=3/2$ string amplitudes. The resulting amplitudes reproduce the known MQM $S$-matrix elements, providing a quantitative test of the triality.\\ \par

Our paper is organised as follows, in Sec~\ref{sec2} we review the GSO projection of the two-dimensional fermionic string briefly. Then in Sec~\ref{sec3}  we proceed to describe the amplitudes from the worldsheet perspective and compute higher point tree and loop level amplitudes. We also specify the spin sum in case of genus-1 Riemann surface. In the next sections Sec~\ref{sec4}-Sec~\ref{sec5} we computed the same amplitudes from the dual MQM side for both type-0A and type-0B theories. Thereafter in Sec~\ref{sec6} we demonstrate the spectral curve to prove the triality of MQM, worldsheet theory and the matrix integral. Sec. \ref{sec7} is devoted to computing amplitudes in the first Brillouin zone. In the appendix \ref{appA}-\ref{appD}, we describe various technical subtleties of the main draft in detail. 
\begin{figure}
    \centering
    \includegraphics[width=1.0\linewidth]{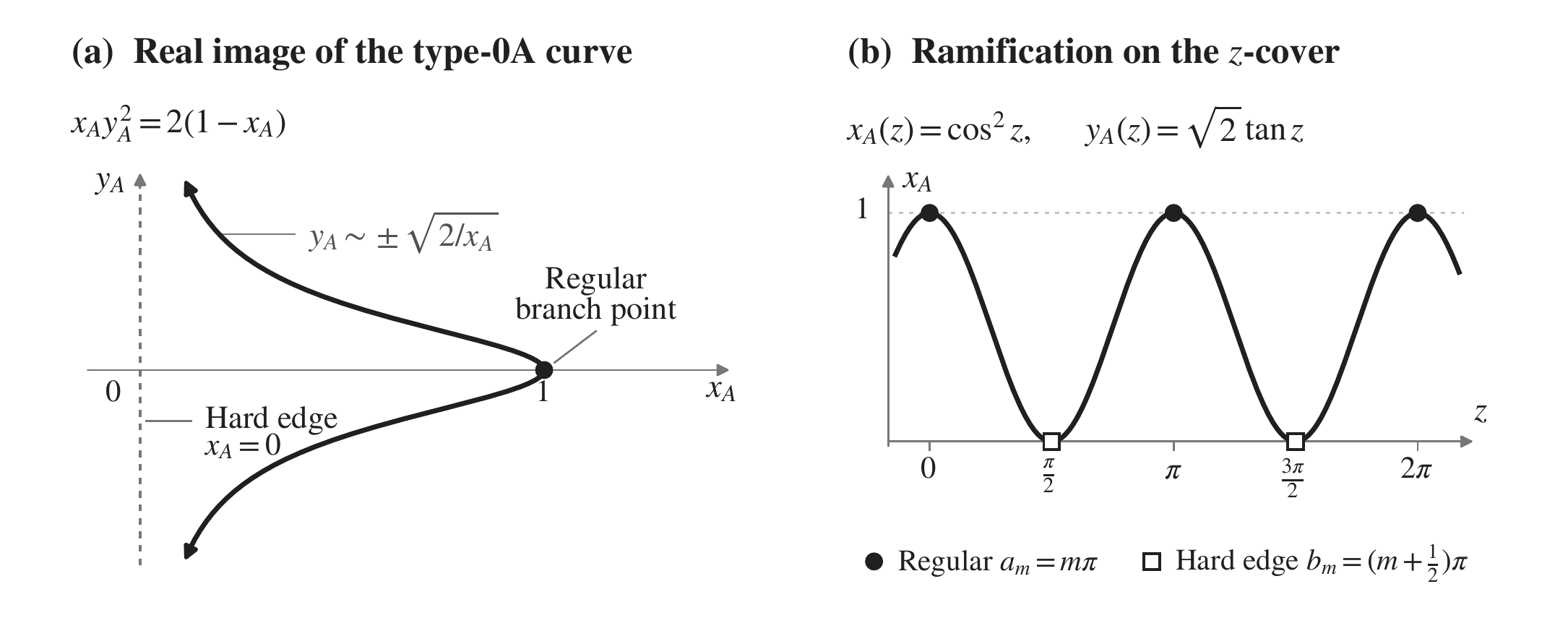}
    \caption{figure depicting the structure of the type-0A spectral curve. }
    \label{fig:2}
\end{figure}
\paragraph{Main claim.}
We propose that the perturbative NS--NS scattering amplitudes of the
two-dimensional type~0A string at zero RR flux are reproduced by residues of
the spectral differentials associated with the covering-space data (as also described in Figure~\eqref{fig:2})
\begin{equation}
  x(z)=\cos^2 z,
  \qquad
  y(z)=\sqrt{2}\tan z .
  \label{eq:type0a-cover}
\end{equation}
Since $dx=-\sin(2z)\,dz$, the simple ramification points occur at
$z=k\pi/2$, with $k\in\mathbb Z$. Thus, in the same interval
$0\leq z<2\pi$ of the covering coordinate, the type~0A projection has four
ramification points and the bosonic $c=1$ projection has two. Their local
behavior also matters for the recursion. At $z=k\pi$, $y$ vanishes linearly,
whereas at $z=(k+\tfrac12)\pi$ it has a simple pole. For a two-point
bidifferential regular off the diagonal and with the standard diagonal double
pole, the latter points give no local residue in the sphere three-point differential $\omega_{0,3}$ for generic insertions, but can contribute to the
torus one-point differential $\omega_{1,1}$, as expected for irregular ramification points~\ncite{Do:2014ncn,Chekhov:2017aot}.
In the companion paper~\ncite{GhoshPal:Type0AII} we give a gluing
formula for the type~0A amplitudes. It expresses the contributions
of both families of ramification points in terms of intersection
numbers on the moduli spaces of stable curves.

Once the bidifferential on the cover is specified, topological recursion~\ncite{Eynard:2004mh,Chekhov:2006vd,Eynard:2007kz}
determines the stable differentials $\omega_{g,n}$ from lower topologies. We compute the two- and three-point
scattering amplitudes at tree level and one loop and formulate the corresponding worldsheet integrals. The torus one-point amplitude provides a separate normalization condition. By comparing the worldsheet and matrix-integral results, we fix the combination of constants multiplying its odd-spin contribution. These comparisons test a perturbative triality between
the worldsheet theory, MQM, and the matrix integral. A resurgent extension
would relate the large-genus
behavior of the spectral differentials to the instanton sectors of the
type~0A theory~\ncite{Shenker:1990uf,Marino:2007te,Marino:2008vx,Aniceto:2011nu,Eynard:2023anx}.

\section{Review of 2d Fermionic string}
\label{sec2}
Fermionic strings are described by $N=1$ supersymmetric field theories coupled to supergravity on the worldsheet~\ncite{Polyakov:1981re,Friedan:1985ge,Polchinski:1998rr}. While the construction of type II string theory requires {non-anomalous} chiral $(-1)^{F_L}$ symmetry of the worldsheet~\ncite{Gliozzi:1976qd,Seiberg:1986by}. Now the background may only support the non {anomalous} symmetry, which may be of $(-1)^F$ type. Hence, the GSO projections give the type 0A theories~\ncite{Dixon:1986iz,Seiberg:1986by}. Now, depending on how {one} imposes $(-1)^F$ symmetry in the closed string RR (Ramond-Ramond) sector, we have spectrum choice of the closed strings \ncite{Meessen:2001wk}, 
\begin{align}
\begin{split}
    &\textbf{type} \,\,0A: (NS_-,NS_-)\bigoplus(NS_+,NS_+)\bigoplus(R_+,R_-)\bigoplus(R_-,R_+)\\&
     \textbf{type}\,\,0B: (NS_-,NS_-)\bigoplus(NS_+,NS_+)\bigoplus(R_+,R_+)\bigoplus(R_-,R_-)
    \end{split}
\end{align}
Here, $\pm$ depicts the fermion parity present on the worldsheet. There is no existence of fermions because there are no $(NS,R) \,\,\text{or} \,\,(R,NS)$ coupled sector. While the $NS_{+},NS_{+}$ sector has NS fields the $NS_{-},NS_{-}$ fields has closed string tachyon. The effective spacetime action can be casted as \ncite{Meessen:2001wk},
\begin{align}
\begin{split}
    &S=\frac{1}{2\kappa^2}\int d^dx \sqrt{-G}\bigg[e^{-2\Phi}\big(\frac{10-d}{\alpha'}+R+4(\nabla\Phi)^2-\frac{1}{2}(\nabla T)^2+\frac{1}{\alpha'}T^2\bigg)\\&\hspace{4 cm}-\frac{1}{2}\bigg(\sum_{p}|F_{p+2}|^2+|\tilde F_{p+2}|^2+T|F_{p+2}\tilde F_{p+2}|\bigg)+\dots\bigg]
    \end{split}
\end{align}
Now, the specialization particularly to two dimension is simpler due to the absence of NS B field, and along with this the dilaton gravity sector does not have any propagating degrees of freedom~\ncite{Takayanagi:2003sm,Douglas:2003up}. In the next section we describe the dual matrix quantum mechanics (MQM) for type 0A and review the MQM for type-0B theories.

\subsection{2d superstring amplitudes}
\label{sec3}
The landscape of 2d string theories are quite long. The $c=1$ bosonic string has the following worldsheet spectrum~\ncite{Klebanov:1991qa,Ginsparg:1993is,Polchinski:1994mb},
\begin{align}
    \underbrace{X^0}_{\text{timelike Free boson with $c=1$}}\,\,\,\,\,\,\,\,\,\,+ \underbrace{\phi}_{\text{Liouville scalar with $c>25$} }+\underbrace{ b,c }_{\text{fermionic ghost sector with $c=-26$}}
\end{align}
Now, if one replaces the timelike free boson by timelike Liouville CFT~\ncite{Harlow:2011ny,Ribault:2015sxa,Bautista:2019jau}, with $c=1$, on the worldsheet the anomaly cancels and one gets the structure of \textit{Virasoro minimal string} \ncite{Eberhardt:2026hfh,Collier:2023cyw}. These are important in the aspects of 2D quantum cosmology, because on the timelike direction the Liouville potential creates infinite wall to define asymptotically free states reflecting situations analogous to `Big-bang' singularity \ncite{Rodriguez:2023kkl,Rodriguez:2023wun}. Virasoro minimal string theories are interesting for its connection to 3D gravity~\ncite{Eberhardt:2022wlc,Collier:2023fwi,Collier:2023cyw}. The gravitational partition function on $\Sigma\times S^{1}$ topologies turns out to be the quantum volumes for such string theories. Apart from these, there are also plausible choices to couple to spacelike Liouville theories with $b\neq1$, which also defines a valid choice of CFT. These bosonic theories also have supersymmetric counterparts of type-0A,0B depending on the GSO projections~\ncite{Johnson:2024fkm,Rangamani:2025wfa,Muhlmann:2025ngz,Eberhardt:2026hfh}. The supersymmetric version has the following ingredients,
\begin{align}
\begin{split}
    &\underbrace{X^0+\Psi^{}}_{\text{timelike Free boson + Free fermion with $c=3/2$}}\,\,\,\,\,\,\,\,\,\,+ \underbrace{\phi+\psi}_{\text{Liouville sector with $c=27/2$} }\\&\hspace{6 cm}+\underbrace{ b,c ,\beta,\gamma}_{\text{fermionic + bosonic ghost sector with $c=-15$}}
    \end{split}
\end{align}
We first review the type-0B amplitudes briefly and then proceed to discuss these for the case of our concerning type-0A theories.   
\subsection{The spectrum and structure constants}
In this section we discuss the spectrum of $\mathcal{N}=1$ Liouville CFT \ncite{Rashkov:1996np,Poghossian:1996agj,Fukuda:2002bv,Belavin:2007gz,Hadasz:2008dt,Hadasz:2012im} of background charge
$Q=b+b^{-1}$ and central charge $c=\frac{3}{2}(1+2Q^2)$, in the
$(\mathrm{NS},\mathrm{NS})$ sector, consists of super-Virasoro primaries of 
conformal weight $h=\bar h=\frac{1}{2}\bigl(\frac{Q^2}{4}+P^2\bigr)$, with $P$ being the Liouville {momentum}. We work in the convention in which the two-point functions of $V_P$ are normalized to  \ncite{Christian:2026ipi,Balthazar:2022atu},
\begin{equation}
  \bigl\langle V_{P_1}(z,\bar z)V_{P_2}(0)\bigr\rangle
  =\pi\frac{\delta(P_1-P_2)}{|z|^{2(h_1+h_2)}}.
  \label{eq:NS-two-point}
\end{equation}
    The level-$\frac{1}{2}$ descendants of this SCFT are given as follows,
\begin{equation}
  \Lambda_P=G_{-\frac12}V_P,\qquad
  \bar\Lambda_P=\bar G_{-\frac12}V_P,\qquad
  W_P=G_{-\frac12}\bar G_{-\frac12}V_P.
  \label{eq:NS-descendants}
\end{equation}
The normalization of supercurrent satisfies the following,
\begin{align}\{G_r,G_s\}=2L_{r+s}+\frac{c}{12}(4r^2-1)\delta_{r,-s}
\end{align}

In contrast to the bosonic case, there are two independent structure constants. They are associated with the following three point correlators,
\begin{equation}
\begin{aligned}
  \bigl\langle V_{P_1}(z_1)V_{P_2}(z_2)V_{P_3}(z_3)\bigr\rangle
  &={C(P_1,P_2,P_3)\over
  |z_{12}|^{2(h_1+h_2-h_3)}
  |z_{13}|^{2(h_1+h_3-h_2)}
  |z_{23}|^{2(h_2+h_3-h_1)}},\\[5pt]
  \bigl\langle W_{P_1}(z_1)V_{P_2}(z_2)V_{P_3}(z_3)\bigr\rangle
  &={\widetilde C(P_1,P_2,P_3)\over
  |z_{12}|^{2(h_1+h_2-h_3+1/2)}
  |z_{13}|^{2(h_1+h_3-h_2+1/2)}
  |z_{23}|^{2(h_2+h_3-h_1-1/2)}},
\end{aligned}
\label{eq:NS-three-point}
\end{equation}
Note that,
\begin{align}
    \langle W_{P_1}(z,\bar z)W_{P_2}(0)\rangle
=\pi(2h_1)^2\delta(P_1-P_2)|z|^{-2(h_1+h_2+1)}
\end{align}
The three-point functions of other descendants are determined by \eqref{eq:NS-three-point} through superconformal Ward identities. We will now specialize to the case $b=1$ which is relevant for the worldsheet CFT of 2D type 0B string. The independent and non-vanishing structure constants $C$ and
$\widetilde C$ are given by \ncite{Balthazar:2022atu},
\begin{equation}
\begin{aligned}
  C(P_1,P_2,P_3)
  &={i\over2}\frac{1}{\Upsilon_{\mathrm{NS}}(1+i(P_1+P_2+P_3))}\\
  &\quad\times\left[
    \frac{\Gamma(1+iP_1)}{\Gamma(1-iP_1)}
    \frac{\Upsilon_{\mathrm{NS}}(2iP_1)}
    {\Upsilon_{\mathrm{NS}}(1+i(P_2+P_3-P_1))}
    \times(2\text{ permutations})\right],\\[6pt]
  \widetilde C(P_1,P_2,P_3)
  &=i\frac{1}{\Upsilon_{\mathrm{R}}(1+i(P_1+P_2+P_3))}\\
  &\quad\times\left[
    \frac{\Gamma(1+iP_1)}{\Gamma(1-iP_1)}
    \frac{\Upsilon_{\mathrm{NS}}(2iP_1)}
    {\Upsilon_{\mathrm{R}}(1+i(P_2+P_3-P_1))}
    \times(2\text{ permutations})\right].
\end{aligned}
\label{eq:NS-structure-constants}
\end{equation}
Here the functions $\Upsilon_{\mathrm{NS}}$ and $\Upsilon_{\mathrm{R}}$
are defined as
\begin{equation}
  \Upsilon_{\mathrm{NS}}(x)
  =\frac{\Gamma(x/2)}{\Gamma(1-x/2)}
   \left(\Upsilon_1\!\left(\frac{x}{2}\right)\right)^2,
  \qquad
  \Upsilon_{\mathrm{R}}(x)
  =\left(\Upsilon_1\!\left(\frac{x+1}{2}\right)\right)^2,
  \label{eq:Upsilon-functions}
\end{equation}\\
where $\Upsilon_1(x)$ denotes a special case of \textit{Barnes double Gamma function}~\ncite{Zamolodchikov:1995aa,Teschner:2001rv}. Note that
\eqref{eq:NS-structure-constants} take real values for real Liouville momenta $P_i$, as is required by the unitarity of $\mathcal{N}=1$ Liouville theory at $b=1$. The Ramond-Ramond sector Virasoro primaries $V_P^{\mathrm{R},+}$ and the defect operators $V_P^{\mathrm{R},-}$, with the asymptotic forms, have two-point functions normalized to,
\begin{equation}
  \bigl\langle V_{P_1}^{\mathrm{R},\pm}(z,\bar z)
              V_{P_2}^{\mathrm{R},\pm}(0)\bigr\rangle
  =\pi\frac{\delta(P_1-P_2)}{|z|^{2(h_1^{\mathrm{R}}+h_2^{\mathrm{R}})}}.
  \label{eq:R-two-point}
\end{equation}
The two families of structure constants appearing in the three point correlation functions are given as follows,
\begin{equation}
\begin{aligned}
  \bigl\langle V_{P_3}(z_3)V_{P_2}^{\mathrm{R},+}(z_2)
              V_{P_1}^{\mathrm{R},+}(z_1)\bigr\rangle
  &={C^+(P_1,P_2;P_3)\over
    |z_{12}|^{2(h_1^{\mathrm{R}}+h_2^{\mathrm{R}}-h_3)}
    |z_{13}|^{2(h_1^{\mathrm{R}}+h_3-h_2^{\mathrm{R}})}
    |z_{23}|^{2(h_2^{\mathrm{R}}+h_3-h_1^{\mathrm{R}})}},\\[5pt]
  \bigl\langle V_{P_3}(z_3)V_{P_2}^{\mathrm{R},-}(z_2)
              V_{P_1}^{\mathrm{R},-}(z_1)\bigr\rangle
  &={C^-(P_1,P_2;P_3)\over
    |z_{12}|^{2(h_1^{\mathrm{R}}+h_2^{\mathrm{R}}-h_3)}
    |z_{13}|^{2(h_1^{\mathrm{R}}+h_3-h_2^{\mathrm{R}})}
    |z_{23}|^{2(h_2^{\mathrm{R}}+h_3-h_1^{\mathrm{R}})}},
\end{aligned}
\label{eq:R-three-point}
\end{equation}
and is related to $C^{\text{even}}$ and $C^{\text{odd}}$ as follows,
\begin{equation}
\begin{aligned}
  C^+(P_1,P_2;P_3)
  &=\frac12\left(C^{\mathrm{even}}(P_1,P_2;P_3)
                 +C^{\mathrm{odd}}(P_1,P_2;P_3)\right),\\[4pt]
  C^-(P_1,P_2;P_3)
  &=\frac12\left(C^{\mathrm{even}}(P_1,P_2;P_3)
                 -C^{\mathrm{odd}}(P_1,P_2;P_3)\right),
\end{aligned}
\label{eq:R-even-odd}
\end{equation}
After defining the structure constants, we proceed to compute the amplitudes from the worldsheet side in the type-0A and type-0B theory. Both of the theories are non-critical and defined in 2d target space.

\subsection{The non-critical type 0B amplitudes}
The type-0B theories amplitudes are known in literature~\ncite{Balthazar:2022atu}. Hence, we review them briefly to set up the stage from the worldsheet side computation and then proceed to the type-0A calculation, which are essentially new with subtle differences. A few of the tree level amplitudes are casted below.

In this formalism, the holomorphic PCO takes the following form \ncite{Balthazar:2022atu},
\begin{align}
    \chi = -\frac{1}{2} e^{{\varphi}} \left( -i\psi^0 \partial X^0 + G^L \right) + \text{ghost terms},
\label{eq:pco}
\end{align}
where $G^L$ denotes the supercurrent of the ${\mathcal{N}}=1$ Liouville theory. The picture changing operators can be identified to be the same as of type-0B theory. For tree level (NS, NS) amplitudes, it is enough that the PCO's appear with the vertex operator together.\footnote{The overall factor of $i$ is due to the cocycle phase in converting $e^{-{\varphi}}e^{-{\widetilde\varphi}}$ to $e^{-{\varphi}-{\widetilde\varphi}}$
\begin{align}
\chi\widetilde{\chi}\mathcal{T}^{\pm}_{\omega} &= {ig_s\over 4} \left[ \omega^2 \, \psi^0\widetilde{\psi}^0 e^{\pm i \omega X^0} V_{\omega} + e^{\pm i \omega X^0} W_{\omega} \pm \omega\, \widetilde{\psi}^0 e^{\pm i \omega X^0} \Lambda_{\omega} \mp \omega\, \psi^0 e^{\pm i \omega X^0} \widetilde{\Lambda}_{\omega} \right] + \cdots,
\label{eq:tachraised}
\end{align}}

\begin{figure}[tbp]
    \centering
    \includegraphics[width=0.7\linewidth]{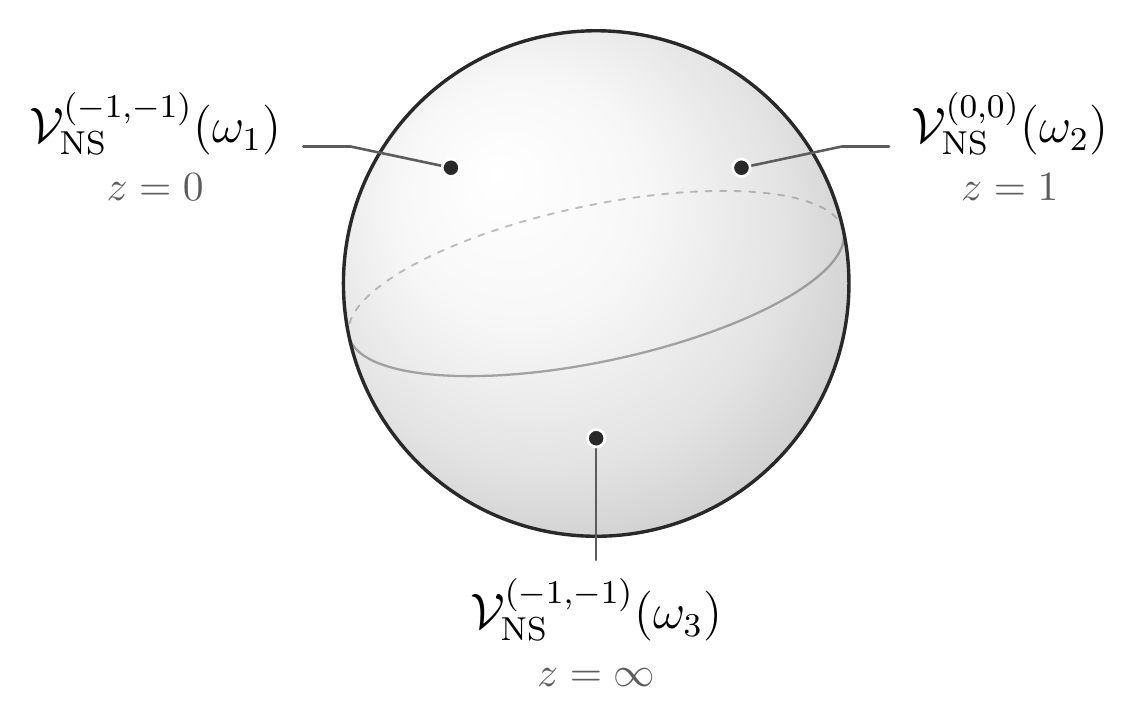}
    \caption{Three Tachyonic NS vertex operators inserted on the sphere}
    \label{fig:ns-tachyon-sphere}
\end{figure}
\noindent
Now, we proceed to discuss the worldsheet amplitudes for type-0B theory.
\subsubsection{The \texorpdfstring{$1\to 2$}{1 to 2} amplitude on sphere}

\paragraph{Sphere correlator.}
The matter theory consists of a free timelike superfield and
\(\mathcal N=1\) super-Liouville theory with \(b=1\) and \(Q=b+b^{-1}=2\).
Write \(V_\nu\) for the NS primary of Liouville momentum
\(\alpha=Q/2+i\nu=1+i\nu\), and \(\varphi,\widetilde\varphi\) for
the bosonized superghosts. Omitting the reparametrization ghosts, the
tachyon in the diagonal picture \((-1,-1)\) is
\begin{equation}
 \mathbfcal T_{\nu}^{\pm,[-1]}
   =g_s\,e^{-\varphi-\widetilde\varphi}
       {:}e^{\pm i\nu X^0}{:}\,V_\nu .
 \label{eq:fourws-vertex}
\end{equation}
In each chirality its weight is,
\begin{align}
    h=\tfrac12-\tfrac12\nu^2+\tfrac12\alpha(Q-\alpha)=1.
\end{align}
Thus $d^2z\,\mathcal T$ is invariant under changes of local coordinate,
and \(c\widetilde c\,\mathcal T\) has weight \((0,0)\) at a fixed
puncture.
The easiest scattering to consider is the $1\to 2$ amplitude. The correlation function for this scattering is given by \ncite{Balthazar:2022atu},
\begin{align}
\begin{split}
\mathbfcal{A}^{0B}_{1_R\to 2_R}(\omega, \omega_1,\omega_2) &= \langle c\widetilde{c}{\mathsf{R}}^{+}_{\omega}(\infty) c\widetilde{c}{\mathsf{R}}^{-}_{\omega_1}(1) c\widetilde{c}{\mathsf{R}}^{-}_{\omega_2}(0) \rangle \\
&= \langle c\widetilde{c}\left(-i\chi\widetilde{\chi}\right)\mathbfcal{T}^{+}_{\omega}(\infty) c\widetilde{c}\mathbfcal{T}^{-}_{\omega_1}(1) c\widetilde{c}\mathbfcal{T}^{-}_{\omega_2}(0) \rangle \\
&\quad + \langle c\widetilde{c}\mathbfcal{T}^{+}_{\omega}(\infty) c\widetilde{c}{\mathsf{A}}^{-}_{\omega_1}(1) c\widetilde{c}{\mathsf{A}}^{-}_{\omega_2}(0) \rangle \\
&\quad + \langle c\widetilde{c}{\mathsf{A}}^{+}_{\omega}(\infty) c\widetilde{c}\mathbfcal{T}^{-}_{\omega_1}(1) c\widetilde{c}{\mathsf{A}}^{-}_{\omega_2}(0) \rangle \\
&\quad + \langle c\widetilde{c}{\mathsf{A}}^{+}_{\omega}(\infty) c\widetilde{c}{\mathsf{A}}^{-}_{\omega_1}(1) c\widetilde{c}\mathbfcal{T}^{-}_{\omega_2}(0) \rangle
\end{split}
\end{align}
while writing the amplitude we have to make sure that the target picture number on the sphere is $(-2,-2)$ and on the torus it is $(0,0)$~\ncite{Friedan:1985ge,Verlinde:1987sd,Witten:2012bh}. Now the tachyonic vertex operator and the Axionic vertex operators has different picture number. There are two independent three point structure constants. The tachyonic to two axionic mode or the three NS sector tachyonic mode. The tachyonic mode is present in both type-0A/0B theories. While the former tachyon and axion combination is not present for the type-0A theory, because of the chiral {Ramond} sector. There is no propagating $R$-mode (axionic) and it becomes the background flux~\ncite{Douglas:2003up}.

\noindent
Now, we proceed to write down the combined expression as follows,
\begin{align}
\begin{split}
\mathbfcal{A}^{0B}_{1_R\to 2_R}(\omega, \omega_1,\omega_2) = i\delta(\omega-\omega_1-\omega_2)&\, g_s^3 C_{S^2} \left[ \frac{1}{4} \widetilde{C}(\omega,\omega_1,\omega_2) + \frac{1}{2} \omega_1\omega_2 C^{\rm even}(\omega_1,\omega_2;\omega) \vphantom{\frac{1}{1}}\right. \\ 
&+ \left. \frac{1}{2} \omega\omega_2 C^{\rm odd}(\omega,\omega_2;\omega_1) + \frac{1}{2} \omega\omega_1 C^{\rm odd}(\omega,\omega_1;\omega_2) \vphantom{\frac{1}{1}}\right].
\end{split}
\end{align}
which becomes dramatically simplified under energy conservation and gives,
\begin{align}
\mathbfcal{A}^{0B}_{1_R\to 2_R}(\omega_1,\omega_2) &= i g_s^3 C_{S^2}\, \omega \omega_1 \omega_2.
\end{align}
\subsubsection{The \texorpdfstring{$1\to 3$}{1 to 3} amplitude on sphere}
On the sphere the collective mode on the right Fermi surface of type~0B contains both a tachyon and an axion. With the state and phase conventions, the sum over the four-point contributions is proportional to the correlator with four NS--NS tachyons \ncite{Balthazar:2022atu}:
\begin{equation}
 \mathbfcal{A}^{0B}_{1_R\to3_R}=-8\, \mathcal{A}^{(0)}_{\mathbfcal{T}\mathbfcal{T}\mathbfcal{T}\mathbfcal{T}}(\omega\mid\omega_1,\omega_2,\omega_3)..
 \label{eq:1to3amp}
\end{equation}
where, $\mathcal{A}^{(0)}_{\mathbfcal{T}\mathbfcal{T}\mathbfcal{T}\mathbfcal{T}}$ is defined in \eqref{eq:master}.
We evaluate the common tachyon correlator below, keeping the normalization appropriate to a single NS--NS species. We will now proceed to discuss the tree level amplitudes for sphere for type-0A theories.

\subsection{The non-critical type 0A amplitudes}
\subsubsection{\texorpdfstring{$1\to 2$}{1 to 2} NS--NS tachyons on the sphere}
At zero flux the propagating external state is the NS--NS tachyon {(Fig.~\ref{fig:ns-tachyon-sphere})}. Fix the three punctures at \(0,1,\infty\) and raise the picture of the incoming vertex. Only its Liouville component has a nonzero correlator with the two outgoing primaries. After stripping off \(\delta(\omega-\omega_1-\omega_2)\), the result is,
\begin{equation}
 \mathbfcal{A}^{0A}_{1\to2}
 =\frac{i}{4}g_s^3 C_{S^2}\,\widetilde C(\omega,\omega_1,\omega_2)
 =\frac{i}{4}g_s^3 C_{S^2}\,\omega\omega_1\omega_2 .
\end{equation}
In the three-point phase convention used here, comparison with the leading term of \eqref{eq:splitting-result} gives the following identification, \[g_s^3C_{S^2}=-\frac{8}{\mu}.\]
Now, after fixing the constant we proceed to compute the higher point amplitudes on genus-0 in the tachyonic sector. After computing the four tachyon amplitude we will be able to fix $C_{S^2}$ and the string coupling constant $g_s$ explicitly.
\begin{figure}[tbp]
    \centering
    \begin{tabular}{@{}c@{\hspace{.045\linewidth}}c@{}}
        \raisebox{-.5\height}{\includegraphics[width=.25\linewidth]{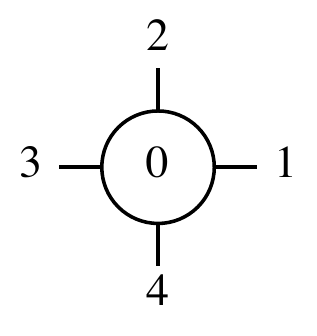}} &
        \raisebox{-.5\height}{\includegraphics[width=.305\linewidth]{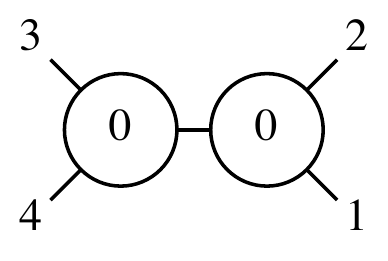}}
    \end{tabular}
    \caption{Figure depicting the recursive boundary diagrams for four-point function at tree level i.e on the genus zero surface. Shown graphs are stable in nature.}
    \label{fig:sphere-degenerations}
\end{figure}
\subsubsection{Four-tachyon scattering on the sphere}
\label{sec:ws-four}

We compute the \(1\to3\) amplitude for NS--NS tachyons in type~0A
at zero RR flux. After removing the energy-conserving delta function
and a factor of the energy of each tachyon, the amplitude is
proportional to \(1+2i\omega\). Here \(\omega\) is the incoming energy
and \(\omega_j>0\) are the outgoing energies. We use \(\alpha'=2\)
and impose \(\omega=\omega_1+\omega_2+\omega_3\). At fixed \(\omega\),
two of the outgoing energies can vary freely, subject to all three
remaining positive. We define \(\mathcal A^{(0)}_{\mathbfcal{T}\mathbfcal{T}\mathbfcal{T}\mathbfcal{T}}\) by,
\begin{equation}
 \mathbfcal{A}^{(0\text{A})}_{1\to3}
 =\delta\!\left(\omega-\sum_{j=1}^3\omega_j\right)
 \mathcal A^{(0)}_{\mathbfcal{T}\mathbfcal{T}\mathbfcal{T}\mathbfcal{T}}(\omega\mid\omega_1,\omega_2,\omega_3).
 \label{eq:fourws-delta}
\end{equation}
where, $\mathcal{A}^{(0)}_{\mathbfcal{T}\mathbfcal{T}\mathbfcal{T}\mathbfcal{T}}$ is defined in \eqref{eq:master}.
\paragraph{The sphere correlator.}
The sphere with four NS insertions has a unique spin structure, so we
use the same tachyon correlator as in type~0B~\ncite{Balthazar:2022atu}.
We divide by the volume of \(\mathrm{PSL}(2,\mathbb C)\) to fix the
incoming vertex at infinity and outgoing vertices \(1\) and \(3\) at
\(0\) and \(1\). We integrate the position \(z\) of vertex \(2\).
Changing the picture of the vertices at \(1\) and \(z\) gives total
picture \((-2,-2)\) on the sphere. The correlator is
\begin{align}
\begin{split}
 \mathbfcal{A}^{(0)}_{1\to3}
 &=\int_{\mathbb C}d^2z\,\big\langle
 c\widetilde c\,\mathbfcal{T}_{\omega}^{+,[-1]}(\infty)\,
 c\widetilde c\,\mathbfcal{T}_{\omega_3}^{-,[0]}(1)
\mathbfcal{T}_{\omega_2}^{-,[0]}(z,\bar z)\\&\hspace{5 cm}\times\,
 c\widetilde c\,\mathbfcal{T}_{\omega_1}^{-,[-1]}(0)
 \big\rangle_{S^2},\,\,\, d^2z=d(\Re z)\,d(\Im z).
 \label{eq:fourws-positions}
 \end{split}
\end{align}

The three \(c\)-ghost insertions in each chirality supply the determinant for fixing the three positions. Let \(e_0=\omega\) and \(e_j=-\omega_j\) be the signed time momenta.
Write \(X^0=x^0+\widehat X^0\), where \(x^0\) is the constant part of
\(X^0\). The Euclidean worldsheet action for this field is
\begin{equation}
 S_{\rm time}[X^0]=-\frac{1}{4\pi\alpha'}\int_{S^2}d^2\sigma\,
 \sqrt{h}\,h^{ab}\partial_a X^0\partial_b X^0 .
\end{equation}
The minus sign comes from the target-space time metric. We define the Gaussian integral by Wick rotation from a spacelike field. Since the action contains only derivatives,
\(S_{\rm time}[X^0]=S_{\rm time}[\widehat X^0]\). In plane coordinates the two-point function of the non-constant part is,
\begin{align}
    \langle\widehat X^0(z)\widehat X^0(w)\rangle=+\log|z-w|^2,
\end{align}
Using Wick's theorem we get
\begin{align}
\begin{split}
 \left\langle\prod_{a=0}^3{:}e^{ie_aX^0(z_a)}{:}\right\rangle\
 &=\int_{\mathbb R}\frac{dx^0}{2\pi}\,e^{ix^0\sum_a e_a}
   \exp\!\left[-\sum_{a<b}e_ae_b\log|z_a-z_b|^2\right]\\
 &=\delta\left(\textstyle\sum_a e_a\right)
   \prod_{a<b}|z_a-z_b|^{-2e_ae_b}.
 \label{eq:fourws-wick}
 \end{split}
\end{align}
The integral over \(x^0\) enforces energy conservation, and the Gaussian vacuum factor is included in \(C_{S^2}\). To take the incoming insertion to infinity, set \(z_0=R\). Its contractions with the other three vertices give \(|R|^{2\omega^2}\). The primary at infinity contributes \(|R|^{4h_{\rm time}}=|R|^{-2\omega^2}\), so these powers cancel. The distance between \(0\) and \(1\) is one. The remaining position dependence from \(X^0\) is,
\begin{equation}
 K(z,\bar z)=|z|^{-2\omega_1\omega_2}|1-z|^{-2\omega_2\omega_3}.
 \label{eq:fourws-time}
\end{equation}
For \(V_j=V_{\omega_j}\), we write the Liouville descendants as
\begin{align}
    \Lambda_j=G^{\rm L}_{-1/2}V_j,\,\,\,\,\,\,\,\,\,\,\,\,
\widetilde\Lambda_j=\widetilde G^{\rm L}_{-1/2}V_j,
\,\,\,\,\,\,\,\,\,\,\, W_j=G^{\rm L}_{-1/2}\widetilde G^{\rm L}_{-1/2}V_j.
\end{align}
Let \(E_j={:}e^{-i\omega_jX^0}{:}\). In our fermion convention the
simple pole of \(G^{\rm time}(w)E_j(z)\) gives
\begin{align}
    G^{\rm time}_{-1/2}E_j=\omega_j\psi^0 E_j.
\end{align}
Applying the two supercurrent modes to \(E_j V_j\), with the signs
from exchanging fermions, gives
\begin{align}
\begin{split}
 &G_{-1/2}\widetilde G_{-1/2}(E_jV_j)=E_j U_j,\\&
 U_j=W_j+\omega_j^2\psi^0\widetilde\psi^0 V_j
       -\omega_j\widetilde\psi^0\Lambda_j
       +\omega_j\psi^0\widetilde\Lambda_j .
 \label{eq:fourws-picture}
 \end{split}
\end{align}
In \(U_3U_2\), only terms with an even number of free time fermions
in each chirality contribute. We write
\begin{align}
    \langle A_3 B_2\rangle_*=
\langle V_\omega(\infty)A_3(1)B_2(z,\bar z)V_1(0)\rangle_{\rm SL}.
\end{align}

In the conventions of~\ncite{Balthazar:2022atu}, each vertex whose picture is raised supplies a factor \(1/4\). The amplitude after removing the delta function is,
\begin{align}
 \mathcal A^{(0)}_{\mathbfcal{T}\mathbfcal{T}\mathbfcal{T}\mathbfcal{T}}
 &=-\frac{i}{16}\,g_s^4 C_{S^2}
       \int_{\mathbb C}^{\rm reg}d^2z\,K(z,\bar z)\,\mathbfcal J(z,\bar z),
       \label{eq:master}\end{align}
where the four terms from the fermion contractions are
       \begin{align}
 \mathbfcal J
 &=\frac{\omega_2^2\omega_3^2}{|1-z|^2}\langle V_3V_2\rangle_*
   -\langle W_3W_2\rangle_*
   -\frac{\omega_2\omega_3}{1-\bar z}\langle\Lambda_3\Lambda_2\rangle_*
   -\frac{\omega_2\omega_3}{1-z}
     \langle\widetilde\Lambda_3\widetilde\Lambda_2\rangle_* .
 \label{eq:fourws-J}
\end{align}
The first term contracts both time fermions, and the last two contract one each. For the Liouville correlators we integrate over the intermediate momentum \(P\). For example, grouping the operators at $0$ and \(z\) gives
\begin{align}
 \langle V_3V_2\rangle_*
 =\int_0^\infty\frac{dP}{\pi}\big[
 &C_{12P}C_{3\omega P}F^e_P(z)F^e_P(\bar z)
 +\widetilde C_{12P}\widetilde C_{3\omega P}F^o_P(z)F^o_P(\bar z)\big].
 \label{eq:fourws-spectrum}
\end{align}
Here \(C_{12P}=C(\omega_1,\omega_2,P)\), and
\(\widetilde C_{12P}\) is defined in the same way. The blocks have intermediate weight \(h_P=(1+P^2)/2\). The labels \(e\) and \(o\) refer to even and odd superconformal descendants. The corresponding expressions for the other three terms in \eqref{eq:fourws-J} are given in~\ncite{Balthazar:2022atu}. We use the same continued energies in the \(z\) and \(\bar z\) blocks. The insertions can collide at \(z=0,1,\infty\). Near these points
we use \(t=z,1-z,1/z\), respectively, including the Jacobian when \(t=1/z\). For a term \(a|t|^{2\lambda-2}d^2t\) that is independent of the angle of \(t\), we subtract it in a disk \(|t|<r\) and add back its integral
\begin{equation}
 2\pi a\int_0^r d\rho\,\rho^{2\lambda-1}
     =\pi a\,\frac{r^{2\lambda}}{\lambda}.
\end{equation}

The integral converges for \(\Re\lambda>0\), and we use its
continuation elsewhere with the same prescription at threshold.

\begin{figure}[!htb]
  \centering
  \definecolor{pathblue}{RGB}{28,76,125}
  \definecolor{polered}{RGB}{171,60,31}
  \begin{tikzpicture}[
    x=.0455\linewidth, y=1cm, font=\footnotesize, line cap=round,
    axis/.style={black!55, line width=.45pt, -{Stealth[length=1.6mm]}},
    pathP/.style={pathblue, line width=1.05pt},
    forward/.style={pathP, -{Stealth[length=2.1mm,width=1.7mm]}},
    motion/.style={polered, line width=.7pt, -{Stealth[length=1.7mm]}},
    panel/.style={anchor=base, font=\footnotesize},
    pole/.pic={
      \draw[polered,line width=1.05pt]
        (-2.35pt,-2.35pt) -- (2.35pt,2.35pt)
        (-2.35pt,2.35pt) -- (2.35pt,-2.35pt);
    }]
    \foreach \shiftP in {0,7.35}{
      \begin{scope}[shift={(\shiftP,0)}]
        \draw[axis] (0,-1.20) -- (0,1.48)
          node[below right=1pt,text=black] {$\mathrm{Im}\,P$};
        \draw[black!55,line width=.45pt] (-.4,0) -- (6,0)
          node[below left=2pt,text=black] {$\mathrm{Re}\,P$};
        \node[below left=1pt] at (0,0) {$0$};
        \draw[forward] (0,0) -- (.96,0);
        \draw[forward] (4.94,0) -- (6,0);
      \end{scope}
    }
    \draw[pathP] (.91,0) -- (4.94,0);
    \node[above=2pt,pathblue] at (3,0) {$\mathcal C_0$};
    \pic at (3,-.72) {pole};
    \node[right=3pt,polered] at (3,-.72) {$P_*$};
    \node[panel] at (2.85,-1.85) {(a) Original contour};
    \begin{scope}[shift={(7.35,0)}]
      \draw[motion,densely dashed] (3,-.72) -- (3,.36);
      \pic at (3,.56) {pole};
      \node[right=3pt,polered] at (3,.56) {$P_*$};
      \draw[pathP] (.91,0) -- (1.06,0)
        .. controls (1.90,0) and (1.48,1.16) .. (3,1.16)
        .. controls (4.52,1.16) and (4.10,0) .. (4.94,0);
      \node[above=1pt,pathblue] at (3,1.16) {$\mathcal C$};
      \node[panel] at (2.85,-1.85) {(b) Deformed contour};
    \end{scope}
    \begin{scope}[shift={(14.70,0)}]
      \draw[black!60,dashed,line width=.7pt] (.50,0)
        .. controls (1.55,0) and (1.00,-1.36) .. (3,-1.36)
        .. controls (5.00,-1.36) and (4.45,0) .. (5.50,0);
      \node[black!75] at (5.38,-1.06) {$\mathcal C'$};
      \draw[forward] (0,0) -- (6,0);
      \draw[forward] (.35,0) -- (1.45,0);
      \node[above=2pt,pathblue] at (1.10,0) {$\mathcal C$};
      \fill[pathblue] (3,0) circle (1.7pt);
      \node[below left=1pt] at (3,0) {$\omega_3$};
      \pic at (3,.83) {pole};
      \pic at (3,-.83) {pole};
      \node[right=3pt,polered] at (3,.83) {$P_+$};
      \node[right=3pt,polered] at (3,-.83) {$P_-$};
      \draw[motion] (3,.66) -- (3,.12);
      \draw[motion] (3,-.66) -- (3,-.12);
      \node[panel] at (3,-1.85) {(c) Pinch as \(\omega\to i\)};
    \end{scope}
  \end{tikzpicture}
  \caption[Deformation and pinch of the \(P\) contour.]{Panels (a) and (b)
    show how we keep the contour above \(P_*\) as the pole crosses the
    real axis. In (c) the poles \(P_-=P_*\) and \(P_+\) approach
    \(P=\omega_3\) from opposite sides of \(\mathcal C\). Only \(P_-\)
    lies between \(\mathcal C\) and the dashed contour \(\mathcal C'\).}
  \label{fig:fourws-P-contour}
\end{figure}
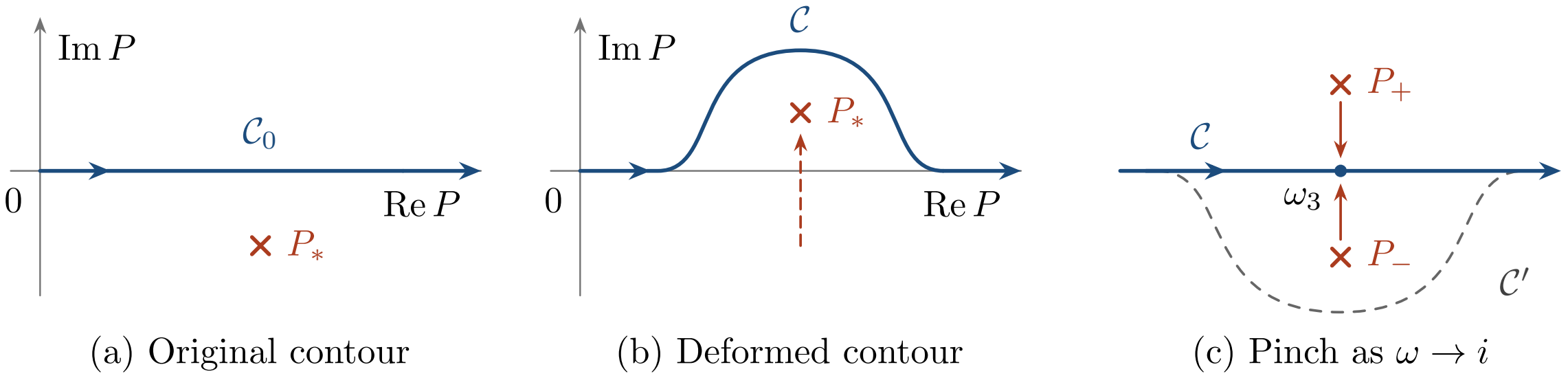

\paragraph{The contour for the Liouville momentum.}
For real external energies the \(P\) integral in \eqref{eq:fourws-spectrum}
runs along the positive real axis \(\mathcal C_0\). Consider the even
term at fixed \(z\) and \(\bar z\). The denominator of \(C_{3\omega P}\)
in \eqref{eq:NS-structure-constants} contains
\(\Upsilon_{\rm NS}(1+i(\omega+\omega_3-P))\). Since
\(\Upsilon_{\rm NS}(0)=0\), we have a pole at
\[
  P_*=\omega+\omega_3-i,\qquad
  \operatorname{Im}P_*=\operatorname{Im}(\omega+\omega_3)-1 .
\]
The pole initially lies below \(\mathcal C_0\). For
\(\operatorname{Re}P_*>0\), it reaches the integration path when
\(\operatorname{Im}(\omega+\omega_3)=1\). As the pole moves up, we
deform \(\mathcal C_0\) to \(\mathcal C\) so that the path continues
to pass above it, as shown in Fig.~\ref{fig:fourws-P-contour}(a,b).

Suppose \(P_*\) is a simple pole and no other pole lies between the
two contours. Following \(\mathcal C\) from \(0\) to \(+\infty\)
and returning along
\(\mathcal C_0\), we go clockwise around \(P_*\). The residue theorem
then gives
\begin{equation}
  \begin{aligned}
    I_e(\mathcal C)
    &=\int_{\mathcal C}\frac{dP}{\pi}\,
      C_{12P}C_{3\omega P}F_P^e(z)F_P^e(\bar z)\\
    &=\int_0^\infty\frac{dP}{\pi}\,
      C_{12P}C_{3\omega P}F_P^e(z)F_P^e(\bar z)\\
    &\quad-2i\,C_{12P_*}F_{P_*}^e(z)F_{P_*}^e(\bar z)\,
      \operatorname*{Res}_{P=P_*} C_{3\omega P}.
  \end{aligned}
  \label{eq:fourws-contour}
\end{equation}
Both integrals are evaluated at the same continued energies.
The clockwise orientation gives \(-2\pi i\), and the measure
\(dP/\pi\) leaves the factor \(-2i\).

To see how the pinch in Fig.~\ref{fig:fourws-P-contour}(c) arises,
set \(\omega=i(1-\epsilon)\) with \(\epsilon>0\) and keep \(\omega_3\)
fixed. The two relevant poles of \(C_{3\omega P}\) are
\[
  P_-=P_*=\omega_3+\omega-i=\omega_3-i\epsilon,\qquad
  P_+=\omega_3-\omega+i=\omega_3+i\epsilon .
\]
Energy conservation gives \(i-\omega_1-\omega_2=P_+\), so
\(C_{12P}\) also has a pole at \(P_+\). For generic outgoing energies
the product \(C_{12P}C_{3\omega P}\) thus has a simple pole at \(P_-\)
and a double pole at \(P_+\). As \(\epsilon\to0^+\) the poles pinch
the contour at \(P=\omega_3\)~\ncite{Balthazar:2022atu}.

\paragraph{Dependence on the external energies.}
We use the integrated NS Coulomb-gas
result~\ncite{Abdalla:1991dz,DiFrancesco:1991daf}. The four Liouville
charges are \(\alpha_a=1+i\nu_a\), where
\((\nu_0,\nu_1,\nu_2,\nu_3)=(\omega,\omega_1,\omega_2,\omega_3)\).
The sign of the time momentum changes between incoming and outgoing
states. The Liouville charges use the positive energy magnitudes
for all four states. At \(b=1\) the screening number is
\begin{equation}
 s=Q-\sum_{a=0}^3\alpha_a
   =2-\big[4+i(\omega+\omega_1+\omega_2+\omega_3)\big]
   =-2-2i\omega .
 \label{eq:fourws-screen}
\end{equation}
Write the Liouville interaction as
\(\mu_{\rm bare}e^{\phi_0}\mathcal V\), where \(\phi_0\) is the
constant part of the Liouville field and \(\mathcal V\) contains
the rest. Setting \(t=\mu_{\rm bare}\mathcal V e^{\phi_0}\)
gives~\ncite{Goulian:1990qr}
\begin{align}
\begin{split}
 \int_{\mathbb R}d\phi_0\,
   e^{-s\phi_0-\mu_{\rm bare}\mathcal V e^{\phi_0}}
 &=(\mu_{\rm bare}\mathcal V)^s
    \int_0^\infty dt\,t^{-s-1}e^{-t}\\&
 =(\mu_{\rm bare}\mathcal V)^s\Gamma(-s).
\end{split}
\end{align}

At \(s=m\), for a nonnegative integer \(m\), the pole of
\(\Gamma(-s)\) selects the correlator with \(m\) screening
insertions. After integrating over the fermionic coordinates,
the residue is proportional to
\begin{equation}
 \int d^2z\,\prod_{r=1}^{m}d^2w_r\,
 \prod_{\substack{a<b\\a,b\,{\rm finite}}}|z_a-z_b|^{2L_{ab}}\,
 \operatorname{Pf}M_{\mathcal S}(z)\,
 \operatorname{Pf}M_{\mathcal S}(\bar z),\qquad
 L_{ab}=-e_ae_b-\alpha_a\alpha_b .
 \label{eq:fourws-pf}
\end{equation}
where, $\text{Pf} $ denotes the Pfaffian factor.
Each screening has \((e,\alpha)=(0,1)\). The set
\(\mathcal S=\{1,z,w_1,\ldots,w_m\}\) lists the positions of the top components. The matrix entries are \(M_{ab}=L_{ab}/(z_a-z_b)\)
for \(a\ne b\), with \(M_{aa}=0\). The two Pfaffians count the fermion pairings in the two chiralities, so \(m+2\) must be even. For general energies \(s\) is complex. We use the continuation of the integrated sphere correlator from~\ncite{Abdalla:1991dz}. At fixed external momenta, with renormalized cosmological constant
\(\mu_L\) and renormalized NS vertices, this gives
\begin{align}
\begin{split}
 &\mathcal A_N^{\rm CG,ren}
 =\partial_{\mu_L}^{\,N-3}\mu_L^{s+N-3},\\&
 \mathcal A_4^{\rm CG,ren}
 =(s+1)\mu_L^s
 =-(1+2i\omega)\mu_L^{-2-2i\omega}.
 \label{eq:fourws-cg}
 \end{split}
\end{align}

The zero-mode integral determines the power of \(\mu_L\).
The integrated result supplies the factor \(s+1\). We can also
see the same energy dependence in the Euclidean four-point
factor \(\sum_{j=1}^3|k_0+k_j|-1\) at critical matter
charge~\ncite{Kutasov:2004fg,DiFrancesco:1991daf}. For \(k_j>0\)
write \(k_0=-k\), with \(k=\sum_j k_j\). Then \(k_j<k\) and
\begin{align}
    \sum_j|k_0+k_j|-1=\sum_j(k-k_j)-1=2k-1
\end{align}
This expression holds for every allowed division of \(k\) among
the three outgoing states. Continuing \(k_j\to-i\omega_j\) gives
\(-(1+2i\omega)\). To relate the renormalized result to the scattering states, define
\begin{align}\gamma(u)=\frac{\Gamma(u)}{\Gamma(1-u)},\,\,\,\,
g(y)=\frac{\Gamma(1+y)}{\Gamma(1-y)}.\end{align}
Each external tachyon gives the factor~\ncite{DiFrancesco:1991ocm,Balthazar:2017mxh}
\begin{equation}
 \gamma(1+i\nu)=(-i\nu)\,g(i\nu).
\end{equation}

For real \(\nu\), \(g(i\nu)\) is a phase. We absorb it and
\(\mu_L^{-2i\omega}\) into the scattering states and include
the remaining constant scale in \(\mathcal N_4\). The
amplitude then has the form
\begin{equation}
 \mathcal A^{(0)}_{\mathbfcal{T}\mathbfcal{T}\mathbfcal{T}\mathbfcal{T}}
 =\mathcal N_4\ \omega\omega_1\omega_2\omega_3(1+2i\omega).
 \label{eq:fourws-shape}
\end{equation}
We fix the phases on the real energy axis and continue the
external factors analytically. The value at \(\omega=i\) fixes
\(\mathcal N_4\) in the convention of \eqref{eq:master}.
\paragraph{Normalization at \texorpdfstring{\(\omega=i\)}{omega = i}.}
At \(\omega=i\), \eqref{eq:fourws-screen} gives \(s=0\) and the
incoming Liouville weight vanishes. To take the limit, we first
move the contour below \(P_-\), keeping \(\epsilon>0\).
We choose the dashed contour \(\mathcal C'\) in
Fig.~\ref{fig:fourws-P-contour}(c) to stay a fixed distance from
\(\omega_3\) as \(\epsilon\to0^+\). Applying the residue theorem
as in \eqref{eq:fourws-contour}, we find
\[
  I_e(\mathcal C)=I_e(\mathcal C')
  -2i\,F^e_{P_-}(z)F^e_{P_-}(\bar z)\,
     \operatorname*{Res}_{P=P_-}\!\left(C_{3\omega P}C_{12P}\right).
\]
On \(\mathcal C'\), \(C_{3\omega P}\) has a double zero at \(\omega=i\),
so \(I_e(\mathcal C')\) vanishes in the limit. The odd structure
constant \(\widetilde C_{3\omega P}\) has the same zero and no pinch.
As in Eq.~(4.12) of Ref.~\ncite{Balthazar:2022atu}, only the residue
contributes to the coefficient of the two blocks,
\begin{equation}
 \mathcal R=-2i\lim_{\omega\to i}
   \operatorname*{Res}_{P=P_*}(C_{3\omega P}C_{12P}),
 \qquad P_*=\omega+\omega_3-i .
\end{equation}
Set \(x=i\omega\), \(y_j=i\omega_j\), \(\Delta=1+x\) and \(p=iP\).
For \(\omega=i(1-\epsilon)\) we have \(\Delta=\epsilon\) and
\(p_*=y_3+\Delta\). With \(u,v,w\) equal to \(i\) times the
three momentum arguments, the even structure constant is
\begin{equation}
 C(u,v,w)=\frac{i}{2}
 \frac{{H}(u){H}(v){H}(w)}
 {\mathbfcal{U}(1+u+v+w)\mathbfcal{U}(1-u+v+w)\mathbfcal{U}(1+u-v+w)\mathbfcal{U}(1+u+v-w)},
\end{equation}
where
\begin{align}
\begin{split}
    &\mathbfcal{U}=\Upsilon_{\rm NS},\,\, H(y)=g(y)\mathbfcal{U}(2y),\\&
\mathbfcal{U}(2-t)=\mathbfcal{U}(t),\,\, \mathbfcal{U}(2+2y)=-g(y)^2\mathbfcal{U}(2y),\,\, \mathbfcal{U}'(0)=1/2.
\end{split}
\end{align}
The first pole comes from \(\mathbfcal U(1+x+y_3-p)\).
For the second factor, the vanishing denominator is
\(\mathbfcal U(1+y_1+y_2+p_*)=\mathbfcal U(2{\Delta})\).
Using the identities above and \(dp/dP=i\), we obtain
\begin{align}
\begin{split}
 &\text{Res}_{P=P_*}C_{3\omega P}
   =-\frac{g(p_*)}{2\mathbfcal{U}'(0)g(x)g(y_3)}=-{\Delta}+O({\Delta}^2),\\& C_{12P_*}
   =-\frac{i}{2{\Delta}\prod_{j=1}^3g(y_j)}+O(1),\,\,\,\,
 \mathcal R=\frac{1}{\prod_{j=1}^3g(y_j)} .
 \label{eq:res}
 \end{split}
\end{align}
The factor of \(\Delta\) in the residue of \(C_{3\omega P}\) cancels
the \(1/\Delta\) in \(C_{12P_*}\). This gives a finite \(\mathcal R\).
A common sign change in the even structure constants leaves
their product unchanged. At the pinch, the primary block becomes
\(F=z^{-\alpha_1\alpha_2}(1-z)^{-\alpha_2\alpha_3}\), and the block
with two chiral descendants becomes \(\alpha_2\alpha_3 F/(1-z)\).
The four terms in \eqref{eq:fourws-J} now have the same dependence
on \(z\). Their coefficients add to
\begin{equation}
 N=(\omega_2\omega_3+\alpha_2\alpha_3)^2
   =[1+i(\omega_2+\omega_3)]^2=-\omega_1^2 .
\end{equation}
This is also the factor \(L_{23}^2\) in \eqref{eq:fourws-pf}
at \(m=0\). The integral in \eqref{eq:master} reduces to
\(\mathcal R N I_z\), with the following definition,
\begin{align}
\begin{split}
 I_z&=\int_{\mathbb C}d^2z\,
 |z|^{-2\omega_1\omega_2-2\alpha_1\alpha_2}
 |1-z|^{-2\omega_2\omega_3-2\alpha_2\alpha_3-2}\\&
 =\int_{\mathbb C}d^2z\,|z|^{2A-2}|1-z|^{2B-2};\,\,\,\, A=1+y_3,\quad B=y_1,\quad 1-A-B=1+y_2 .
 \label{eq:fourws-beta}
 \end{split}
\end{align}

We used \(y_1+y_2+y_3=-1\) to obtain \(A\) and \(B\). For \(\Re A,\Re B>0\) and \(\Re(A+B)<1\), introduce positive Schwinger parameters $t,u$ for the two factors in the integrand. Completing the square gives
\begin{align}
   \int d^2z\,e^{-t|z|^2-u|1-z|^2}=\pi \frac{e^{-tu/(t+u)}}{t+u} .
\end{align}
Set \(t=\ell v\) and \(u=\ell(1-v)\). Integrating
over \(\ell\) and then \(v\) gives
\begin{align}
\begin{split}
 I_z
 &=\frac{\pi}{\Gamma(1-A)\Gamma(1-B)}
   \int_0^1dv\,v^{-A}(1-v)^{-B}
   \int_0^\infty d\ell\,\ell^{-A-B}e^{-\ell v(1-v)}
   \\&=\frac{\pi\Gamma(1-A-B)}{\Gamma(1-A)\Gamma(1-B)}
   \int_0^1dv\,v^{B-1}(1-v)^{A-1}\\&
 =\pi\gamma(A)\gamma(B)\gamma(1-A-B)\\&=i\pi\,\frac{\omega_2\omega_3}{\omega_1}\prod_{j=1}^3g(i\omega_j).
 \label{eq:fourws-beta-value}
 \end{split}
\end{align}

In the last line we continue the beta integral and use the
gamma recurrence. The factors \(g(i\omega_j)\) cancel those
in the denominator of \(\mathcal R\) in \eqref{eq:res}.
We get \(\mathcal R N I_z=-i\pi\omega_1\omega_2\omega_3\), so
\eqref{eq:master} gives
\begin{equation}
 \left.\mathcal A^{(0)}_{\mathbfcal{T}\mathbfcal{T}\mathbfcal{T}\mathbfcal{T}}\right|_{\omega=i}
  =-\frac{\pi}{16}g_s^4 C_{S^2}\,\omega_1\omega_2\omega_3 .
 \label{eq:resfinal}
\end{equation}
At this point \(\omega(1+2i\omega)=-i\). Substituting the
resonance value into \eqref{eq:fourws-shape} fixes its constant
and gives the amplitude for positive real outgoing energies,
\begin{equation}
 \displaystyle
 \mathcal A^{(0)}_{\mathbfcal{T}\mathbfcal{T}\mathbfcal{T}\mathbfcal{T}}(\omega\mid\omega_1,\omega_2,\omega_3)
 =-\frac{i\pi}{16}\,g_s^4 C_{S^2}\,
       \omega\,\omega_1\omega_2\omega_3(1+2i\omega),\qquad
       \omega=\omega_1+\omega_2+\omega_3 .
 \label{eq:ws-four}
\end{equation}
As one can see, the result is symmetric in the three outgoing energies.

\paragraph{Comparison with matrix quantum mechanics.}
At the same positive energies, the reflection amplitude
\eqref{eq:tree-four} contains \(1-2i\omega\), the complex
conjugate of the worldsheet factor. Conjugation also changes
the overall phase, as in the convention following
\eqref{eq:physical-map}.
We divide out \(\omega\prod_j\omega_j\) and compare the absolute
values of the constant coefficients. With the same external state
normalization on both sides, we find
\begin{equation}
 \frac{\pi}{16}\,|g_s^4 C_{S^2}|=\frac{2}{\mu^2}.
 \label{eq:ws-four-match}
\end{equation}

Thus the worldsheet calculation gives the energy dependence,
and comparison with the matrix result fixes
\(\lvert g_s^4 C_{S^2}\rvert\).
\paragraph{NS-5 $(1\to 4)$ point amplitude.}
Similar to the computation of $NS-4$ point amplitude one can also compute the higher point amplitudes.
It is important to compute the five-point amplitude for tachyonic scattering in the NS sector, as this gives a test for matching the values of the constant of the sphere ($C_{S^2}$) and the value of the string coupling ($g_s$) by comparing it from the matrix quantum mechanics side. The computation is casted on Appendix~\ref{appF}. For reference we cast the result of the computation here,
\begin{align}
    \mathbfcal{A}^{(0)}_{1\to 4,\text{WS}}=\frac{i\pi^2}{64}g_s^5C_{S^2}\,\omega\prod_{j}\omega_j(1+2i\omega)(2+2i\omega)
\end{align}
\subsubsection{The \texorpdfstring{$1\to 1$}{1 to 1} amplitude at genus-1}
\begin{figure}
    \centering
    \includegraphics[width=0.5\linewidth]{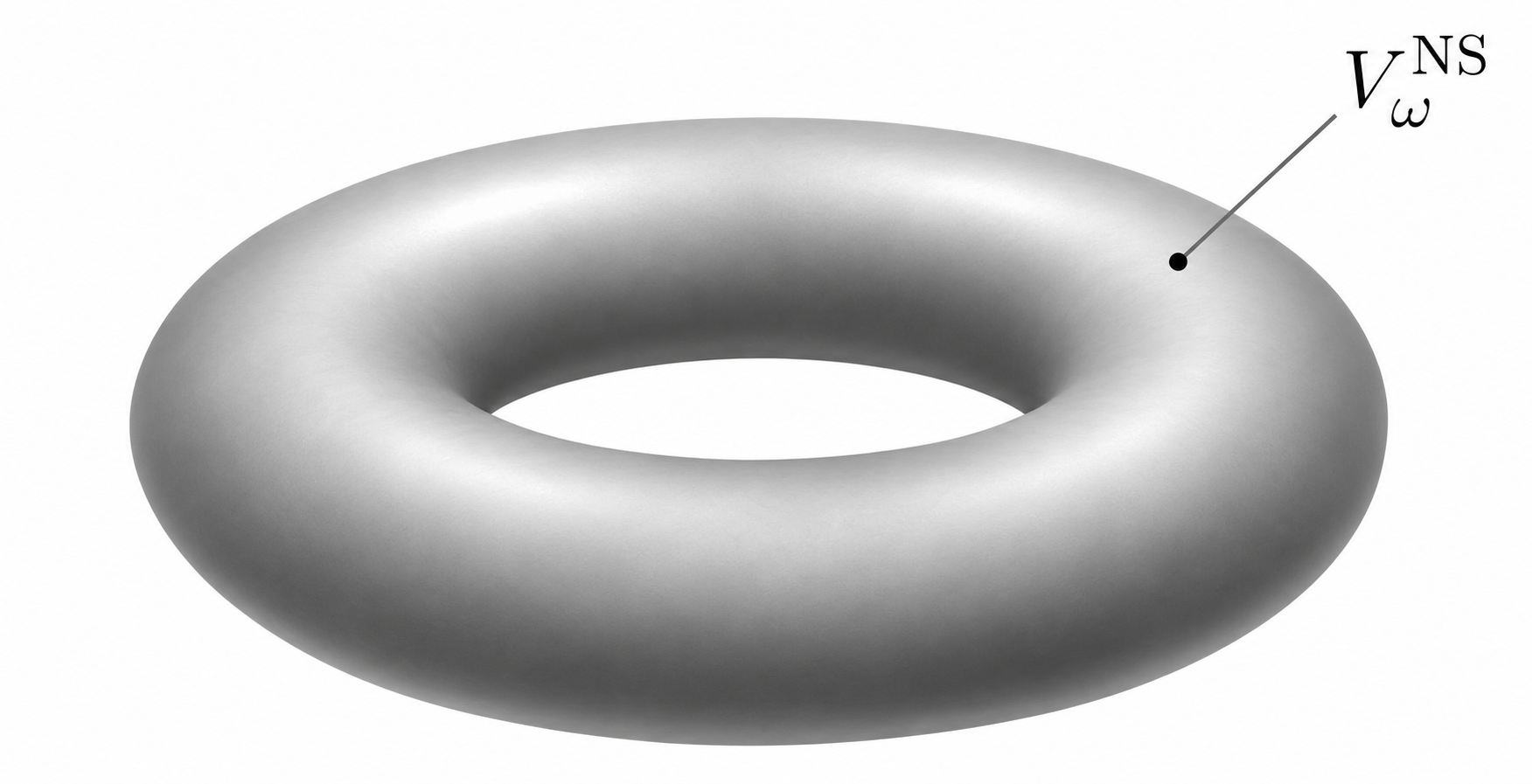}
    \caption{Torus one-point function with one-NS type vertex inserion.}
    \label{fig:5}
\end{figure}
One should note that in the below computation we just calculate the $\tilde{R}$-sector, as that is of different sign from the type-0B theory.
The weighted sum in the type-0 theory on torus is slightly different for type-0A/0B theories and given as follows~\ncite{Rangamani:2025wfa,Alvarez-Gaume:1986rcs},
\begin{align}
\begin{split}
    &\mathbfcal{A}^{0A,\sigma}(P)=C_{T^2}\bigg(\langle_{\sigma} V_P(0)\rangle_{NS}+\langle_{\sigma} V_P(0)\rangle_{\widetilde{NS}}+\langle _{\sigma}V_P(0)\rangle_{R}-{\sigma}\langle_{\sigma} V_P(0)\rangle_{\tilde R}\bigg)\\&
    \mathbfcal{A}^{0B,\sigma}(P)=C_{T^2}\bigg(\langle_{\sigma} V_P(0)\rangle_{NS}+\langle_{\sigma} V_P(0)\rangle_{\widetilde{NS}}+\langle _{\sigma}V_P(0)\rangle_{R}+{\sigma}\langle_{\sigma} V_P(0)\rangle_{\tilde R}\bigg)
    \end{split}
\end{align}
The one-loop correction to the amplitude from the worldsheet side for the type-0A theory {(Figure~\ref{fig:5})} is given by,
\begin{align}
\begin{split}
    \mathbfcal{A}_{1,1}^{0A}&=C_{T^2}N_{NS}
\int_{\mathcal{F}} d^{2}\tau
\int_{T^{2}(\tau)} \prod_{j=2}^{n} d^{2}z_j\,
\Biggl\langle
\mathcal{B}_{\bar{\tau}}\mathcal{B}_{\tau}\,
c\widetilde{c}(0)\,
\frac{1}{4} e^{{\varphi}} G^{\mathrm{m}}(x_1)
e^{{\widetilde{\varphi}}} \widetilde{G}^{\mathrm{m}}(\bar{x}_1)\\&\qquad\times e^{-{\varphi}-{\widetilde{\varphi}}} {\mathbfcal{T}}_{1}^{\mathrm{m}}(0)
\prod_{i=2}^{n} \frac{1}{4}
G_{-\frac{1}{2}}^{\mathrm{m}}
\widetilde{G}_{-\frac{1}{2}}^{\mathrm{m}}
{\mathbfcal{T}}_{i}^{\mathrm{m}}(z_i,\bar{z}_i)
\Biggr\rangle_{T^{2}(\tau),(+,+;+,+)}\,,\\&
     =C_{T^2}N_{NS}\int_{T^2(\tau)}d\tau d\bar\tau \bigg\langle\frac{1}{4}G^{m}_{-3/2}\tilde G^{m}_{-3/2} {\mathbfcal{T}}^m_1(0) \bigg\rangle_{++;++}\label{3.13r}
     \end{split}
\end{align}
where, ${\mathbfcal{T}}_1^m$ is a tachyonic vertex operator in the type-0A sector. The explanation why we take this specific combination in \eqref{3.13r} is given at the end of this section.

\noindent
As this is a one point amplitude at one loop, we can fix the position of one vertex operator at 0 and remove the integral over the location of the vertex operator. We have not added any sum over spin structures because we just want to compute the odd sector contribution, as that is the thing what differs between type-0A and type-0B theory in the NS sector. Every fermion has one left moving and one right moving chirality. The left mode is holomorphic and couples to $(\epsilon_L,\epsilon_R)$ and the right mode is antiholomorphic and couples to $(\tilde\epsilon_L,\tilde\epsilon_R)$. In the above integral we chose $(++;++)$ sector\footnote{The diagonal type-0 projections assign common spin structure to left and right moving modes. The relative weight is given by,
$\epsilon_{0B}(\delta)=1 ,\,\,\,\,\,\,\epsilon_{0A}(\delta)=(-1)^{\text{Arf($\delta$)}}$~\ncite{Seiberg:1986by}.}.

Now, we proceed to compute the amplitude in the type-0A theory, in which the correlation function can be broken into combination of the following terms,
\begin{align}
    e^{i\omega X_1^0}\bigg[F_1 \bar F_1 V_1+F_1 \bar \Xi_1-\bar F_1\Xi_1+Y_1\bigg]
\end{align}
with the following definitions,
\begin{align}
\begin{split}
   & \Lambda=G^{L}_{-1/2}V_{\omega},\,\,\,\,\, \bar\Lambda=\bar G^{L}_{-1/2}V_{\omega},\,\,\,\,W=G^{L}_{-1/2}\bar G^{L}_{-1/2}V_{\omega}\\&
    \Xi=G^{L}_{-3/2}V_{\omega},\,\,\,\, \bar\Xi=\bar G^{L}_{-3/2}V_{\omega},\,\,\,\,\, Y=G^{L}_{-3/2}\bar G^{L}_{-3/2}V_{\omega}
    \end{split}
\end{align}
{along with},
\begin{align}
\begin{split}
    &F_1=\omega\partial \psi_1^0-i\psi_1^0\partial X^0\\&\bar F_1=\omega\bar \partial \bar\psi_1^0-i\bar\psi_1^0\bar \partial X^0
    \end{split}
\end{align}
Now, due to the free bosonic one-point insertion (The computation is given in Appendix~\ref{appD}), its integral gives one delta function in energy, which makes the superLiouville vertex operator soft. Therefore, the integral in \eqref{3.13r} becomes,
\begin{align}
\begin{split}
    &\mathbfcal{A}_{1,1}^{0A}=\frac{C_{T^2}N_{NS}}{4}\int_{\mathcal{F}_0} d^2\tau(-\frac{\pi}{\sqrt{2\tau_2^3}})\,\delta(\omega)\underbrace{\langle V_{\omega}\rangle^{s.L}}_{\int_0^\infty dP\rho^{b=1}_R(P)C_{odd}(0,P,P)||q^{P^2}\mathcal{H}^V_{odd}(1,q,0,P)||^2}\\&
    =\frac{-\pi C_{T^2}N_{NS}}{4\sqrt{2}}\int_{\mathcal{F}_0} d^2\tau \frac{1}{4\pi\sqrt{2\tau_2^4}}=\frac{-C_{T^2}N_{NS}}{32}\int_{\mathcal{F}_0} \frac{d^2\tau}{\tau_2^2}\\&=-\frac{\pi C_{T^2}N_{NS} }{96}\label{3.17k}
    \end{split}
\end{align}
In obtaining the final line we used the standard result~\ncite{Polchinski:1998rq},
\begin{align}
    \int_{\mathcal{F}_0}\frac{d^2\tau}{\tau_2^2}=\frac{\pi}{3}
\end{align}
Now, to match the result obtained in \eqref{3.17k} with the matrix model result, we use,
\begin{align}
    2\times \bigg(-\frac{\pi C_{T^2}N_{NS} }{96}\bigg)=\frac{1}{16\mu^2}\implies C_{T^2}N_{NS}=-\frac{3}{\pi\mu^2}
\end{align}
In obtaining the result we used the super Liouville one point function, which is given in \ncite{Collier:2026bhh},
\begin{align}
    \langle V_{\omega}\rangle^{s.L}={\int_0^\infty dP\rho^{b=1}_R(P)C_{odd}(0,P,P)||q^{P^2}\mathcal{H}^V_{odd}(1,q,0,P)||^2}
\end{align}
where, $\mathcal{H}^V_{odd}$ is the elliptic conformal block for the super-Liouville theory.
\paragraph{Why do we choose the specific 3/2 {descendants} of the supercurrent?}
In the odd spin structure on the torus, the \(\beta\) and \(\gamma\)
zero modes render the naive superghost path integral divergent~\ncite{Verlinde:1987sd,Lechtenfeld:1989wu,Witten:2012bh}.
The collision limit \(x_i \to z_i\), in which a picture-changing
operator (PCO) approaches a vertex insertion, must therefore be
taken in the full correlator with the zero modes treated explicitly.
In the even spin structures, the same limit can be used to raise
the picture of each vertex independently. When evaluating the odd-spin superghost correlator, we take \(x_1\)
to be a local coordinate centered at the first vertex and replace
the matter supercurrent insertion by the contour mode that
generates the level-\(3/2\) descendant,
\begin{align}
   G^m(x_1) \;\longrightarrow\;
\oint_{x_1=0} \frac{dx_1}{2\pi i}\,\frac{G^m(x_1)}{x_1}
= G^m_{-3/2}. 
\end{align}

The type-0A minus type-0B amplitude cancels the contributions
common to the two theories. In our GSO convention, the
\(\widetilde{R}\) sector enters with opposite signs, so the difference is twice its contribution. Now, after discussing about the worldsheet side for both the theories we proceed to discuss the MQM description of type-0A/0B superstring theories. 
\section{Dual Matrix quantum mechanics}
\label{sec4}
In this section we discuss the MQM for two different string theories i.e type-0A and type-0B. The type 0B matrix quantum mechanics is discussed first and then we switch to the matrix quantum mechanics dual for type 0A model.
\subsection{{Type} 0B model}

The dual matrix model~\ncite{Takayanagi:2003sm,Douglas:2003up} is a $U(N)$ gauged matrix model, which has a {Hamiltonian} $H=\frac{1}{2}(P^2-X^2)$, where $X$ is a $N\times N$ {Hermitian} matrix, of which we take the large-N limit. $P$ reflects the conjugate momentum matrix. In $c=1$ matrix quantum mechanics and type-0B superstring the matrix quantum mechanics is described by the inverted harmonic oscillator whose energy is filled up upto $-\mu$. This turns out to be the ground state configuration and one can look for finite excitations thereof. The $c=1$ matrix quantum mechanics is very similar but only one side of the inverted well is filled. The string coupling $g_s$ turns out to be proportional to $-\frac{1}{\mu}$. The decoupled asymptotic states on both side of the sea is given by, the following linear combinations,
\begin{align}
    {\mathsf{L}}_{\omega}=\mathbfcal{T}_{\omega}^{\pm}-{\mathsf{A}}_{\omega}^{\pm},\,\,\,\,\,\,\,\,\,\,\,\,\,\,\,\,
     {\mathsf{R}}_{\omega}=\mathbfcal{T}_{\omega}^{\pm}+{\mathsf{A}}_{\omega}^{\pm}
\end{align}
with $\mathbfcal{T}_{\omega}^{\pm}$  being the tachyonic vertex operator and ${\mathsf{A}}_{\omega}^{\pm}$ being the axionic vertex operator and they are given by the following expression,
\begin{align}
\begin{split}
    &\mathbfcal{T}_{\omega}^{\pm}=g_s c\tilde c e^{-{\varphi}-{\tilde\varphi}}e^{\pm i\omega X^0}V_{P=\omega}\\&
    {\mathsf{A}}_{\omega}^{\pm}=g_s\omega c\tilde c e^{-\frac{{\varphi}}{2}-\frac{{\tilde\varphi}}{2}}e^{\pm i\omega X^0}A^{\pm}_{P=\omega}
    \end{split}
\end{align}
One can identify the operator $V_P$ as the free field vertex {operator} in the asymptotic limit $\phi\to -\infty$ of the target space Liouville theory.\footnote{The explicit form of the operator is given by, \begin{align}
    V_P\sim S_{NS}(P)^{-1/2}e^{(Q/2+iP)\phi}+S_{NS}(P)^{1/2}e^{(Q/2-iP)\phi}.
\end{align}
One should be careful that, this is a $NS$ sector primary operator. In case of the $R$ sector primary vertex operators it is given by,
\begin{align}
\begin{split}
  &  V_{P}^{R,+}\sim\sigma^{1}\bigg(S_R(P)^{-1/2}e^{(Q/2+iP)\phi}+ S_R(P)^{1/2}e^{(Q/2-iP)\phi}\bigg) \\&
     V_{P}^{R,-}\sim\mu^{1}\bigg(S_R(P)^{-1/2}e^{(Q/2+iP)\phi}- S_R(P)^{1/2}e^{(Q/2-iP)\phi}\bigg) 
     \end{split}
\end{align}
where, $\mu^1$ is a disorder operator in the fermionic sector of the $\mathcal{N}=1$ super-Liouville CFT.\begin{align}
\begin{split}
  &  A_{P}^{+}\sim S^{+}\tilde S^{+} S(P)^{-1/2}e^{(Q/2+iP)\phi})+  S^{-}\tilde S^{-} S(P)^{1/2}e^{(Q/2-iP)\phi} \\&
     A_{P}^{-}\sim S^{-}\tilde S^{-} S(P)^{-1/2}e^{(Q/2+iP)\phi})+  S^{+}\tilde S^{+} S(P)^{1/2}e^{(Q/2-iP)\phi} 
     \end{split}
\end{align}}

The S-matrix of the collective modes was obtained in~\ncite{Moore:1991zv,DeWolfe:2003qf,Balthazar:2022atu}. In particular, the
S-matrix element of one specific collective mode reflects into multiple collective modes on one side of the fermi sea,
\begin{equation}
S_{1_{R/L}\to k_{R/L}}
(\omega,\omega_1,\ldots,\omega_k)
=
\delta\!\left(
\omega-\sum_{i=1}^{k}\omega_i
\right)
\mathcal{A}_{1_{R/L}\to k_{R/L}}
(\omega_1,\ldots,\omega_k),
\end{equation}
admits an asymptotic expansion in $\mu^{-1}$ of the form,
\begin{equation}
\mathbfcal{A}_{1_{R/L}\to k_{R/L}}
(\omega_1,\ldots,\omega_k)
=
\sum_{g=0}^{\infty}
\frac{1}{\mu^{k-1+2g}}\,
\mathbfcal{A}^{\mathrm{pert},(g)}_{1_{R/L}\to k_{R/L}}
(\omega_1,\ldots,\omega_k)
+
\mathcal{O}\!\left(e^{-2\pi\mu}\right).
\label{3.7u}
\end{equation}
This perturbative type-0B closed string amplitudes are identical to that of two copies of $c=1$ strings. For example, \ncite{Balthazar:2022atu},
\begin{equation}
\begin{aligned}
\mathbfcal{A}^{\mathrm{pert},(0)}_{1_R\to 2_R}
&=4i\omega\omega_1\omega_2,
\\
\mathbfcal{A}^{\mathrm{pert},(0)}_{1_R\to 3_R}
&=8i\omega\omega_1\omega_2\omega_3
\left(1+2i\omega\right),
\end{aligned}
\end{equation}
where we have included the factor of $\tfrac12$ coming from the rescaling of the energy-conserving delta function. The non-perturbative corrections of order $\mathcal{O}(e^{-2\pi\mu})$ on the right-hand side of \eqref{3.7u} comes out of D-instanton effects~\ncite{Balthazar:2022apu,Chakravarty:2022cgj,Sen:2022clw}. Next, we switch to discuss the MQM for type-0A superstrings.
\subsection{{Type} 0A model} 
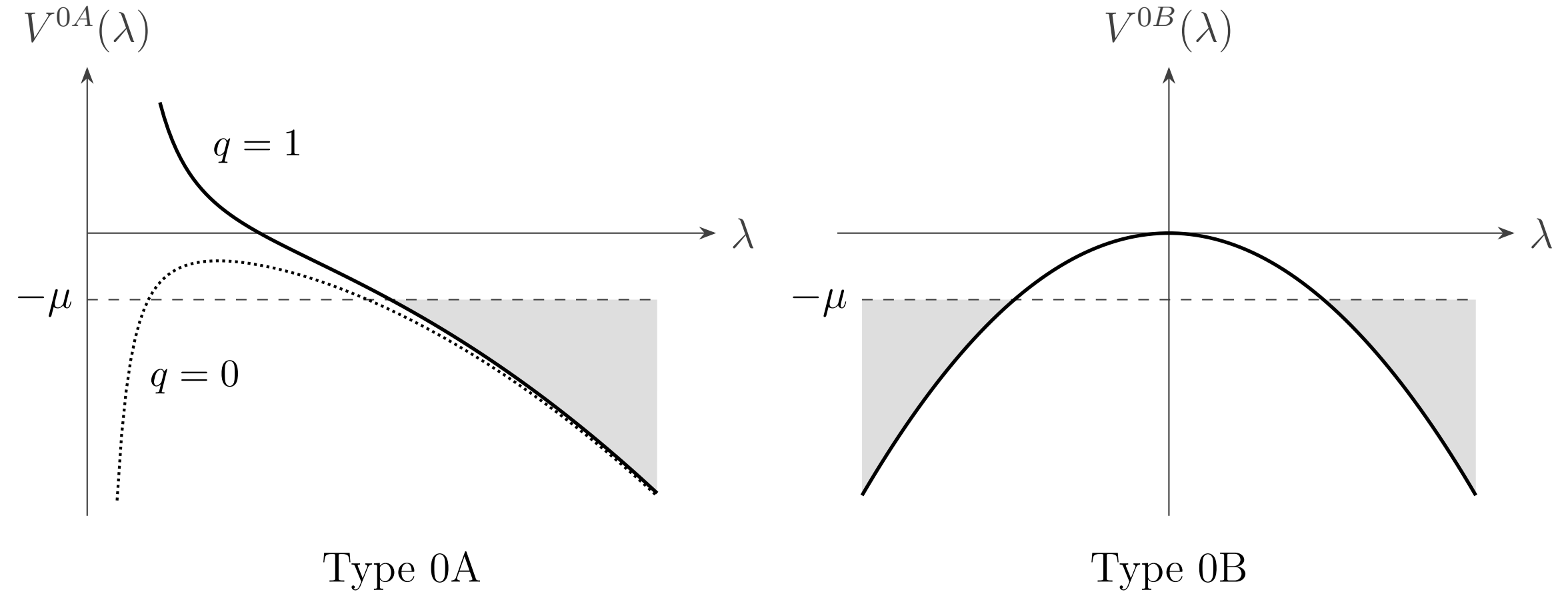
\begin{figure}[tbp]
\centering
\begin{tikzpicture}[x=1.3cm,y=1.1cm,>=Stealth]
 \fill[black!13] plot[domain=2.315:4.35,samples=40] (\x,{-\x*\x/8+3/(8*\x*\x)}) -- (4.35,-.6) -- cycle;
 \draw[->,black!75] (0,-2.55)--(0,1.5) node[above] {$V^{0A}(\lambda)$};
 \draw[->,black!75] (0,0)--(4.8,0) node[right] {$\lambda$};
 \draw[dashed,black!75] (0,-.6)--(4.35,-.6);
 \node[left] at (0,-.6) {$-\mu$};
 \draw[line width=1pt,domain=.555:4.35,samples=120] plot (\x,{-\x*\x/8+3/(8*\x*\x)});
 \draw[line width=.8pt,densely dotted,domain=.228:4.35,samples=120] plot (\x,{-\x*\x/8-1/(8*\x*\x)});
 \node[font=\small] at (1.3,.78) {$q=1$};
 \node[font=\small] at (.82,-1.3) {$q=0$};
 \node at (2.4,-3.05) {Type 0A};
\end{tikzpicture}\hfill
\begin{tikzpicture}[x=.7cm,y=1.1cm,>=Stealth]
 \fill[black!13] plot[domain=2.191:4.35,samples=30] (\x,{-(\x)*(\x)/8}) -- (4.35,-.6) -- cycle;
 \fill[black!13] plot[domain=-4.35:-2.191,samples=30] (\x,{-(\x)*(\x)/8}) -- (-4.35,-.6) -- cycle;
 \draw[->,black!75] (0,-2.55)--(0,1.5) node[above] {$V^{0B}(\lambda)$};
 \draw[->,black!75] (-4.7,0)--(4.9,0) node[right] {$\lambda$};
 \draw[dashed,black!75] (-4.35,-.6)--(4.35,-.6);
 \node[left] at (-4.35,-.6) {$-\mu$};
 \draw[line width=1pt,domain=-4.35:4.35,samples=100] plot (\x,{-(\x)*(\x)/8});
 \node at (0,-3.05) {Type 0B};
\end{tikzpicture}
    \caption{MQM potentials for type~0A (half-line {$\lambda>0$}) and type~0B (full line), in matched oscillator units. The dashed line illustrates a common Fermi level {and the shaded regions are the filled Fermi seas. The type~0A potential is drawn for $q=1$ (solid, with its Fermi sea) and for $q=0$ (dotted), where the inverse-square term is repulsive and attractive, respectively. For the type~0B theory the potential is very similar to the bosonic $c=1$ case, with both sides of the inverted well filled. In the type~0A theory the potential is different, and hence the associated spectral curve is expected to differ from two copies of the $c=1$ one.}}
    \label{fig:mqm-potentials}
\end{figure}

In this part we discuss the main focus of the paper i.e the MQM dual of the type-0A superstrings \ncite{Douglas:2003up,Gukov:2003yp,Yin:2003iv,Strominger:2003tm,Danielsson:2004xf,Maldacena:2005he}. The MQM potential is certainly different than the type-0B theory. Hence we expect the dual matrix model to have a different spectral curve structure and hence the spectral differentials are expected to differ than the $c=1$ bosonic counterpart. The MQM potential has extra $q$ dependent piece in the potential on top of the inverted harmonic part~\ncite{Jevicki:1993zg,Demeterfi:1993cm}. The potential is given by { Fig.~\eqref{fig:mqm-potentials}},
\begin{align}
    V^{0A}(\lambda)=-\frac{\lambda^2}{8}+\frac{q^2-1/4}{2\lambda^2}.
\end{align}

Now, we proceed to solve the wavefunction to explicitly derive the reflection and the transmission coefficients in this setup.
\subsubsection{Reduction to the Whittaker equation}
The stationary Schr\"odinger equation for type-0A theory is
\begin{equation}
 u''(r)+\left[
 \Omega^2r^2+2E-\frac{q^2-\tfrac14}{r^2}
 \right]u(r)=0.
 \label{eq:radialODE}
\end{equation}
Now setting,
\begin{equation}
 {\zeta}=i\Omega r^2,
 \qquad
 u(r)=r^{-1/2}w({\zeta}).
\end{equation}
Using $\partial_r {\zeta}=2{\zeta}/r$, the above equation becomes,
\begin{equation}
 \frac{d^2w}{d {\zeta}^2}
 +\left[
 -\frac14+\frac{\kappa}{{\zeta}}
 +\frac{\tfrac14-m^2}{{\zeta}^2}
 \right]w=0,
 \qquad
 \kappa=-\frac{i E}{2\Omega},
 \quad
 m=\frac q2.
 \label{eq:Whittaker}
\end{equation}
The regular solution is proportional to $M_{\kappa,m}({\zeta})$~\ncite{Olver:2010ouy}, with
\begin{equation}
 M_{\kappa,m}({\zeta})
 =e^{-{\zeta}/2}{\zeta}^{m+1/2}
 {}_1F_1\!\left(
 m-\kappa+\frac12;1+2m;{\zeta}
 \right).
 \label{eq:Mdef}
\end{equation}
Its small-$r$ behavior is $u\sim r^{q+1/2}$, so it automatically implements the chosen boundary condition, including the no logarithmic solution at $q=0$.

\noindent
\newpage
\textbf{Comments on the solution.}
\begin{itemize}
    \item 
The two large-$r$ terms of the confluent hypergeometric function are the incoming and outgoing WKB waves. Their coefficients contain $\Gamma(m+1/2\pm\kappa)^{-1}$. Once the flux normalization and a reference phase are chosen, their ratio gives the energy-dependent factor~\ncite{DeWolfe:2003qf}
\begin{equation}
 R_q(E)
 =e^{i\theta_{\rm ref}(E)}
 \frac{
 \Gamma\!\left(
 \frac{q+1}{2}+\frac{i E}{2\Omega}
 \right)}
 {
 \Gamma\!\left(
 \frac{q+1}{2}-\frac{i E}{2\Omega}
 \right)}.
 \label{eq:Rgeneral}
\end{equation}
Here $\theta_{\rm ref}$ includes the energy-linear choice of asymptotic coordinate, and may include an energy-independent phase. For real energy, the numerator and denominator are conjugates, hence $|R_q(E)|=1$. This is a one-channel unitary reflection problem. There is no second radial region into which a 0A eigenvalue can transmit.
\end{itemize}
\subsubsection{Matching the scattering {convention}}

From now through Section \ref{sec3}, set $\alpha'=2$
so that $2\Omega=1$. Define
\begin{equation}
 {a_q}=\frac{q+1}{2},
 \qquad
 F_q({E})=\frac{\Gamma({a_q}+i {E})}{\Gamma({a_q}-i {E})}.
 \label{eq:Fq}
\end{equation}
The reflection coefficient in \eqref{eq:Rgeneral} is given by,
\begin{equation}
 {R}_\mu(\epsilon)
 ={C_q}^{-i\epsilon}F_q(\epsilon-\mu),
 \qquad
 {C_q}
 =\left|\frac{q^2}{4}-\frac1{16}+\mu^2\right|.
 \label{eq:RMO}
\end{equation}
Here $\epsilon$ is energy relative to the Fermi surface, so the one-fermion energy measured from the oscillator top is $E=\epsilon-\mu$. The factor ${C_q}^{-i\epsilon}$ is an energy-linear reference phase. When its chosen scale vanishes, that particular phase convention degenerates; the gamma-function reflection problem itself need not be singular.\\ \par

Two separate kinds of phase occur in this discussion. The reference phase in \eqref{eq:RMO} belongs to the definition of a fermion asymptotic state. Leg-pole phases belong to the conversion of a density wave into a string tachyon. Both may be dropped from an energy-resolved multiplicity probability, but neither should be dropped without explanation from a position-space waveform or a time-delay calculation.

\section{The Matrix quantum mechanics side}
\label{sec5}
\subsection{The critical type 0A theory}
The worldsheet contains {free} timelike superfield, super Liouville theory and superconformal ghosts. Their central charges are given as follows,
\begin{align}
    c_{m}=\frac{3}{2}, \,\,\,c_{L}=\frac{3}{2}+3Q^2,\,\,\,c_{gh}=-15.
\end{align}
Criticality condition gives $Q=2=b+b^{-1}$ and $b=1$. Here, $\hat c_{m}=1$ means the free matter. For 2d quantum cosmology or interacting theories we have different choices of the potential in the timelike bosonic direction~\ncite{Rodriguez:2023kkl,Bautista:2019jau}. After projecting to the singlet sector the {Hamiltonian} of the type-0A theory in $\alpha'=2$ units is given by,
\begin{align}
    H=-\frac{1}{2}\frac{d^2}{d\lambda^2}-\frac{\lambda^2}{8}+\frac{q^2-1/4}{2\lambda^2}, \,\,\,\,\,\,\, \lambda>0, \,\,\,\,\,E_F=-\mu.
\end{align}

\subsection{The reflection integral}
Now, we proceed to compute the integrals of the reflection matrices to get the higher loop amplitudes from the $\mu$ expansion. Defining,
\begin{align}
 C_q&=\left|\mu^2+\frac{q^2}{4}-\frac1{16}\right|,\qquad
 a_q=\frac{1+q}{2},
 \label{eq:reflection}
\end{align} The reflection amplitude can be casted in a form,
\begin{align}
     R_\mu(\epsilon)&=C_q^{-i\epsilon}
 \frac{\Gamma(a_q+i\epsilon-i\mu)}
      {\Gamma(a_q-i\epsilon+i\mu)}
\end{align}
An energy-independent phase in $R_\mu$ cancels from the scattering integral.
For outgoing energies $\omega_j>0$, total energy $\omega=\sum_j\omega_j$,
and $\omega_S=\sum_{j\in S}\omega_j$, the exact expression for scattering amplitudes are given by~\ncite{Moore:1991zv,DeWolfe:2003qf},
\begin{equation}
 {A_N}(\omega\mid\omega_1,\ldots,\omega_N)
 =\sum_{S\subseteq[N]}(-1)^{|S|}
   \int_{\omega_S}^{\omega}d\xi\,
          R_\mu(\omega-\xi)R_\mu(-\xi)^*.
 \label{eq:MPR}
\end{equation}
The term $S=[N]$ has a zero-length integration interval.
For the spectral comparison we fix the following rephasing:
\begin{equation}
 \quad
 \mathbfcal{A}_N=\left(\frac{C_q}{\mu^2}\right)^{i\omega}A_N,
 \qquad
 {\widehat{R}_\mu}(\epsilon)=\mu^{-2i\epsilon}
 \frac{\Gamma(a_q+i\epsilon-i\mu)}
      {\Gamma(a_q-i\epsilon+i\mu)}.
 \label{eq:hat-phase}
\end{equation}
Equation~\eqref{eq:MPR} holds for $\mathbfcal{A}_N$ with $R_\mu$ replaced by
${\widehat{R}_\mu}$. This prescription is fixed before any residue comparison.
At $q=0$, $C_0=\mu^2-1/16$ for sufficiently large $\mu$. In the next subsection, we will compute the amplitude from the integrals of the reflection coefficients. 
\subsection{The elastic reflection integral}
 $\mathbf{N=1}$, For N=1 ~\eqref{eq:MPR} reduces to the following integral,
\begin{equation}
 \mathbfcal{A}_1(\omega)=\int_0^\omega d\xi\,
 \frac{{\widehat{R}_\mu}(\omega-\xi)}{{\widehat{R}_\mu}(-\xi)}.
 \label{eq:elastic-integral}
\end{equation}
We used unit modulus of the reflection coefficient on the real energy axis.
Introduce the centered variable $s=\xi-\omega/2$ and write
\begin{equation}
 \mathbfcal{A}_1=\int_{-\omega/2}^{\omega/2}d s\,I_\mu(s),
 \label{eq:centered}
\end{equation}
where, at $q=0$, the integral can be casted in the following way,
\begin{align}
 I_\mu(s)={}&\mu^{-2i\omega}
 \frac{\Gamma(\frac12-i(\mu+s-\frac\omega2))}
      {\Gamma(\frac12+i(\mu+s-\frac\omega2))}
 \frac{\Gamma(\frac12+i(\mu+s+\frac\omega2))}
      {\Gamma(\frac12-i(\mu+s+\frac\omega2))}.
 \label{eq:exact-I}
\end{align}\\
Centering the interval puts the endpoints at $s = \pm\omega/2$. The gamma arguments then depend on $\mu+s-\omega/2$ and $\mu+s+\omega/2$. This form exposes both a symmetric difference and the parity of the terms that will be integrated. Hence, the integrand is the ratio of gamma functions. We define a continuous logarithm as the difference between the logarithms of the following form\footnote{Stirling expansion at positive large $t$ gives,
\begin{equation}
 D(t)=-2i t(\log t-1)-\frac{i}{12t}
                   -\frac{7i}{1440t^3}+O(t^{-5}).
 \label{eq:D-stirling}
\end{equation}},
\begin{equation}
 D(t)=\log\Gamma(\tfrac12-i t)-\log\Gamma(\tfrac12+i t).
\end{equation}

In particular the logarithm of the integrand is given by,
\begin{align}
 \log I_\mu(s)=-2i\omega\log\mu
 +D(\mu+s-\omega/2)-D(\mu+s+\omega/2).
 \label{4.12r}
\end{align}
the first term in \eqref{4.12r} is the logarithm of the explicit phase $\mu-2i\omega$ in \eqref{eq:exact-I}. All other dependence is written as $D(t-\omega/2)-D(t+\omega/2)$, where $t=\mu+s$. Thus the two copies of the same function are evaluated on either side of $t$. For $t=\mu+s$, the symmetric Taylor expansion is for $t=\mu+s$,
\begin{align}
 D(t-\omega/2)-D(t+\omega/2)
 =-\omega D'(t)-\frac{\omega^3}{24}D'''(t)+\cdots.
\end{align}
Substituting~\eqref{eq:D-stirling} yields the following  perturbative form of the amplitudes,
\begin{equation}
 \log I_\mu(s)
 =2i\omega\log(1+s/\mu)
  -\frac{i\omega(\omega^2+1)}{12(\mu+s)^2}
  +O(\mu^{-4}).
\end{equation}
Now, to compile the loop expansion in $\mu $, we can expand them in order of $\mu$, to get the following expression,
\begin{align}
\begin{split}
 \log I_\mu(s)&=\frac{\mathcal{L}_1(s)}{\mu}
              +\frac{\mathcal{L}_2(s)}{\mu^2}+\frac{\mathcal{L}_3(s)}{\mu^3}
              +O(\mu^{-4}),
 \label{eq:L123}
 \end{split}
\end{align}
where, the expression of each term is given by,
\begin{align}
    \mathcal{L}_1(s)&=2i\omega s,\,\,\,\,\,\,\,\,
 \mathcal{L}_2(s)=-i\omega\left(s^2+\frac{\omega^2+1}{12}\right),\nonumber\\
 \mathcal{L}_3(s)&=i\omega\left(\frac{2s^3}{3}
                        +\frac{\omega^2+1}{6}s\right).
\end{align}
In order to get the original integrand, It is essential to exponentiate the logarithm. Through order $\mu^{-2}$,
\begin{equation}
 I_\mu(s)=1+\frac{2i\omega s}{\mu}
 +\frac1{\mu^2}\left[
 -2\omega^2s^2-i\omega\left(s^2+\frac{\omega^2+1}{12}\right)
 \right]+O(\mu^{-3}).
 \label{eq:I-expansion}
\end{equation}
Using the integrals,
\begin{equation}
 \int_{-\omega/2}^{\omega/2}d s=\omega,\qquad
 \int_{-\omega/2}^{\omega/2}s\,d s=0,\qquad
 \int_{-\omega/2}^{\omega/2}s^2\,d s=\frac{\omega^3}{12},
\end{equation}
we obtain,
\begin{equation}
 \quad
 \mathbfcal{A}_1=\omega-\frac1{\mu^2}
 \left[\frac{\omega^5}{6}
       +i\left(\frac{\omega^4}{6}+\frac{\omega^2}{12}\right)\right]
 +O(\mu^{-4}).\quad
 \label{eq:elastic-result}
\end{equation}
The coefficient of $\mu^{-3}$ in the integrand is
$\mathcal{L}_3+\mathcal{L}_1\mathcal{L}_2+\mathcal{L}_1^3/6$. It is odd in $s$ and integrates to zero, which explains
the stated remainder. The real term in~\eqref{eq:elastic-result} arises from
$\mathcal{L}_1^2/2$, while the $\frac{\omega^2}{12}$ term comes from the first quantum correction
in \textit{Stirling's expansion}. In the unrephased convention of~\eqref{eq:reflection},
\begin{align}
 A_1&=\left(1-\frac1{16\mu^2}\right)^{-i\omega}\mathbfcal{A}_1\nonumber\\
 &=\omega-\frac1{\mu^2}\left[
 \frac{\omega^5}{6}+i\left(\frac{\omega^4}{6}+\frac{\omega^2}{48}\right)
 \right]+O(\mu^{-4}).
 \label{eq:unhatted}
\end{align}
Thus, $\frac{1}{12}$ and $\frac{1}{48}$ refer to different fixed phase conventions.  After evaluating this we proceed to compute the higher point functions from the MQM side.

\subsection{Splitting amplitudes and a finite-difference identity}
$\mathbf{N=2}$ For $N=2$, {the total energy is $\omega=\omega_1+\omega_2$}.
If $F(\ell)=\int_\ell^{{\omega}} I(\xi)d\xi$, the subset sum is
$F(0)-F({\omega_1})-F({\omega_2})$. In the centered variable,
\begin{equation}
 {\mathcal{I}}[\psi]\equiv
 \left(\int_0^{{\omega}}-\int_{{\omega_1}}^{{\omega}}-\int_{{\omega_2}}^{{\omega}}\right)
 \psi(\xi-{\omega}/2)\,d\xi.
\end{equation}
Here and below ${\mathcal{I}}$ denotes this operation only.
It obeys
\begin{equation}
 {\mathcal{I}}[1]=0,\qquad {\mathcal{I}}[s]=-{\omega_1\omega_2},\qquad
 {\mathcal{I}}[s^3]=-\frac{{\omega_1\omega_2}}{4}({\omega}^2-2{\omega_1\omega_2}).
 \label{eq:subset-moments}
\end{equation}
To avoid a notational ambiguity, ${\mathcal{I}}[\psi]$ is an operation on {$\psi$}, not a string
amplitude. Applying it to the expansion of $I_\mu$ immediately gives the following expression,

\begin{equation}
 \begin{aligned}
 \mathbfcal{A}_2({\omega\mid\omega_1,\omega_2})
 ={}&-\frac{2i}{\mu}{\omega\omega_1\omega_2}
 -\frac{i {\omega\omega_1\omega_2}(1-i {\omega})}{6\mu^3}\\
 &\qquad\times\bigg[1+2({\omega_1^2+\omega_1\omega_2+\omega_2^2})-2i {\omega}({\omega_1^2+\omega_2^2})\bigg]
 +O(\mu^{-5}).
 \end{aligned}
 \label{eq:splitting-result}
\end{equation}
The algebra is short if the coefficient of $\mu^{-3}$ is organized as
$P s^3+Q s$, with
\begin{align}
 P&=2{\omega}^2+\frac{2i {\omega}}{3}-\frac{4i {\omega}^3}{3},\nonumber\\
 Q&=\frac{{\omega}^4+{\omega}^2}{6}+\frac{i {\omega}({\omega}^2+1)}{6}.
\end{align}
Its subset sum is $-{\omega_1\omega_2}[Q+P({\omega}^2-2{\omega_1\omega_2})/4]$, which factorizes as the second
term of~\eqref{eq:splitting-result}.

For $N=3$, the first nonzero term comes from the quadratic polynomial in
$\xi$ at order $\mu^{-2}$. The inclusion-exclusion sum gives
\begin{equation}
 \mathbfcal{A}_3(\omega\mid\omega_1,\omega_2,\omega_3)
 =-\frac{2i}{\mu^2}\omega\omega_1\omega_2\omega_3
                 (1-2i\omega)+O(\mu^{-4}).
 \label{eq:tree-four}
\end{equation}
The worldsheet comparison for this coefficient is given in \eqref{eq:ws-four}--\eqref{eq:ws-four-match}. It turns out that the genus-0 higher point amplitudes do not differ in the type-0A and type-0B theory. Though, the higher loop correction corresponding to higher genus differentials from the matrix integral side differs. This extra contribution comes out of the extra ramification points than the $c=1$ bosonic string.
\section{Matrix integral spectral curve}
\label{sec6}
In this section, we want to construct the differential from the spectral curve we propose to match the scattering amplitudes of the type-0A {superstring theory}, to prove a triality between matrix integrals, MQMs and the worldsheet.\\ \par

The Virasoro minimal string (VMS) and the complex Liouville string (CLS) are
two examples of noncritical worldsheet theories with double-scaled two-matrix descriptions \ncite{Collier:2023cyw,Collier:2024kmo,Collier:2024kwt,Collier:2024lys,Collier:2025pbm}. The formal starting point is the Hermitian
two-matrix integral~\ncite{Itzykson:1979fi,Daul:1993bg,Eynard:2002kg,Chekhov:2006vd},
\begin{equation}
    Z_N =
    \int_{\mathcal{H}_N \times \mathcal{H}_N}
    [dM_1]\,[dM_2]\,
    \exp\!\bigg[
        -N\,\operatorname{Tr}\!\left(
            V_1(M_1)+V_2(M_2)-M_1M_2
        \right)
    \bigg],
\end{equation}
where $\mathcal{H}_N$ is the real vector space of $N\times N$ Hermitian
matrices and $V_1,V_2$ are the matrix potentials.

At large $N$, the connected matrix correlators admit a topological expansion in powers of $1/N$~\ncite{tHooft:1973alw,Brezin:1977sv}. The double-scaling limit~\ncite{Brezin:1990rb,Douglas:1989ve,Gross:1989vs,DiFrancesco:1993cyw} sends $N$ to infinity while tuning the matrix couplings to a critical point and holding the appropriate scaling variables fixed. The resulting continuum expansion is expanded on worldsheet genus. Its coefficients are encoded by the spectral data $(\Sigma,x,y,B)$, where $\Sigma$ is the spectral surface, $x$ and $y$ are the spectral functions, and $B$ is the Bergman bidifferential. For simple ramification, the Eynard--Orantin topological recursion~\ncite{Eynard:2007kz,Eynard:2008we} computes the stable differentials $\omega_{g,n}$, with $2g-2+n>0$, by taking residues at the zeros of $dx$.\\ \par

In the covering coordinate used below, the proposed type-0A spectral curve has an additional family of zeros of $dx$ relative to the bosonic $c=1$ curve. This enlarged ramification set enters the residue sum that constructs $\omega_{g,n}$. To compare these differentials with the worldsheet results, we first isolate the momentum conservation factor.
Writing $\mathbf{p}=(p_1,\ldots,p_n)$ and $P=\sum_{i=1}^{n}p_i$, with
incoming and outgoing momenta assigned opposite signs, we have
\begin{equation}
\begin{aligned}
    s_{g,n}(\mathbf{p})
    &= \sum_{m\in\mathbb{Z}}
       e^{2\pi i mP}\,\widehat{s}_{g,n}(\mathbf{p}) \\
    &= \delta_{\mathbb{Z}}(P)\,\widehat{s}_{g,n}(\mathbf{p}),
    \qquad
    \delta_{\mathbb{Z}}(P)
    = \sum_{\ell\in\mathbb{Z}}\delta(P-\ell).
\end{aligned}
\end{equation}
The Fourier sum represents the Dirac comb in the distributional sense.
Restricting the total signed momentum $P$ to the first Brillouin zone $[-\tfrac12,\tfrac12)$ selects the term $\delta(P)$~\ncite{Collier:2026pxi}. The quantity to be matched to the worldsheet calculation is therefore the reduced amplitude $\widehat{s}_{g,n}$ evaluated on $P=0$. In the kinematic domain considered here, the reduced amplitude is polynomially bounded and pole-free.\\ \par

Here we compute the spectral differentials $\omega_{g,n}$ by topological
recursion and take a residue in each external variable. In
Part~II~\ncite{GhoshPal:Type0AII} we use the relation between topological
recursion and intersection numbers~\ncite{Eynard:2011ga,Chekhov:2017aot}
to write the same differentials as a sum over stable graphs.
At a regular point over $x=1$ the vertex integral involves the usual
$\psi$ and $\kappa$ classes. At a hard edge over $x=0$ we also insert
Norbury's class $\Theta_{g_v,n_v}$, where $g_v$ and $n_v$ are the genus
and valence of the vertex.

\subsection{Construction and local data}
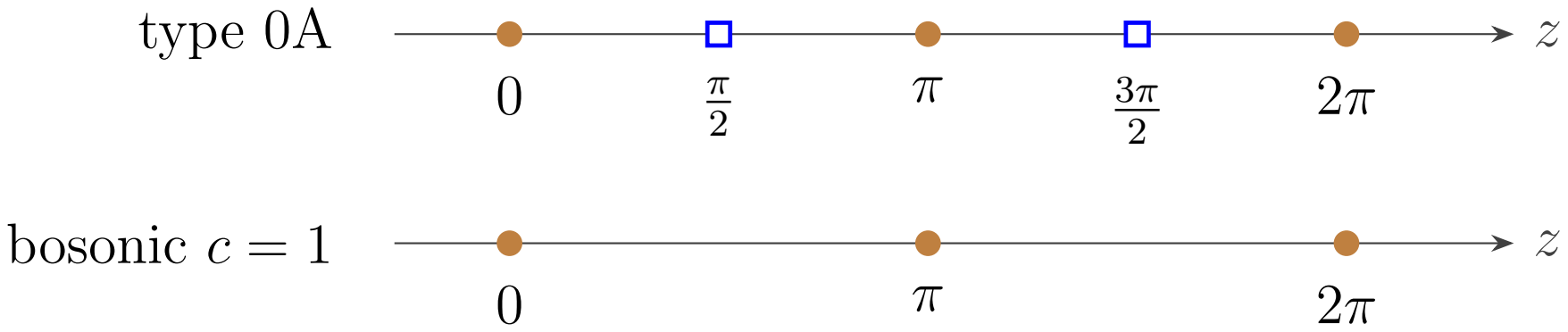
\begin{figure}[tbp]
\centering
\begin{tikzpicture}[x=1.55cm,y=1cm,>=Stealth]
 \node[anchor=east] at (-.75,0) {type 0A};
 \draw[->,black!75] (-.55,0)--(4.8,0) node[right] {$z$};
 \foreach \k/\l in {0/0,2/\pi,4/2\pi} {\fill[brown] (\k,0) circle (2.7pt); \node[below=5pt] at (\k,0) {$\l$};}
 \foreach \k/\l in {1/\tfrac{\pi}{2},3/\tfrac{3\pi}{2}} {\node[draw=blue,fill=white,line width=.9pt,rectangle,inner sep=2.4pt] at (\k,0) {}; \node[below=5pt] at (\k,0) {$\l$};}
 \node[anchor=east] at (-.75,-1.55) {bosonic $c=1$};
 \draw[->,black!75] (-.55,-1.55)--(4.8,-1.55) node[right] {$z$};
 \foreach \k/\l in {0/0,2/\pi,4/2\pi} {\fill[brown] (\k,-1.55) circle (2.7pt); \node[below=5pt] at (\k,-1.55) {$\l$};}
\end{tikzpicture}
    \caption{{Ramification points on the covering $z$-line. The regular points $a_m=\pi m$ (brown dots), where $y$ vanishes linearly, are common to the bosonic $c=1$ curve and to the type~0A curve. The hard edges $b_m=\pi(m+\tfrac12)$ (blue squares), where $y_A$ has a simple pole, are present only in the type~0A curve.}}
    \label{fig:ramification}
\end{figure}

The matrix integral spectral curve we define is the following,
\begin{equation}
 \quad x_A(z)=\cos^2z,\qquad y_A(z)=\sqrt2\tan z,\qquad
 B(z_1,z_2)=\frac{d z_1d z_2}{(z_1-z_2)^2},\qquad z\in\mathbb C.\quad
 \label{eq:curve}
\end{equation}
The bosonic data $x_c=2\sqrt2\cos z$, $y_c=\sin z$ of~\ncite{Collier:2026pxi}
are related by the canonical folding
\begin{equation}
 x_A=\frac{x_c^2}{8},\qquad y_A=\frac{4y_c}{x_c},\qquad
 y_Ad x_A=y_cd x_c.
 \label{eq:fold}
\end{equation}
Consequently
\begin{equation}
 \omega_{0,1}=-y_Ad x_A=\mathcal{C}\sin^2z\,d z,
 \qquad\mathcal{C}\equiv2\sqrt2,\qquad\omega_{0,2}=B.
 \label{eq:seeds}
\end{equation}
The ramification points of the spectral curve i.e the points where dx($z_{*}$)=0, are twice that of the bosonic spectral curve. The image obeys $x_Ay_A^2=2(1-x_A)$, but the image equation alone does not
define the construction. We retain $z\in\mathbb C$, the lifted ramification points and the obtained bidifferential. Quotienting to a rational image and replacing $B$ by a rational-coordinate would change the data. Since, $d x_A=-\sin(2z)d z$, define
\begin{equation}
 {\textcolor{brown}{\mathbfcal{R}}=\{a_m=\pi m:m\in\mathbb Z\}},\qquad
 {\textcolor{blue}{\mathbfcal{H}}=\{b_m=\pi(m+\tfrac12):m\in\mathbb Z\}},\qquad
\mathbfcal{V}=\textcolor{brown}{\mathbfcal{R}}\cup \textcolor{blue}{\mathbfcal{H}}.
\end{equation}
The \textcolor{brown}{brown} part is the regular contribution of the spectral curve. On the other hand, \textcolor{blue}{blue}-coloured part signifies the `hard' edge contribution~\ncite{Chekhov:2006cb,Chekhov:2017aot}. {The two families are shown in Fig.~\ref{fig:ramification}.}
The local involution at any $\alpha\in \mathbfcal{V}$ is
$\sigma_\alpha(z)=2\alpha-z$. At a regular point $z=a_m+w$,
$y_A=\sqrt2w+O(w^3)$ and $\omega_{0,1}=\mathcal{C} w^2d w+O(w^4)d w$.
At a hard edge $z=b_m+w$, $y_A=-\sqrt2/w+O(w)$ and
$\omega_{0,1}=\mathcal{C}d w+O(w^2)d w$.

\subsection{Recursion and the momentum transform}
We use the hard-edge version of topological recursion~\ncite{Chekhov:2017aot,Do:2014ncn} with sign convention
$\omega_{0,1}=-yd x$. The kernel is,
\begin{equation}
 K_\alpha(z_0,z)=\frac{d z_0}{4\mathcal{C}\sin^2z\,d z}
 \left[\frac1{z_0-z}-\frac1{z_0-\sigma_\alpha(z)}\right].
 \label{eq:kernel}
\end{equation}
For stable curves of genus-$g$ and $n$-marked points $(g,n)$ we write the following recursion relation,

\begin{align}
 \omega^A_{g,n}(z_0,\mathbf{z})
 =\sum_{\alpha\in \mathbfcal{V}}\text{Res}_{z=\alpha} K_\alpha(z_0,z)
 \Big[&\omega^A_{g-1,n+1}(z,\sigma_\alpha(z),\mathbf{z})\nonumber\\
 &+\sum_{h,I}^{ \text{stable}}
 \omega^A_{h,1+|I|}(z,\mathbf{z}_I)
 \omega^A_{g-h,n-|I|}(\sigma_\alpha(z),\mathbf{z}_{I^c})\Big].
 \label{eq:TR}
\end{align}
The first term is absent for $g=0$; the stable sum excludes factors $\omega_{0,1}$ but includes $B=\omega_{0,2}$. The proposed external transform is
\begin{equation}
 \mathbfcal{S}^A_{g,n}( p)=
 \prod_{j=1}^n\left[
  \sum_{\alpha\in \mathbfcal{V}}\text{Res}_{z_j=\alpha}
  \frac{i e^{2i p_jz_j}}{\sqrt2p_j}\right]
  \omega^A_{g,n}( z).
 \label{eq:residue-map}
\end{equation}
After restricting to the physical momentum-conserving sector in the first Brillouin zone, let $\hat s^A_{g,n}$ denote the coefficient of
$\delta(\sum_jp_j)$. Piecewise Euclidean polynomials are continued from the specified region, rather than continuing absolute-value signs literally.
For the channels studied here the proposed Lorentzian dictionary is,
\begin{equation}
 \mathbfcal{A}_N\ \stackrel{\rm proposal}{=}\ 
 -i\omega\prod_{j=1}^N\omega_j\sum_{g\ge0}2^{1-g}\mu^{1-N-2g}
 \hat s^A_{g,N+1}(i\omega_1,\ldots,i\omega_N,-i\omega).
 \label{eq:physical-map}
\end{equation}
This fixes an orientation and an overall state convention. The factor $2^{1-g}$ is equivalently obtained by translating the bosonic collective
amplitude as $\tfrac12A_c(2\omega\mid2 \mathbf{\omega};2\mu)^*$.
Equation~\eqref{eq:physical-map} is not claimed as a theorem for all $g,N$.
\section{Explicit spectral differentials and residues}
\label{sec7}

\subsection{Tree-level correlators}
\paragraph{Sphere three point differential}
At a hard edge the kernel is $O(w)$ and the tree recursion integrand has no pole: the lower tree correlators have poles only at regular points. This gives an induction showing that the stable genus-zero differentials coincide with those of the bosonic covering curve. In particular,
\begin{equation}
 \omega^A_{0,3}=-\frac{1}{\mathcal{C}}
 \sum_{a\in \textcolor{brown}{\mathbfcal{R}}}\prod_{j=1}^3\frac{d z_j}{(z_j-a)^2}.
 \label{eq:w03}
\end{equation}
The elementary leg residues are
\begin{align}
 \text{Res}_{z=\alpha}\frac{i e^{2i pz}}{\sqrt2p}
             \frac{d z}{(z-\alpha)^2}
   &=-\sqrt2e^{2i p\alpha},\nonumber\\
 \text{Res}_{z=\alpha}\frac{i e^{2i pz}}{\sqrt2p}
             \frac{d z}{(z-\alpha)^4}
   &=\frac{4p^2}{3\sqrt2}e^{2i p\alpha}.
 \label{eq:leg-residues}
\end{align}
Thus $\mathcal{S}^A_{0,3}=\delta_{\mathbb Z}(p_1+p_2+p_3)$ and
\begin{equation}
 \hat s^A_{0,3}=1.
 \label{eq:s03}
\end{equation}

\paragraph{Sphere four-point differential}
For reference, write $f_j(a)=(z_j-a)^{-2}$. The four-point differential is {(see Fig.~\ref{fig:sphere-degenerations} for the stable graphs)},
\begin{align}
 \omega^A_{0,4}={}&\Bigg[
 \frac1{\mathcal{C}^2}\sum_{a\in \textcolor{brown}{\mathbfcal{R}}}\prod_{j=1}^4 f_j(a)\left(1+3\sum_{j=1}^4f_j(a)\right)\nonumber\\
 &\hspace{3 cm}+\frac1{\mathcal{C}^2}\sum_{\substack{a,c\in \textcolor{brown}{\mathbfcal{R}}\\a\ne c}}
 \frac{f_1(a)f_2(a)f_3(c)f_4(c)+2\text{ pairings}}{(a-c)^2}
 \Bigg]\prod_{j=1}^4d z_j.
 \label{eq:w04}
\end{align}
Transforming the crossed terms uses
\begin{align}
    \sum_{k\ne0}e^{2\pi {i}kp}/(\pi k)^2=2B_2(\{p\})
\end{align}
For $p_j>0$ ($j=1,2,3$), $p=p_1+p_2+p_3<1$ and $p_4=-p$,
\begin{equation}
 \hat s^A_{0,4}(p_1,p_2,p_3,-p)=1-2p.
 \label{eq:s04}
\end{equation}
The quadratic terms cancel against the Bernoulli polynomials.

\paragraph{The genus-one one-point differential}
Put ${Z_0}=z_0-\alpha$ and $z=\alpha+w$. The kernel becomes
\begin{equation}
 K_\alpha=\frac{w\,d z_0}
 {2\mathcal{C}\sin^2(\alpha+w)({Z_0}^2-w^2)d w},
 \qquad B(z,\sigma_\alpha(z))=-\frac{d w^2}{4w^2}.
\end{equation}
At $\alpha\in \textcolor{brown}{\mathbfcal{R}}$, use
\begin{align}
    \sin^{-2}w=w^{-2}+1/3+O(w^2)
\end{align} at $\alpha\in \textcolor{blue}{\mathbfcal{H}}$, use
\begin{align}
    \cos^{-2}w=1+O(w^2).
\end{align}
Taking the residues gives,
\begin{equation}
\omega^A_{1,1}(z)=-\frac{d z}{8\mathcal{C}}
 \left[\underbrace{\sum_{a\in \textcolor{brown}{\mathbfcal{R}}}\left(
 \frac1{(z-a)^4}+\frac1{3(z-a)^2}\right)}_{\text{Bosonic spectral curve counterpart}}
       +\sum_{b\in \textcolor{blue}{\mathbfcal{H}}}\frac1{(z-b)^2}\right].
 \label{eq:w11}
\end{equation}
The new term relative to the bosonic differential is
\begin{equation}
 \Delta\omega_{1,1}=-\frac1{8\mathcal{C}}\sec^2z\,d z.
 \label{eq:delta11}
\end{equation}
The bosonic contribution is
\begin{align}
    \omega_{1,1}^{Bos.}= {-}\frac{5+\cos(2z)}{96\sqrt 2}\csc(z)^4{\,dz}
\end{align}
At zero momentum the hard edges in \eqref{eq:delta11} contribute
$1/16$. In the gluing formula of Part~II~\ncite{GhoshPal:Type0AII}
this term comes from a single genus-one vertex and equals
$\tfrac12\int_{\overline{\mathcal M}_{1,1}}\Theta_{1,1}$, where
$\Theta_{1,1}=3\psi_1$. Adding the regular contribution $1/48$ gives
$\hat s^A_{1,1}(0)=1/12$.

Table~\eqref{tab:type0a-sphere-graphs} summarises the spectral differentials at genus-0.
\TypeZeroASphereChart
\paragraph{The genus-one two-point differential}
{The degenerations of this topology are shown in Fig.~\ref{fig:genus-one-two-point}.} Subtract the regular-only recursion and denote this difference by $\Delta$. The unchanged $\omega_{0,3}$ handle term drops out of the difference at regular points and is analytic at hard edges. At a regular point $a$,
\begin{equation}
 \Delta\omega_{1,1}(a+w)
 =-\frac1{8\mathcal{C}}\bigl(1+w^2+O(w^4)\bigr)d w.
\end{equation}
Inserting this into the two $B\omega_{1,1}$ terms gives
$d z_1d z_2/[8\mathcal{C}^2(z_1-a)^2(z_2-a)^2]$.
At a hard edge, $\Delta\omega_{1,1}\sim-d w/(8\mathcal{C} w^2)$; the $O(w)$ kernel gives the same expression with $a$ replaced by $b$.
Therefore the difference from the bosonic term evaluates to,
\begin{equation}
\Delta\omega_{1,2}
 =\frac1{8\mathcal{C}^2}\sum_{v\in \mathbfcal{V}}
 \frac{d z_1d z_2}{(z_1-v)^2(z_2-v)^2}.
 \label{eq:delta12}
\end{equation}
As $8\mathcal{C}^2=64$, its momentum transform is
\begin{equation}
 \Delta{s}_{1,2}
 =\frac1{32}\bigl(1+e^{i\pi(p_1+p_2)}\bigr)
       \delta_{\mathbb Z}(p_1+p_2).
\end{equation}
On the physical sector this is $\Delta\hat s_{1,2}=1/16$.
Using the regular-only result, whose restriction is
$1/48-p^2/6+p^3/6$ for $0<p<1$, we find
\begin{equation}
 \hat s^A_{1,2}(p,-p)=\frac1{12}-\frac{p^2}{6}+\frac{p^3}{6}.
 \label{eq:s12}
\end{equation}
\paragraph{The genus-one three-point correction}
The subtraction of the two recursions gives a useful compact expression:
\begin{align}
 \Delta\omega_{1,3}=-\frac1{8\mathcal{C}^3}\Bigg[&
 \sum_{a\in\Rreg}f_1(a)f_2(a)f_3(a)
                  \left(2+3\sum_{j=1}^3f_j(a)\right)
 +2\sum_{b\in\Hhard}\prod_{j=1}^3f_j(b)\nonumber\\
 &+\sum_{\substack{a\in\Rreg,\ v\in \mathbfcal{V}\\v\ne a}}
 \frac{f_1(v)f_2(a)f_3(a)+\text{cyclic}}{(a-v)^2}
 \Bigg]\prod_{j=1}^3d z_j.
 \label{eq:delta13}
\end{align}
Appendix~\ref{appA} derives the local terms. The crossed-color sum is
controlled by
\begin{equation}
 \sum_{\substack{v\in\Vall, v\ne a}}
 \frac{e^{2i p(v-a)}}{(v-a)^2}
 =8B_2(\{p/2\}),\qquad a\in \textcolor{brown}{\mathbfcal{R}}.
 \label{eq:half-lattice}
\end{equation}
\newpage
On $\sum_jp_j=0$, with all $|p_j|<1$, equations
\eqref{eq:leg-residues} and~\eqref{eq:half-lattice} give
\begin{align}
 \Delta\hat s_{1,3}
 &=\frac{2-\sum_jp_j^2}{32}
    +\frac18\sum_{j=1}^3B_2(|p_j|/2)\nonumber\\
 &=\frac18-\frac1{16}\sum_{j=1}^3|p_j|.
 \label{eq:delta-s13}
\end{align}
For $p_1,p_2>0$, $p=p_1+p_2<1$ and $p_3=-p$, this is $(1-p)/8$.
The regular-only polynomial and the resulting full polynomial are,
\begin{align}
\begin{split}
 &\hat s^c_{1,3}(p_1,p_2,-p)
 =\frac{(1-p)(1-2p)}{24}
     (1+2p-4p^2+8p_1p_2).\\&
\hat s^A_{1,3}(p_1,p_2,-p)
 =\frac{1-p}{6}\left[1-2p^2+2p^3
                      +2(1-2p)p_1p_2\right].
 \label{eq:s13}
\end{split}
\end{align}
The regular-only expression follows equally by translating the bosonic reflection integral, it fixes the baseline independently of the new correction.
\TypeZeroATorusChart
\subsection{The reduced Euclidean amplitude}
Let \( L=\{0,1,2,3,4\}\), let \(P\) be the set of two-element subsets \(I\subset L\), and write \(p_I=\sum_{j\in I}p_j\). Let \( M\) consist of unordered pairs \(\{I,J\}\) of disjoint
elements of \(P\). 
The three lines in \eqref{eq:W5} the differential give the following, 
\begin{align}
 \widehat s^A_{0,5}={}&
 \frac7{12}-\frac32\sum_i p_i^2+\frac12\sum_i p_i^4
   +2\sum_{i<j}p_i^2p_j^2 \notag\\
 &+\sum_{I\in P}
 \left[
 \left(\frac12-\sum_{j\notin I}p_j^2\right)b_2(p_I)
 -\frac12 b_4(p_I)\right]
   +\sum_{\{I,J\}\in M}b_2(p_I)b_2(p_J).
 \label{eq:bern}
\end{align}
Here, $b _r(q)=B_r(\{q\})$ denotes the fractional part of the Bernoulli polynomial and these can be expressed as,
\begin{align}
    \sum_{m\neq 0}\frac{e^{2\pi i m q}}{(\pi m)^2}=2b_2(q), \,\,\,\,\,\,\,\sum_{m\neq 0}\frac{e^{2\pi i m q}}{(\pi m)^4}=-\frac{2}{3}b_4(q)
\end{align}
For example, the $\frac{3}{(a-b)^4}$ term in becomes
\((1/4)\,3\,(-2/3)b_4(p_I)=-b_4(p_I)/2\).
In the sector \(\sum_i p_i=0\) with \(|p_I|<1\), set \(u_I=|p_I|\). Then \begin{align}
\begin{split}
    &b_2(p_I)=p_I^2-u_I+1/6\\&
   b_4(p_I)=p_I^4-2p_I^2u_I+p_I^2-1/30 
   \end{split}
\end{align} and Substitution gives,
\begin{equation}
 \widehat s^A_{0,5}
 =2-\sum_i p_i^2-\sum_{I\in P}u_I
     +\sum_{\{I,J\}\in M}u_Iu_J .
 \label{eq:region-general}
\end{equation}
The simplification uses
\begin{align}
    \sum_I p_I^2=3\sum_i p_i^2
\end{align} and, for every \(I\),
\[
  \sum_{J{\cap} I=\varnothing}p_J^2=p_I^2+\sum_{j\notin I}p_j^2.
\]
The quartic terms cancel using
\(\sum_{I\in P}p_I^2\sum_{j\notin I}p_j^2
=2(\sum_i p_i^2)^2-\sum_i p_i^4\). For region, an outgoing pair contributes
\(u_{\{i,j\}}=p_i+p_j\), and a pair touching the incoming leg
contributes \(u_{\{0,j\}}=p-p_j\). With \(Q_4=\sum_{j=1}^4p_j^2\),

\begin{align}
\begin{split}
 &\sum_{I\in P}u_I
  =3p+3p=6p,\\&
 \sum_{\{I,J\}\in M}u_Iu_J
  =(p^2-Q_4)+2\sum_{j=1}^4(p-p_j)^2
    =5p^2+Q_4.
 \label{eq:channel-sums}
 \end{split}
\end{align}
The first term in the second line uses two outgoing pairs.
For the second term, fix the outgoing member of the pair that
contains the incoming leg and sum over the other pair.
Since \(\sum_i p_i^2=p^2+Q_4\), the individual outgoing squares
drop out and the residue gives
\begin{align}
\displaystyle
 \widehat s^A_{0,5}=2-6p+4p^2=(1-2p)(2-2p).
 \label{eq:mi-poly}
\end{align}
This is exactly the worldsheet polynomial in
{\eqref{eq:type0a-five-worldsheet-result}} with \(p=-i\omega\).
Table~\eqref{tab:type0a-torus-graphs} summarises the spectral differentials at genus-1.

\subsection{Loop-level checks}
Equations~\eqref{eq:s03} and~\eqref{eq:physical-map} imply
$\mathbfcal{A}_2^{(0)}=-2i\omega\omega_1\omega_2/\mu$.
Continuing~\eqref{eq:s04} from its stated Euclidean region gives $1-2i\omega$. Its insertion in~\eqref{eq:physical-map} reproduces \eqref{eq:tree-four}, including the polynomial and normalization. The tree recursion has no hard-edge contribution, but its physical momentum and coupling dictionary is the rescaled one fixed in
\eqref{eq:physical-map}.

\paragraph{Genus-one $1\to 1$ scattering}
For $N=1$, the genus-one part of the proposed dictionary is,
\begin{equation}
 \left.\mathbfcal{A}_1\right|_{g=1}
 =-\frac{i\omega^2}{\mu^2}\hat s^A_{1,2}(i\omega,-i\omega).
\end{equation}
Equation~\eqref{eq:s12}, continued from $p>0$, gives
\begin{equation}
 \hat s^A_{1,2}(i\omega,-i\omega)
 =\frac1{12}+\frac{\omega^2}{6}-\frac{i\omega^3}{6}.
\end{equation}
Therefore,
\begin{equation}
 -\frac{i\omega^2}{\mu^2}\hat s^A_{1,2}
 =-\frac1{\mu^2}\left[
 \frac{\omega^5}{6}+i\left(\frac{\omega^4}{6}+\frac{\omega^2}{12}\right)
 \right],
\end{equation}
which is exactly the coefficient derived in~\eqref{eq:elastic-result}.
The hard-edge part contributes $-i\omega^2/(16\mu^2)$ relative to the rescaled regular-only answer.
\paragraph{Genus-one \texorpdfstring{$1\to2$}{1 to 2} scattering}
For $N=2$, equation~\eqref{eq:physical-map} gives
\begin{equation}
 \left.\mathbfcal{A}_2\right|_{g=1}
 =-\frac{i {\omega\omega_1\omega_2}}{\mu^3}\hat s^A_{1,3}(i {\omega_1},i {\omega_2},-i {\omega}).
\end{equation}
The explicit polynomial~\eqref{eq:s13} becomes
\begin{equation}
 \hat s^A_{1,3}(i {\omega_1},i {\omega_2},-i {\omega})
 =\frac{1-i {\omega}}{6}
 \left[1+2({\omega_1^2+\omega_1\omega_2+\omega_2^2})-2i {\omega}({\omega_1^2+\omega_2^2})\right].
\end{equation}
This reproduces the $\mu^{-3}$ coefficient in
\eqref{eq:splitting-result}. In particular, the additional hard-edge contribution is
\begin{equation}
 \Delta\mathbfcal{A}_2^{(1)}
 =-\frac{{\omega\omega_1\omega_2}}{8\mu^3}({\omega}+i).
 \label{eq:delta-A2}
\end{equation}
Restoring the original phase adds $\frac{{\omega^2\omega_1\omega_2}}{(8\mu^3)}$ to this comparison, leaving $-i \frac{{\omega\omega_1\omega_2}}{(8\mu^3)}$ relative to the correspondingly rephased regular-only answer. This accounts for the apparent residual mismatch if only the bosonic ramification family is retained.

\section{Conclusion and Discussion}
Mainly motivated by the aspects of Topological QFT and Gravity and matrix integrals, in this paper we explicitly demonstrate the spectral curve data responsible for the superstring amplitudes. Below, we summarize the main findings of the paper, 

\begin{itemize}
    \item We construct a spectral curve for the proposed matrix-integral dual of the two-dimensional type-0A superstring. By applying the residue prescription to the differentials generated by topological recursion on this curve, we reproduce the scattering amplitudes computed independently on the worldsheet. The type-0A and type-0B theories arise from inequivalent Gliozzi–Scherk–Olive (GSO) projections of the same underlying worldsheet theory. In the Ramond–Ramond sector, the type-0A projection pairs left- and right-moving states of opposite chirality, while the type-0B projection pairs states of equal chirality. This distinction is reflected in their dual descriptions. The two theories are governed by different matrix quantum mechanics, and their matrix-integral formulations are based on distinct spectral curves.
    \item We apply topological recursion to the proposed type-0A spectral curve and extract scattering amplitudes from the resulting differentials using the residue prescription. Matching these amplitudes to the independent worldsheet calculations fixes the sphere and torus normalization constants, \(C_{S^2}\) and \(C_{T^2}\), respectively. We also derive the corresponding amplitudes directly from type-0A matrix quantum mechanics (MQM) by integrating products of fermion reflection coefficients over the internal fermion energies. To our knowledge, this is the first explicit evaluation of these amplitudes from the type-0A reflection coefficients at the perturbative orders considered here.
    \item We compute the type-0A worldsheet amplitudes with the picture-changing operator (PCO) insertions required to satisfy the superghost picture-number constraint at each genus. Our calculation focuses on the (NS–NS) tachyon, a propagating mode common to both the two-dimensional type-0A and type-0B theories.

In type 0A, the Ramond–Ramond (R–R) sector consists of nondynamical gauge fields whose field strengths specify the background fluxes. These fluxes enter as parameters of the background, and the external states in the amplitudes considered here are NS–NS tachyons. In type 0B, the R–R sector contains a propagating axionic scalar. This additional degree of freedom opens scattering channels in which an incoming tachyon can produce final states containing R–R quanta.
\end{itemize}

\textit{Outlooks:} \,Now, we proceed to discuss a few future outlooks relevant to our study.

\begin{itemize}
\item
\textbf{Chiral variables and tachyon deformations.} The chiral description~\ncite{Alexandrov:2002fh,Alexandrov:2003ut} of type-0A MQM starts from an auxiliary
two-dimensional inverted oscillator. In
oscillator units the chiral coordinates are
\begin{align}
    \boldsymbol{u}_\pm
  =\frac{1}{\sqrt{2}}
   \left(
     \sqrt{\Omega}\,\boldsymbol{r}
     \pm\frac{\boldsymbol{p}}{\sqrt{\Omega}}
   \right).
\end{align}

The incoming and outgoing wavefunctions are related by a
two-dimensional Fourier transform. Projecting onto the
angular-momentum sector $q$ reduces this transform to a Hankel
transform. With $u_\pm=|\boldsymbol{u}_\pm|$ and up to a constant phase,
its radial kernel is
\[
  (\mathcal H_q f)(u_-)
  =\int_0^\infty u_+\,du_+\,
   J_{|q|}(u_+u_-)\,f(u_+) .
\]
Acting on the dilation eigenfunctions gives the energy-dependent
reflection phase
\begin{align}
  {R}_q(E)
  \propto
  \frac{
    \Gamma\!\left(\frac{|q|+1}{2}+\frac{iE}{2\Omega}\right)
  }{
    \Gamma\!\left(\frac{|q|+1}{2}-\frac{iE}{2\Omega}\right)
  }.
\end{align}
Here the proportionality allows for the reference phase used to define the asymptotic fermion states. This description retains the radial quantum mechanics that enters the collective tachyon amplitudes. In particular, the $J_0$ kernel already distinguishes the zero-flux reflection problem from the one-dimensional bosonic oscillator.

The chiral formalism also gives a good starting point for extending the construction to tachyon backgrounds. Type-0 momentum and winding deformations have a Toda description~\ncite{Kazakov:2000pm,Alexandrov:2002fh,Yin:2003iv}. On the matrix-integral side, the corresponding problem is to reconstruct the
deformed disk differential and determine the fate of the irregular points over $x_A=0$. A first test would compare the variation of a
genus-one residue under a weak Euclidean tachyon source with the corresponding response of the exact MQM. This comparison would fix
which deformation data must be retained when the source is continued to a time-dependent background.
\item\textbf{Recursion and physical momentum conservation.} The momentum transform in Eq.~{\eqref{eq:residue-map}} sums over all lifts of the
ramification points. A simultaneous translation $z_j\mapsto z_j+\pi$
leaves the recursion data invariant and multiplies the external
transform by $e^{2\pi i\sum_j p_j}$. Summing over these common
translates produces the Dirac comb
\begin{align}
    \sum_{m\in\mathbb Z} e^{2\pi i m\sum_j p_j}
  =\sum_{\ell\in\mathbb Z}
    \delta\!\left(\sum_j p_j-\ell\right).
\end{align}
The physical amplitude is extracted from the $\ell=0$ coefficient,
followed by continuation from the appropriate Euclidean momentum
region.

This projection has a direct consequence for sewing. In a separating
channel with internal momentum $k$ and external subsets $I$ and $J$,
the two components can obey
\begin{align}
    \sum_{i\in I}p_i+k=m,
  \qquad
  \sum_{j\in J}p_j-k=-m,
  \qquad m\in\mathbb Z .
\end{align}
Every such pair contributes to the globally momentum-conserving
sector, as in the bosonic theory~\ncite{Collier:2026pxi}. In type~0A
the displacement of the hard edges by $\pi/2$ also gives a relative
phase $e^{i\pi p}$. In Part~II~\ncite{GhoshPal:Type0AII} we sum over
the relative positions of the two ends of each edge. The resulting
Bernoulli polynomials depend on whether the two ends belong to the
same family of ramification points. A Mirzakhani-type
recursion~\ncite{Mirzakhani:2006eta} for the physical amplitudes must
retain both the integer shifts and the relative phase when sewing the
two components, even in the $\ell=0$ sector.

\item
\textbf{ZZ instantons and the nonperturbative extension.} In tachyon-deformed bosonic MQM, the chiral transform relates complex saddles to ZZ instantons and to double points of the deformed spectral curve~\ncite{Alexandrov:2003nn,Alexandrov:2004ip,Alexandrov:2023fvb,Alexandrov:2025pzs}. The type-0A chiral transform provides an analogous starting point for the analysis of complex saddles at fixed flux. The exact radial reflection phase gives an independent quantity against which to test the exponential scales and prefactors obtained from the proposed matrix
integral.

The undeformed curve already gives a candidate action scale. Adjacent
regular lifts have the same image in $(x_A,y_A)$, while the disk
primitive shifts by
\begin{align}
  \int_{a_m}^{a_{m+k}}\omega_{0,1}=k\pi\sqrt{2},
  \qquad a_m=m\pi .
\end{align}
With the dimensionful normalization above, the corresponding Euclidean
period has magnitude $k\pi\mu/\Omega=2\pi k\mu$ for $k>0$ at
$\alpha'=2$. The translated lifts have the same tangent in the image curve. Identifying this period with a ZZ sector~\ncite{Zamolodchikov:2001ah,Balthazar:2019rnh,Balthazar:2022apu} requires specifying an integration cycle, identifying the allowed type-0A boundary state~\ncite{Douglas:2003up,Takayanagi:2004jz}, and matching the resulting contribution to the exact MQM. The fluctuation prefactor is a separate test. In particular, a saddle localized in Euclidean target time would require integrating over its translation
collective coordinate. Any additional zero modes must be determined from the projected open-string spectrum~\ncite{Sen:2021qdk,Chakravarty:2022cgj}. Carrying out this comparison would test a nonperturbative extension of the triality.

\item
\textbf{Long strings.} In the bosonic $c=1$ theory, long folded strings arise in a limit of open-string scattering on receding FZZT branes~\ncite{Fateev:2000ik,Teschner:2000md,Maldacena:2005hi,Balthazar:2018qdv}. Their reflection and emission amplitudes have counterparts in non-singlet sectors of MQM~\ncite{Maldacena:2005hi,Fidkowski:2005ck,Karczmarek:2008sc}. The type-0A model gives a different representation-theoretic problem because the tachyon is bifundamental under the two gauge factors~\ncite{Douglas:2003up}. A type-0A long-string dictionary would need to identify the admissible Wilson-line representations of the
product gauge group and match them to the Chan--Paton and GSO projection of the open strings ending on the FZZT branes.

A concrete first comparison is the disk amplitude for a long string to reflect while emitting one NS--NS tachyon. On the worldsheet, this requires the long-string limit of a super-Liouville boundary correlator with two boundary insertions and one bulk insertion. Its MQM
counterpart probes a single non-singlet excitation coupled to a singlet density fluctuation. Boundary gluing formulas in the complex Liouville string~\ncite{Collier:2024mlg} suggest a way to relate such observables to closed
amplitudes. The type-0A version would
require the spin-structure and picture-changing contributions to the gluing, as well as a matrix-integral observable carrying the corresponding boundary data.

\item
\textbf{A pairing of super-Virasoro blocks.} The super-Virasoro minimal string~\ncite{Johnson:2024fkm,Rangamani:2025wfa,Eberhardt:2026hfh} provides a precedent for interpreting worldsheet amplitudes as traces or supertraces over spaces of superconformal blocks. Here the spacelike super-Liouville sector has
\begin{align}
     c_{\mathrm L}=\frac32+3Q^2=\frac{27}{2},
  \qquad Q=2,
  \qquad b=1 .
\end{align}
This suggests replacing the timelike super-Liouville factor in the
block pairing by the free matter superfield. For an NS puncture with
Euclidean momentum $p_j$, the on-shell condition in $\alpha'=2$ units
gives $h_j^{\mathrm L}=(1-p_j^2)/2$. At fixed spin structure $\delta$, a candidate pairing can be written schematically as
\begin{align}
    \mathcal P_{\delta}(\Psi,\Psi')
  =
  \int_{\mathcal T_{g,n}}
  \left[
    \overline{\Psi_{\delta}}\,\Psi'_{\delta}\,
    \left\langle
      \prod_{j=1}^{n} e^{ip_jX}
    \right\rangle^{\!\prime}_{X,\psi;\delta}
  \right]_{\mathrm{BRST}} .
\end{align}
The prime removes the matter zero-mode delta function. The bracket denotes the ghost insertions and integration over odd moduli, including the action of the matter and super-Liouville supercurrents in the picture-changing operators.

A three-dimensional spin TQFT interpretation~\ncite{Aghaei:2020otq,Bhattacharyya:2024vnw,Eberhardt:2026hfh} would require a well-defined pairing on an appropriate space of blocks, compatibility with sewing, and a mapping-class-group action on the spin-structure-labelled spaces. The type-0A GSO phase would then enter the trace over those spaces. The torus provides an initial test because the odd spin structure requires its own treatment of fermion zero modes and the modular transformations permute the even spin structures.

\begin{figure}[tbp]
    \centering
    \begin{tabular}{@{}c@{\hspace{.045\linewidth}}c@{\hspace{.045\linewidth}}c@{}}
        \raisebox{-.5\height}{\includegraphics[width=.215\linewidth]{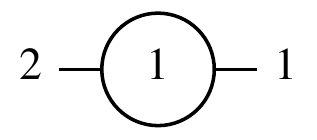}} &
        \raisebox{-.5\height}{\includegraphics[width=.228\linewidth]{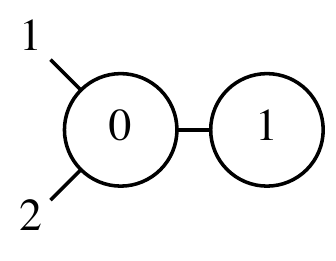}} &
        \raisebox{-.5\height}{\includegraphics[width=.315\linewidth]{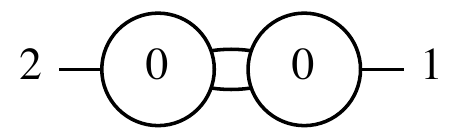}}
    \end{tabular}
    \caption{The genus-1 two point diagram has three degenerations in the boundary of the moduli space of $\mathbfcal{M}_{1,2}$ .}
    \label{fig:genus-one-two-point}
\end{figure}
\item
\textbf{Extending the computation to genus-one three point}
It is quite important to validate our conjecture of the spectral curve for higher point functions at genus-1. The recursive boundary structure is given in {Fig.~\ref{fig:genus-one-three-point}} modulo a few permutations. Computing higher genus computations are also important to validate the conjecture of the spectral curves are of obvious extensions.
\end{itemize}
\begin{figure}[tbp]
    \centering
    \begin{tabular}{@{}c@{\hspace{.045\linewidth}}c@{\hspace{.045\linewidth}}c@{}}
        \raisebox{-.5\height}{\includegraphics[width=.17\linewidth]{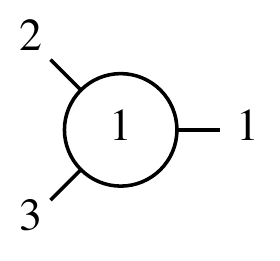}} &
        \raisebox{-.5\height}{\includegraphics[width=.227\linewidth]{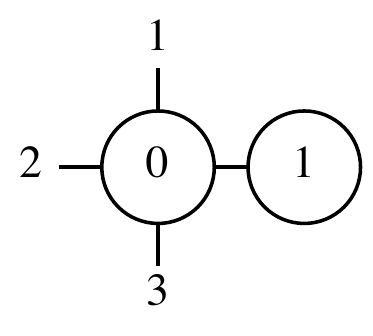}} &
        \raisebox{-.5\height}{\includegraphics[width=.294\linewidth]{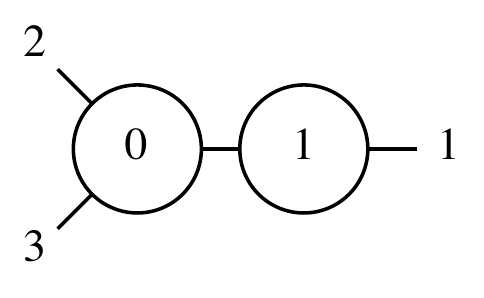}} \\[.7\baselineskip]
        \raisebox{-.5\height}{\includegraphics[width=.259\linewidth]{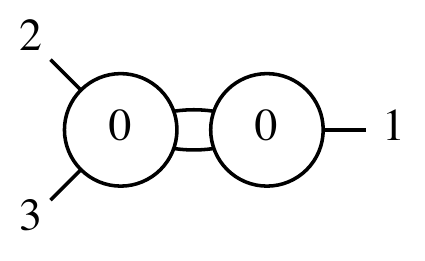}} &
        \raisebox{-.5\height}{\includegraphics[width=.294\linewidth]{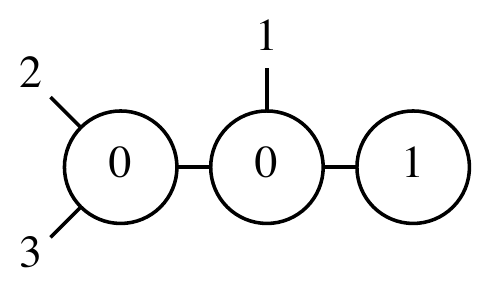}} &
        \raisebox{-.5\height}{\includegraphics[width=.281\linewidth]{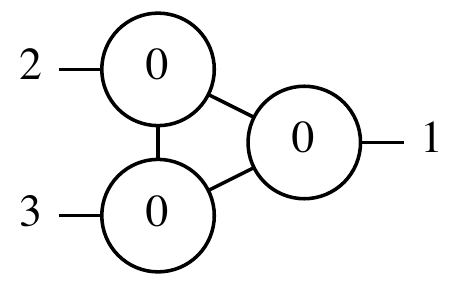}}
    \end{tabular}
    \caption{Recursive boundary structure for genus-1 three-point function.}
    \label{fig:genus-one-three-point}
\end{figure}
\section*{Acknowledgements} We thank Arpan {Bhattacharyya}, Lorenz Eberhardt, Ashoke {Sen}, Sergei Alexandrov and Yuchen Wang for useful discussions. S.P (PMRF ID: 1703278) is supported by the Prime Minister’s Research Fellowship of the Government of India. S.G. is supported by ANRF grant ANRF/ARG/2025/001338/PS. This research was supported in part by the International Centre for Theoretical Sciences (ICTS) for participating in the program - \textit{Worldsheet String Theory and String Field Theory 2026} (ICTS/WSTSFT2026/11). We also acknowledge the use of ChatGPT 6 Sol-Ultra for language editing and presentation of the manuscript. The calculations are done solely by the author and few verifications for spectral curve constructions are done using ChatGPT 5.6.
\appendix
\section{Special functions in super-Liouville theory}
\label{appA}

The super-Liouville structure constants used in the worldsheet calculation
involve Neveu--Schwarz (NS) and Ramond (R) combinations of two functions from
bosonic Liouville theory, the Barnes double gamma function \(\Gamma_b\) and
the Upsilon function \(\Upsilon_b\). We keep the Liouville coupling \(b\) general. For \(b>0\) and \(Q=b+b^{-1}\), the double gamma function obeys the two
elementary shift relations
\begin{equation}
  \Gamma_b(z+b^\epsilon)
  =
  \frac{\sqrt{2\pi}\,b^{\epsilon b^\epsilon z-\epsilon/2}}
       {\Gamma(b^\epsilon z)}
  \Gamma_b(z),
  \qquad \epsilon\in\{-1,1\}.
  \label{eq:app-sl-barnes-shifts}
\end{equation}
The integral expression for \(\log\Gamma_b(z)\) is ~\cite{Rangamani:2025wfa},
\begin{equation}
  \log\Gamma_b(z)
  =
  \int_0^\infty\frac{dt}{t}
  \left[
    \frac{e^{\frac{t}{2}(Q-2z)}-1}
         {4\prod_{\epsilon=\pm1}\sinh\!\left(\frac{1}{2}b^\epsilon t\right)}
    -\frac{(Q-2z)^2}{8}\,e^{-t}
    -\frac{Q-2z}{t}
  \right].
  \label{eq:app-sl-barnes-integral}
\end{equation}

Repeated application of \eqref{eq:app-sl-barnes-shifts} gives a recursion
for \(\Gamma_b(z+mb+nb^{-1})\) with \(m,n\in\mathbb{Z}_{\geq 0}\).
The corresponding poles at \(z=-mb-nb^{-1}\) are simple for irrational
\(b^2\). Their residues are
\begin{equation}
  \begin{aligned}
    \mathop{\mathrm{Res}}_{z=-mb-nb^{-1}}\Gamma_b(z)
    &=
    \Gamma_b(Q)\,
    \frac{b^{\frac{m(m+1)}{2}b^2-\frac{n(n+1)}{2}b^{-2}-mn+\frac{m-n}{2}}}
         {(2\pi)^{1+\frac{m+n}{2}}}
    \\
    &\quad{}\times
    \prod_{j=1}^{m}\Gamma(-b^2j)\,
    \prod_{k=1}^{n}\Gamma(-m-kb^{-2}).
  \end{aligned}
  \label{eq:app-sl-barnes-residue}
\end{equation}
At the worldsheet value \(b=1\), the pole locations depend only on \(m+n\).
The coincident poles combine into a pole of order \(\ell+1\) at
\(z=-\ell\), with \(\ell\in\mathbb{Z}_{\geq 0}\).

The NS combination \(\Gamma^{(b)}_{\mathrm{NS}}(z)\) is the product of
\(\Gamma_b\) at \(z/2\) and \((z+Q)/2\). The R combination
\(\Gamma^{(b)}_{\mathrm{R}}(z)\) uses the arguments
\((z+b)/2\) and \((z+b^{-1})/2\).
The corresponding \(Q\)-shift relations are given in
ref.~\cite{Rangamani:2025wfa} as
\begin{equation}
  \begin{aligned}
    \frac{\Gamma^{(b)}_{\mathrm{NS}}(z+Q)}
         {\Gamma^{(b)}_{\mathrm{NS}}(z)}
    &=
    2\pi\,
    \frac{b^{1+\frac{z}{2}(b-b^{-1})}}
         {\Gamma\!\left(1+\frac{bz}{2}\right)
          \Gamma\!\left(\frac{b^{-1}z}{z}\right)},
    \\
    \frac{\Gamma^{(b)}_{\mathrm{R}}(z+Q)}
         {\Gamma^{(b)}_{\mathrm{R}}(z)}
    &=
    2\pi\,
    \frac{b^{\frac{z}{2}(b-b^{-1})}}
         {\Gamma\!\left(\frac{1}{2}+\frac{bz}{2}\right)
          \Gamma\!\left(\frac{1}{2}+\frac{b^{-1}z}{2}\right)}.
  \end{aligned}
  \label{eq:app-sl-sector-gamma-shifts}
\end{equation}

The ordinary Upsilon function is the reciprocal product
\(\Upsilon_b(z)=[\Gamma_b(z)\Gamma_b(Q-z)]^{-1}\).
Writing \(\gamma(x)=\Gamma(x)/\Gamma(1-x)\), its shift relation can be casted as,
\begin{equation}
  \Upsilon_b(z+b^\epsilon)
  =
  b^{\epsilon-2\epsilon b^\epsilon z}\,
  \gamma(b^\epsilon z)\,\Upsilon_b(z).
  \label{eq:app-sl-upsilon-shift}
\end{equation}
The sector-dependent Upsilon functions use products of \(\Upsilon_b\) at
the same pairs of arguments as the corresponding double gamma functions.
In each ratio below, the shift by \(b\) cancels one factor and leaves a
single application of \eqref{eq:app-sl-upsilon-shift},
\begin{equation}
  \frac{\Upsilon^{(b)}_{\mathrm{NS}}(z+b)}
       {\Upsilon^{(b)}_{\mathrm{R}}(z)}
  =b^{-bz}\,\gamma\!\left(\frac{bz+1}{2}\right),
  \qquad
  \frac{\Upsilon^{(b)}_{\mathrm{R}}(z+b)}
       {\Upsilon^{(b)}_{\mathrm{NS}}(z)}
  =b^{1-bz}\,\gamma\!\left(\frac{bz}{2}\right).
  \label{eq:app-sl-sector-upsilon-shifts}
\end{equation}
At \(b=1\), these products reduce to the functions in
\eqref{eq:Upsilon-functions}.
\section{Bernoulli sums and a local genus-one calculation}
\label{appA1}
Use $B_2(x)=x^2-x+1/6$ and the standard Fourier series
\begin{equation}
 \sum_{n\ne0}\frac{e^{2\pi i nx}}{(\pi n)^2}=2B_2(\{x\}).
\end{equation}
For a regular point $a$, the set $v-a$, $v\in\Vall$, is
$\{\pi k/2:k\in\mathbb Z\}$. This proves~\eqref{eq:half-lattice}.
The two local sums needed in the calculation are,
\begin{equation}
 \sum_{b\in\Hhard}\frac1{(a-b)^2}=1,\qquad
 \sum_{b\in\Hhard}\frac1{(a-b)^4}=\frac13.
\end{equation}

Subtracting the genus-one three-point recursions leaves
\begin{align}
 &\Delta\omega_{1,1}(z)\omega_{0,3}(\sigma,z_2,z_3)
 +\omega_{0,3}(z,z_2,z_3)\Delta\omega_{1,1}(\sigma)\nonumber\\
 &\hspace{6mm}+\sum_{\{j,\ell\}=\{2,3\}}
 \left[\Delta\omega_{1,2}(z,z_j)B(\sigma,z_\ell)
       +B(z,z_\ell)\Delta\omega_{1,2}(\sigma,z_j)\right].
\end{align}
All pullbacks include $d\sigma=-d z$. At a regular point the first
line supplies the local term
\begin{equation}
 -{\frac{1}{8\mathcal{C}^3}} f_1(a)f_2(a)f_3(a)\left(\frac43+f_1(a)\right),
\end{equation}
while the second line supplies
\begin{equation}
 -{\frac{1}{8\mathcal{C}^3}} f_1(a)f_2(a)f_3(a)
 \left(\frac23+2f_1(a)+3f_2(a)+3f_3(a)\right).
\end{equation}
Their sum is the first term of~\eqref{eq:delta13}. At a hard edge the second line supplies $-{\frac{2}{8\mathcal{C}^3}}\prod_j f_j(b)$. The remaining terms arrange into the crossed-color sum in that equation. This derivation makes the external permutation symmetry manifest after the contributions are combined.

For the momentum transform, the same-color regular terms give
$(1-\sum_jp_j^2)/32$ and the same-color hard terms give $1/32$ on the physical sector. The crossed terms give
$\sum_j B_2(|p_j|/2)/8$. Their sum is
\eqref{eq:delta-s13}; in particular the $p_j^2$ terms cancel.

\section{Independent derivation of the bosonic \texorpdfstring{$c=1$}{c=1} ZZ disk one-point function}
\label{app:ZZ}
This appendix concerns the bosonic string, with $\alpha'=1$, rather than the type 0A amplitudes of the main text. It records the disk calculation whose normalization is often used in instanton scattering~\ncite{Balthazar:2019rnh,Sen:2021qdk}. The worldsheet charges satisfy $c_{X^0}=1$, $c_L=25$ and $c_{bc}=-26$.
Hence $Q=2$, $b=1$, and a Liouville primary has
$h_L=\bar h_L=1+P^2$. The time factor $e^{\pm i\omega X^0}$ has
$h_{X^0}=-\omega^2/4$, so the physical state uses $P=\omega/2$:
\begin{equation}
 \mathcal V_\omega^{\pm}=g_s e^{\pm i\omega X^0}V_{\omega/2}.
\end{equation}
For a Dirichlet boundary $X^0=x^0$, Gaussian contraction on the unit disk
gives,
\begin{equation}
 \left\langle:e^{\pm i\omega X^0(z)}:\right\rangle_{D,x^0}
 =e^{\pm i\omega x^0}(1-|z|^2)^{\omega^2/2}.
\end{equation}
To determine the Liouville coefficient, impose the Cardy condition~\ncite{Cardy:1989ir} for two elementary $(1,1)$ ZZ boundaries~\ncite{Zamolodchikov:2001ah}. Their open channel contains the vacuum Virasoro representation. With $q_\tau=e^{2\pi i\tau}$,
\begin{equation}
 \chi_P(\tau)=\frac{q_\tau^{P^2}}{\eta(\tau)},\qquad
 \chi_{\rm vac}(\tau)=
 \frac{q_\tau^{-Q^2/4}-q_\tau^{-(b-b^{-1})^2/4}}{\eta(\tau)}.
\end{equation}
Its modular kernel on $P>0$ is
\begin{align}
 S_{\rm vac}(P)
 &=2\sqrt2\left[\cosh(2\pi QP)
                -\cosh(2\pi(b-b^{-1})P)\right]\nonumber\\
 &=4\sqrt2\sinh(2\pi bP)\sinh(2\pi P/b).
\end{align}
This is the modular-bootstrap ZZ construction.
The reflection-normalized bulk operators satisfy
$\langle P|P'\rangle=\pi\delta(P-P')$. Thus the closed annulus has measure
$d P/\pi$ and the Cardy condition reads
\begin{equation}
 \frac{|\Psi^{ZZ}(P)|^2}{\pi}=S_{\rm vac}(P).
\end{equation}
With the positive real phase for $P>0$,
\begin{equation}
 \Psi^{ZZ}(P)=2^{5/4}\sqrt\pi
 \sqrt{\sinh(2\pi bP)\sinh(2\pi P/b)}
 \ \xrightarrow{b=1}\ 
 2^{5/4}\sqrt\pi\sinh(2\pi P).
 \label{eq:ZZ-wave}
\end{equation}
The bulk disk correlator is
$\langle V_P(z)\rangle_{ZZ}=\Psi^{ZZ}(P)(1-|z|^2)^{-2(1+P^2)}$.
Its product with the time correlator has the correct total weight $(1,1)$.

Fix the insertion at the center of the disk and divide by the residual rotation volume $2\pi$. The normalization is
$C_{D^2}=2^{3/4}\sqrt\pi/g_s$. With the appropriate ghosts understood,
\begin{align}
 \left\langle\mathcal V_\omega^{\pm}\right\rangle^{D^2}_{ZZ,x^0}
 &=\frac{g_s C_{D^2}}{2\pi}
 e^{\pm i\omega x^0}\Psi^{ZZ}(\omega/2)\nonumber\\
 &=\frac{g_s}{2\pi}\frac{2^{3/4}\sqrt\pi}{g_s}
 e^{\pm i\omega x^0}2^{5/4}\sqrt\pi\sinh(\pi\omega)\nonumber\\
 &=2e^{\pm i\omega x^0}\sinh(\pi\omega).
\end{align}
 The instanton position $x^0$ is held fixed in this expression. Integration over its collective coordinate subsequently reproduces the appropriate delta function. The FZZT disk partition function \(Z_{\mathrm{disk}}(x)\) describes a disk with boundary cosmological constant \(x\). A boundary of length \(\ell\) is weighted by \(e^{-x\ell}\), so differentiating with respect to \(x\) brings down a factor of \(-\ell\). In the convention
\[
dZ_{\mathrm{disk}} = y\,dx,
\qquad
y(x) = \partial_x Z_{\mathrm{disk}}(x),
\]
the disk derivative gives the second coordinate of the spectral curve. Along a branch cut, approaching the same value of \(x\) from above or below gives different values of \(y\). Their difference is the discontinuity.\\ \par

In the dual matrix model, each eigenvalue \(\lambda\) contributes \(\log(x-\lambda)\) to the disk amplitude. Writing \(\rho_0(\lambda)\) for the planar eigenvalue density and \(A(x)\) for terms analytic across
the cut, we obtain the following relation,
\begin{align}
\begin{split}
Z_{\mathrm{disk}}(x)
&= A(x) + \int d\lambda\,\rho_0(\lambda)\log(x-\lambda), \\
y(x)
&= A'(x) + \int d\lambda\,\frac{\rho_0(\lambda)}{x-\lambda}.
\end{split}
\end{align}
For real \(E\), define the discontinuity as,
\begin{align}
    \operatorname{\textbf{Disc}}f(E) = f(E+i0)-f(E-i0).
\end{align}
On the principal branch, the logarithm jumps by \(2\pi i\) when \(\lambda>E\), since \(E-\lambda\) then lies on the negative real axis. The analytic term \(A(x)\) cancels in the difference, giving
\begin{align}
\begin{split}
    \operatorname{\textbf{Disc}}Z_{\mathrm{disk}}(E)
&= 2\pi i\int_E^\infty d\lambda\,\rho_0(\lambda), \\
\operatorname{\textbf{Disc}}y(E)
&= \frac{d}{dE}\operatorname{\textbf{Disc}}Z_{\mathrm{disk}}(E)
 = -2\pi i\,\rho_0(E).
 \end{split}
\end{align}
Thus the disk discontinuity gives the integrated density above \(E\), while its derivative gives the local density and the separation between the two branches of the spectral curve. For the folded type-0A curve,
\begin{align}
    x(z)=\cos^2 z,
\qquad
y(z)=\sqrt{2}\,\tan z.
\end{align}
The two branches are related by \(z\mapsto -z\), which keeps \(x\)
fixed and sends \(y\mapsto -y\). Hence \(y_+(E)\), the value on the
upper side of the cut, is
\begin{align}
y_+(E)=\frac{1}{2}\operatorname{\textbf{Disc}}y(E)
      =\frac{1}{2}\frac{d}{dE}
        \operatorname{\textbf{Disc}}Z_{\mathrm{disk}}(E).
\end{align}
Squaring either branch gives the following,
\begin{align}
    y^2=2\tan^2 z
   =2\frac{1-\cos^2 z}{\cos^2 z}
   =\frac{2(1-x)}{x}.
\end{align}

This form displays the square-root zero at \(x=1\) and the inverse-square-root divergence at the hard edge $x=0$.

\section{Explicit derivation of the sphere four-point differential}
Write $\{j,k,\ell\}=\{2,3,4\}$, with $j$ distinguished. The recursion is
\begin{align}\label{eq:w04rec}
 \omega_{0,4}(z_1,z_2,z_3,z_4)=\sum_c\Res_{u=0}K_c(z_1,u)
 \sum_{j=2}^4\big[&B(c+u,z_j)\omega_{0,3}(c-u,z_k,z_\ell)\notag\\
 &+B(c-u,z_j)\omega_{0,3}(c+u,z_k,z_\ell)\big].
\end{align}
At $c=b_m$, both lower correlators in each term are holomorphic as functions of $u$. Since the kernel has a zero, every such residue is zero.

\subsection{Equal regular branch-point labels}
Fix $c=a_m$ and put $Z_i=z_i-a_m$. Inserting \eqref{eq:w03}, the term with the same branch-point label in $\omega_{0,3}$ has scalar bracket
\begin{equation}
 \frac{1}{{\mathcal{C}}\,u^2Z_k^2Z_\ell^2}
 \left[\frac{1}{(Z_j-u)^2}+\frac{1}{(Z_j+u)^2}\right].
\end{equation}
The common differential factor is $d u^2d z_2d z_3d z_4$. Use
\begin{align}
\begin{split}\label{eq:shortexp}
 \frac{u}{\sin^2u(Z_1^2-u^2)}
 &=\frac{1}{Z_1^2u}
 +\left(\frac{1}{Z_1^4}+\frac{1}{3Z_1^2}\right)u+O(u^3),\\
 &\frac{1}{(Z_j-u)^2}+\frac{1}{(Z_j+u)^2}
 =\frac{2}{Z_j^2}+\frac{6u^2}{Z_j^4}+O(u^4).
 \end{split}
\end{align}
For this value of $j$, the residue, divided by $\prod_{i=1}^4d z_i$, is
\begin{equation}
 \frac{1}{2{\mathcal{C}}^2Z_k^2Z_\ell^2}
 \left[\frac{6}{Z_1^2Z_j^4}
 +\frac{2}{Z_j^2}\left(\frac{1}{Z_1^4}+\frac{1}{3Z_1^2}\right)\right].
\end{equation}
Summing over the three choices of $j$ gives
\begin{equation}\label{eq:w04same}
 \frac{1}{{\mathcal{C}}^2\prod_{i=1}^4 Z_i^2}
 \left(1+3\sum_{i=1}^4\frac{1}{Z_i^2}\right).
\end{equation}

\subsection{Distinct regular branch-point labels}
If the label in \eqref{eq:w03} is $a_n\ne a_m$, its bracket is holomorphic at $u=0$. Only the $u^{-1}$ term of the kernel is needed. The two orientations in \eqref{eq:w04rec} give
\begin{equation}\label{eq:w04different}
 \frac{1}{{\mathcal{C}}^2(a_m-a_n)^2(z_1-a_m)^2(z_j-a_m)^2
 (z_k-a_n)^2(z_\ell-a_n)^2}.
\end{equation}
Introduce
\begin{equation}\label{eq:notation}
 z_{i,m}=z_i-\pi m,\qquad
 \widehat z_{i,m}=z_i-\pi\left(m+\frac12\right),\qquad
 \Delta_{mn}=m-n.
\end{equation}
Combining \eqref{eq:w04same} and \eqref{eq:w04different}, with ${\mathcal{C}}^2=8$, yields
\begin{equation}\label{eq:w04final}
\begin{aligned}
 \frac{\omega_{0,4}(z_1,z_2,z_3,z_4)}{\prod_{i=1}^4d z_i}
 ={}&\frac18\sum_{m\in\mathbb Z}
 \frac{1+3\sum_{i=1}^4z_{i,m}^{-2}}{\prod_{i=1}^4z_{i,m}^{2}}+\frac{1}{8\pi^2}\sum_{\substack{m,n\in\mathbb Z\\m\ne n}}
 \frac{1}{\Delta_{mn}^2}
 \left[\frac{1}{z_{1,m}^2z_{2,m}^2z_{3,n}^2z_{4,n}^2}\right.\\
 &\hspace{22mm}+\frac{1}{z_{1,m}^2z_{3,m}^2z_{2,n}^2z_{4,n}^2}\left.+\frac{1}{z_{1,m}^2z_{4,m}^2z_{2,n}^2z_{3,n}^2}\right].
 \end{aligned}
\end{equation}
The double sum is over ordered pairs. Relabeling the pair and the three partitions makes full permutation symmetry manifest. 
\section{Explicit derivation of the torus two-point differential}
The required recursion is
\begin{align}\label{eq:w12rec}
 \omega_{1,2}({z_1},{z_2})=\sum_c\text{Res}_{u=0}K_c({z_1},u)\big[&\omega_{0,3}(c+u,c-u,{z_2})\notag+\omega_{1,1}(c+u)B(c-u,{z_2})\notag\\
 &+B(c+u,{z_2})\omega_{1,1}(c-u)\big].
\end{align}
Unlike \eqref{eq:w04rec}, this expression contains lower correlators with poles at irregular ramification points.

\subsection{Regular-point Laurent data}
Fix $c=a_m$ and put ${Z_1}={z_1}-a_m$, ${Z_2}={z_2}-a_m$. Define the convergent sum
\begin{equation}\label{eq:H}
 H_m({z_2})=\sum_{n\ne m}\frac{1}{(a_m-a_n)^4({z_2}-a_n)^2}.
\end{equation}
The handle term follows directly from \eqref{eq:w03}:
\begin{align}
 \omega_{0,3}(a_m+u,a_m-u,{z_2})
 &=\frac{d u^2d {z_2}}{{\mathcal{C}}}
 \sum_n\frac{1}{((a_m-a_n)^2-u^2)^2({z_2}-a_n)^2}\notag\\
 &=\frac{d u^2d {z_2}}{{\mathcal{C}}}
 \left[\frac{1}{u^4{Z_2}^2}+H_m({z_2})+O(u^2)\right].\label{eq:handle}
\end{align}
{Let $F(z)$ denote the bracket in \eqref{eq:w11}, so that $\omega_{1,1}(z)=-\frac{dz}{8\mathcal{C}}F(z)$.} The function $F$ is even about every $a_m$ and every $b_m$. At a regular point its expansion is
\begin{equation}\label{eq:Fregular}
 F(a_m+u)=\frac{1}{u^4}+\frac{1}{3u^2}+\frac{17}{15}+O(u^2).
\end{equation}
The finite coefficient is worth making explicit:
\begin{align}
 \frac{17}{15}
 &=\sum_{n\ne m}\left[\frac{1}{(a_m-a_n)^4}
 +\frac{1}{3(a_m-a_n)^2}\right]
 +\sum_n\frac{1}{(a_m-b_n)^2}\notag\\
 &=\frac{1}{45}+\frac{1}{9}+1.
\end{align}
Here the last $1$ is the contribution of the entire irregular lattice.

\noindent
Using \eqref{eq:w11} and the differential pullback, the two product terms are given by,
\begin{align}\label{eq:productterms}
 &\omega_{1,1}(a_m+u)B(a_m-u,{z_2})
 +B(a_m+u,{z_2})\omega_{1,1}(a_m-u)\notag\\
 &\hspace{15mm}=\frac{d u^2d {z_2}}{8{\mathcal{C}}}F(a_m+u)
 \left[\frac{1}{({Z_2}-u)^2}+\frac{1}{({Z_2}+u)^2}\right].
\end{align}
After extracting $d u^2d {z_2}/{\mathcal{C}}$, the full bracket in \eqref{eq:w12rec} is the scalar series
\begin{align}\label{eq:J}
 J_m(u;{z_2})={}&\frac{5}{4{Z_2}^2u^4}
 +\frac{1}{u^2}\left(\frac{3}{4{Z_2}^4}+\frac{1}{12{Z_2}^2}\right)\notag\\
 &+H_m({z_2})+\frac{5}{4{Z_2}^6}+\frac{1}{4{Z_2}^4}+\frac{17}{60{Z_2}^2}
 +O(u^2).
\end{align}
To obtain this series one uses
\begin{equation}
 \frac{1}{({Z_2}-u)^2}+\frac{1}{({Z_2}+u)^2}
 =\frac{2}{{Z_2}^2}+\frac{6u^2}{{Z_2}^4}+\frac{10u^4}{{Z_2}^6}+O(u^6).
\end{equation}
The kernel factor must be expanded through $u^3$:
\begin{align}\label{eq:longkernel}
 \frac{u}{\sin^2u({Z_1}^2-u^2)}={}&\frac{1}{{Z_1}^2u}
 +\left(\frac{1}{{Z_1}^4}+\frac{1}{3{Z_1}^2}\right)u\notag\\
 &+\left(\frac{1}{{Z_1}^6}+\frac{1}{3{Z_1}^4}+\frac{1}{15{Z_1}^2}\right)u^3
 +O(u^5).
\end{align}

\subsection{The regular-point residue}
Multiplying \eqref{eq:J} by \eqref{eq:longkernel}, the coefficient of $u^{-1}$ is
\begin{align}
 \frac{\Res_{z=a_m}K_m({z_1},z)[\cdots]}{d {z_1}d {z_2}}
 =\frac{1}{2{\mathcal{C}}^2}\Bigg[&\frac{5}{4{Z_1}^6{Z_2}^2}+\frac{3}{4{Z_1}^4{Z_2}^4}
 +\frac{5}{4{Z_1}^2{Z_2}^6}\notag\\
 &+\frac{1}{2{Z_1}^4{Z_2}^2}+\frac{1}{2{Z_1}^2{Z_2}^4}
 +\frac{71}{180{Z_1}^2{Z_2}^2}+\frac{H_m({z_2})}{{Z_1}^2}\Bigg].\label{eq:regularres}
\end{align}
In particular, the lowest-pole coefficient is
\begin{equation}
 \frac{17}{60}+\frac{1}{36}+\frac{1}{12}=\frac{71}{180}.
\end{equation}
Equivalently define
\begin{equation}\label{eq:PA}
 \begin{aligned}
 P_A({Z_1},{Z_2})={}&\frac{5}{{Z_1}^6{Z_2}^2}+\frac{3}{{Z_1}^4{Z_2}^4}+\frac{5}{{Z_1}^2{Z_2}^6}\\
 &+\frac{2}{{Z_1}^4{Z_2}^2}+\frac{2}{{Z_1}^2{Z_2}^4}+\frac{71}{45{Z_1}^2{Z_2}^2}.
 \end{aligned}
\end{equation}
Then \eqref{eq:regularres} equals
\begin{equation}
 \frac{1}{8{\mathcal{C}}^2}\left[P_A({Z_1},{Z_2})+\frac{4H_m({z_2})}{{Z_1}^2}\right].
\end{equation}

\subsection{The irregular-point residue}
Now take $c=b_m$, ${Z_1}={z_1}-b_m$ and ${Z_2}={z_2}-b_m$. The handle term is holomorphic at $u=0$, since no regular point equals $b_m$. On the other hand,
\begin{equation}
 F(b_m+u)=\frac{1}{u^2}+1+O(u^2),\qquad
 \frac{u}{\cos^2u({Z_1}^2-u^2)}=\frac{u}{{Z_1}^2}+O(u^3).
\end{equation}
Thus the scalar bracket analogous to \eqref{eq:J} begins with $1/(4{Z_2}^2u^2)$. This gives
\begin{equation}\label{eq:irregularres}
 \frac{\Res_{z=b_m}K_m({z_1},z)[\cdots]}{d {z_1}d {z_2}}
 =\frac{1}{8{\mathcal{C}}^2({z_1}-b_m)^2({z_2}-b_m)^2}.
\end{equation}
The hard-edge contribution therefore enters twice: through the finite term in \eqref{eq:Fregular}, and through the direct residue \eqref{eq:irregularres}.

\subsection{Final symmetric expression}
Summing the regular and irregular residues, and using $8{\mathcal{C}}^2=64$, gives
\begin{equation}\label{eq:w12final}
\begin{aligned}
 \frac{\omega_{1,2}(z_1,z_2)}{d z_1d z_2}
 =\frac{1}{64}\Bigg[&\sum_{m\in\mathbb Z}P_A(z_{1,m},z_{2,m})\\
 &+\frac{4}{\pi^4}\sum_{\substack{m,n\in\mathbb Z\\m\ne n}}
 \frac{1}{\Delta_{mn}^4z_{1,m}^2z_{2,n}^2}+\sum_{m\in\mathbb Z}\frac{1}{\widehat{z}_{1,m}^2\widehat{z}_{2,m}^2}
 \Bigg].
 \end{aligned}
\end{equation}
The first and third terms are explicitly symmetric under $z_1\leftrightarrow z_2$. The second is symmetric after exchanging $m$ and $n$.

\section{Comparison with the bosonic organization of the sums}
The bosonic curve is
\begin{equation}
 x_{\mathrm{bos}}(z)=2\sqrt2\cos z,\qquad y_{\mathrm{bos}}(z)=\sin z,
\end{equation}
with the same $B$ and the same $\omega_{0,1}$ but only the regular ramification lattice $a_m$. Removing the irregular lattice changes the finite coefficient in \eqref{eq:Fregular} from $17/15$ to $2/15$. Consequently its version of $P_A$ has $26/45$ in place of $71/45$, and it has no final half-integer sum.

The exact difference is therefore
\begin{equation}\label{eq:difference}
 \begin{aligned}
 \omega_{1,2}-{\omega^{Bos.}_{1,2}}
 &=\frac{d z_1d z_2}{64}\left[
 \sum_m\frac{1}{z_{1,m}^2z_{2,m}^2}
 +\sum_m\frac{1}{\widehat z_{1,m}^2\widehat z_{2,m}^2}\right]\\
 &=\frac{d z_1d z_2}{64}
 \sum_{r\in\mathbb Z}\frac{1}{(z_1-\pi r/2)^2(z_2-\pi r/2)^2}.
 \end{aligned}
\end{equation}
{To compare with} the unsummed form of the bosonic expression, define
\begin{equation}
 N_A({Z_1},{Z_2})=45({Z_1}^4+{Z_2}^4)+18{Z_1}^2{Z_2}^2({Z_1}^2+{Z_2}^2)+13{Z_1}^4{Z_2}^4+27{Z_1}^2{Z_2}^2.
\end{equation}
Then the equivalent form of \eqref{eq:w12final} is
\begin{equation}\label{eq:w12paper}
\begin{aligned}
 \frac{\omega_{1,2}}{d z_1d z_2}
 ={}&\sum_m\frac{N_A(z_{1,m},z_{2,m})}{576z_{1,m}^6z_{2,m}^6}\\
 &+\sum_{\substack{m,n\in\mathbb Z\\m\ne n}}
 \left[\frac{1}{16\pi^4\Delta_{mn}^4z_{1,m}^2z_{2,n}^2}\right.\\
 &\hspace{19mm}\left.+\frac{1}{192z_{1,m}^2z_{2,m}^2}
 \left(\frac{3}{\pi^4\Delta_{mn}^4}+\frac{1}{\pi^2\Delta_{mn}^2}\right)\right]
 +\frac{1}{64}\sum_m\frac{1}{\widehat z_{1,m}^2\widehat z_{2,m}^2}.
 \end{aligned}
\end{equation}
The bosonic numerator has $4{Z_1}^4{Z_2}^4$ instead of $13{Z_1}^4{Z_2}^4$. To check the equivalence of the two organizations, use
\begin{equation}
 \sum_{n\ne m}\frac{1}{\pi^2\Delta_{mn}^2}=\frac13,
 \qquad \sum_{n\ne m}\frac{1}{\pi^4\Delta_{mn}^4}=\frac1{45}.
\end{equation}
The second piece of the double sum in \eqref{eq:w12paper} is then
\begin{equation}
 \frac{1}{480}\sum_m\frac{1}{z_{1,m}^2z_{2,m}^2},\qquad
 \frac{13}{576}+\frac{1}{480}=\frac{71}{2880}
 =\frac{1}{64}\frac{71}{45}.
\end{equation}
All displayed lattice sums are absolutely convergent away from the specified poles. The rational bidifferential is retained throughout; it has not been replaced by a periodic bidifferential.
\section{The five-point differential}
\label{sec:differential}
Set \(f_i(a)=(z_i-a)^{-2}\) and \(F_I(a)=\prod_{i\in I}f_i(a)\).
The explicit differential is
\begin{equation}
 \omega^A_{0,5}
 = -{\mathcal{C}}^{-3}\left(\prod_{i=0}^4dz_i\right)W_5 .
 \label{eq:omega5}
\end{equation}
With \(\bar I=L\setminus I\) and \(k\) the singleton outside
\(I\cup J\) in the last line, its coefficient is
\begin{align}
\begin{split}
 W_5={}&
 \sum_{a\in\Rreg}F_{L}(a)
 \left[\frac73+9\sum_i f_i(a)
  +15\sum_i f_i(a)^2+18\sum_{i<j} f_i(a)f_j(a)\right]\\
 &+\sum_{I\in P}\sum_{\substack{a,b\in\Rreg\\ a\ne b}}
 F_I(a)F_{\bar I}(b)
 \left[\frac{1+3\sum_{j\in\bar I}f_j(b)}{(a-b)^2}
  +\frac{3}{(a-b)^4}\right]\\
 &\,\,\,\,\,\,\,\,\,\,\,\,\,+\sum_{\{I,J\}\in M}
 \sum_{\substack{a,b,c\in\Rreg\\ a\ne b,\ c\ne b}}
 \frac{F_I(a) f_k(b) F_J(c)}{(a-b)^2(c-b)^2}.
 \label{eq:W5}
 \end{split}
\end{align}
The end vertices in the last line may carry the same label $a=c$. To derive \eqref{eq:W5}, expand the kernel at $a\in\Rreg$.
\begin{equation}
 \frac{2{\mathcal{C}}\,K_a(z_0,t)\,dt}{f_0(a)\,dz_0}
 =t^{-1}+A t+D t^3+O(t^5),\qquad
 A=f_0(a)+\tfrac13,\quad
 D=f_0(a)^2+\tfrac13 f_0(a)+\tfrac1{15}.
 \label{eq:K-expansion}
\end{equation}
For variables with a common label \(a\), the three- and four-point
differential coefficients are \(-F_{[3]}(a)/{\mathcal{C}}\) and
\(F_{[4]}(a)(1+3\sum_i f_i(a))/{\mathcal{C}}^2\), with \([r]\) denoting
the set of external labels of the \(r\)-point factor. In the
five-point recursion the \(B\,\omega_{0,4}\) products have a
\(1|3\) split of \(1,2,3,4\), and the
\(\omega_{0,3}\omega_{0,3}\) products have a \(2|2\) split.
Both internal orientations contribute equally. At a common
label, after factoring out \(-F_L(a)/{\mathcal{C}}^3\), this gives
\begin{equation}
 \sum_{i=1}^4
 \left[(1+3\!\!\sum_{\substack{j=1\\j\ne i}}^4 f_j(a))
           (A+3f_i(a))
       +3(D+3A f_i(a)+5 f_i(a)^2)\right]+3D .
 \label{eq:contact-expansion}
\end{equation}
This expands to the first line of \eqref{eq:W5}.
For a \(2|3\) split between labels \(a\) and \(b\), evaluate the
internal leg of the local four-point differential at the other
branch point. The leading pole and its descendant produce
\((a-b)^{-2}\) and \(3(a-b)^{-4}\), respectively. For a \(2|1|2\)
split, root the recursion at the middle vertex \(b\).
The two three-point factors evaluated there give the pair of
denominators in the last line.

\section{Five NS--NS tachyons on the sphere}
\label{appF}
We work at zero RR flux in the \(\alpha'=2\) convention, with
\(b=1\) and \(Q=2\). Let \(\omega\) be the energy of the incoming
tachyon and \(\omega_1,\ldots,\omega_4\) the outgoing energies.
They are positive in the physical channel. We write
\begin{equation}
  \mathbfcal{S}^{(0)}_{1\to4}
  =
  \delta\!\left(\omega-\sum_{j=1}^{4}\omega_j\right)
  \mathcal A^{(0)}_{1\to4,\mathrm{WS}}
  (\omega\mid\omega_1,\omega_2,\omega_3,\omega_4)
  \label{eq:type0a-five-definition}
\end{equation}
and continue the delta-stripped amplitude on the energy-conserving surface. The sphere with these external states uses the common NS sector of the type-0 theories.

\paragraph{Picture changing and the moduli integral.}
Define \(\nu_0=\omega\), \(\nu_j=\omega_j\) for \(j=1,\ldots,4\),
and signed time momenta \(e_0=\omega\), \(e_j=-\omega_j\).
The \((-1,-1)\)-picture tachyon vertex, with the \(c\bar c\) factor
omitted, is
\begin{align}
  \mathbfcal{T}_a^{[-1]} =
  g_s e^{-{\varphi}-{\bar\varphi}}
  e^{i e_a X^0} {V}_{\nu_a}.
  \label{eq:type0a-five-minus-one}
\end{align}
The time exponential and \({V}_{\nu_a}\) have chiral weights
\(-\nu_a^2/2\) and \((1+\nu_a^2)/2\), respectively. Fix the incoming
vertex and outgoing vertices \(1,4\) at \(\infty,0,1\). The remaining
outgoing vertices \(2,3\) are integrated at \(z,w\). Retain picture
\((-1,-1)\) at \(\infty,0\) and raise the vertices at \(z,w,1\) to
\((0,0)\). This uses three pairs of picture-changing operators and gives
total picture \((-2,-2)\). The \(c\bar c\) insertions at the three
fixed punctures absorb the reparametrization ghost zero modes.

For the raised outgoing vertices, write \(V_j=V_{\omega_j}\) and
\(\Lambda_j=G_{-1/2}V_j\), \(\bar\Lambda_j=\bar G_{-1/2}V_j\),
\(W_j=G_{-1/2}\bar G_{-1/2}V_j\). After extracting
\(e^{-i\omega_j X^0}\), the raised matter operator is
\begin{equation}
  U_j=W_j+\omega_j^2\psi^0\bar\psi^0 V_j
  -\omega_j\bar\psi^0\Lambda_j+\omega_j\psi^0\bar\Lambda_j.
  \label{eq:type0a-five-raised}
\end{equation}
We use the picture-changing and sphere phase conventions of~\ncite{Balthazar:2022atu}{.} The time zero mode, normalized with measure \(dx^0/(2\pi)\), yields
the delta function in \eqref{eq:type0a-five-definition}. The
nonzero modes of \(X^0\) yield
\begin{align}
  K(z,w)
  &=
  |z|^{-2\omega_1\omega_2}|w|^{-2\omega_1\omega_3}
  |1-z|^{-2\omega_2\omega_4} \notag\\
  &\qquad{}\times
  |1-w|^{-2\omega_3\omega_4}|z-w|^{-2\omega_2\omega_3}.
  \label{eq:type0a-five-kernel}
\end{align}
The resulting gauge-fixed expression is
\begin{equation}
  \mathcal A^{(0)}_{1\to4,\mathrm{WS}}
  =
  \frac{i g_s^5 C_{S^2}}{4^3}
  \int_{\mathcal M_{0,5}}^{\mathrm{reg}} d^2z\,d^2w\,
  K(z,w)
  \big\langle
    V_\omega(\infty) U_4(1) U_3(w) U_2(z) V_1(0)
  \big\rangle_{\mathrm{SL},\,\psi^0}.
  \label{eq:type0a-five-moduli}
\end{equation}
The overall \(i\) is the sphere phase and each raised vertex carries
a factor \(1/4\). We use \(d^2z=d(\Re z)\,d(\Im z)\). The integral
over labeled punctures is defined by analytic continuation at
collision divisors.

\paragraph{Liouville zero mode.}
With Liouville charges \(\alpha_a=1+i\nu_a\), the screening number for \(n\) external tachyons on the sphere is,
\begin{equation}
  s_n=Q-\sum_{a=0}^{n-1}\alpha_a
      =2-n-2i\omega,
  \qquad
  s_5=-3-2i\omega .
  \label{eq:type0a-five-screening-number}
\end{equation}
The factor of \(2\omega\) in the sum of the Liouville momenta follows from \(\nu_0=\sum_{j=1}^{n-1}\nu_j=\omega\). In the superspace screening representation, the integral over the Liouville zero mode
\({\phi_0}\) takes the form,
\begin{equation}
  \int d{\phi_0}\,
   e^{-s_5{\phi_0}-\mu_{\mathrm{bare}}\mathcal V e^{{\phi_0}}}
  =
  (\mu_{\mathrm{bare}}\mathcal V)^{s_5}\Gamma(-s_5),
  \label{eq:type0a-five-zero-mode}
\end{equation}
where \(\mathcal V\) is the screening interaction with its zero mode
removed. At an integer pole \(s_5=m\geq0\), the residue is computed
with \(m\) screenings in the free-field correlator. The three raised
vertices and \(m\) screenings supply \(3+m\) fermions in each
chirality. Their Wick contractions survive for odd \(m\). The first
allowed screening has \(m=1\), hence \(\omega=2i\). For this one-screening integral let \(x_u=u\) be the screening
position, with \((e_u,\alpha_u)=(0,1)\), and set
\((x_1,x_2,x_3,x_4)=(0,z,w,1)\).
The free-field exponent of a finite pair is given by,
\begin{equation}
  L_{ab}=-e_a e_b-\alpha_a\alpha_b.
  \label{eq:type0a-five-screening-exponent}
\end{equation}
Up to the external and zero-mode normalization, the residue integral is
\begin{equation}
  \int^{\mathrm{reg}} d^2z\,d^2w\,d^2u\,
  \prod_{\substack{a<b\\ a,b\ \mathrm{finite}}}
       |x_a-x_b|^{2L_{ab}}\,
  P(z,w,u)P(\bar z,\bar w,\bar u),
  \label{eq:type0a-five-one-screening}
\end{equation}
where the product runs over \(1,2,3,4,u\) and
\begin{equation}
  P(z,w,u)
  =
  \frac{L_{23}L_{4u}}{(z-w)(1-u)}
  -\frac{L_{24}L_{3u}}{(z-1)(w-u)}
  +\frac{L_{2u}L_{34}}{(z-u)(w-1)}.
  \label{eq:type0a-five-pfaffian}
\end{equation}
This is the Pfaffian of the chiral fermion contraction matrix with
entries \(L_{ab}/(x_a-x_b)\) on the ordered set \((2,3,4,u)\).
The antiholomorphic Pfaffian uses the same exponents \(L_{ab}\)
under energy continuation.

\paragraph{Continued screening integral.}
For generic energies we use the continued NS sphere formula of Abdalla et al.~\ncite{Abdalla:1991dz} in the region with one incoming tachyon and no matter screenings. After cosmological and external-leg renormalization the integrated correlator in that prescription is,
\begin{equation}
  \mathcal A_n^{\mathrm{CG,ren}}
  =
  \left(\frac{\partial}{\partial\mu_L}\right)^{n-3}
  \mu_L^{s_n+n-3},
  \label{eq:type0a-five-cg-general}
\end{equation}
where \(\mu_L\) is the renormalized Liouville cosmological constant.
An integrated soft tachyon inserts the cosmological operator.
For five tachyons the two such insertions differentiate the
three-point power \(s_3=s_5+2\) at fixed total energy. Explicitly,
\begin{align}
  \mathcal A_5^{\mathrm{CG,ren}}
    &=\frac{\partial^2}{\partial\mu_L^2}\mu_L^{s_5+2}
      \notag\\
    &=(s_5+2)(s_5+1)\,\mu_L^{s_5} \notag\\
    &=(1+2i\omega)(2+2i\omega)\,\mu_L^{-3-2i\omega}.
    \label{eq:type0a-five-cg-five}
\end{align}
Equation \eqref{eq:type0a-five-cg-general} supplies the analytic continuation of the integrated answer away from the integer screening.

\paragraph{Leg factors and sphere normalization.}
The NS leg in the Coulomb-gas formula contributes
\begin{equation}
  \gamma(1+i\nu_a)=\frac{\Gamma(1+i\nu_a)}{\Gamma(-i\nu_a)}
  =
  (-i\nu_a)\frac{\Gamma(1+i\nu_a)}{\Gamma(1-i\nu_a)},
  \qquad
  \gamma(x)=\frac{\Gamma(x)}{\Gamma(1-x)} .
  \label{eq:type0a-five-leg}
\end{equation}
The last gamma ratio is a phase for real \(\nu_a\). We use the
same state convention as in the three- and four-point sphere
amplitudes, absorbing these ratios and the wall-position phase
\(\mu_L^{-2i\omega}\). The real wall scale is included in the
sphere coupling normalization. In this convention the energy
dependence restored by the legs is \(\prod_{a=0}^{n-1}\nu_a\).

Let \(\kappa\) convert each extra integrated tachyon of the
renormalized screening formula into the worldsheet vertex and
measure convention. The three-point coefficient in units of
\(g_s^3 C_{S^2}\,\omega\omega_1\omega_2\) is \(i/4\).
The four-point result in the same convention is
\begin{equation}
  \mathbfcal A^{(0)}_{1\to3,\mathrm{WS}}
  =
  -\frac{i\pi}{16}\,g_s^4 C_{S^2}\,
    \omega\omega_1\omega_2\omega_3(1+2i\omega).
  \label{eq:type0a-five-four-normalization}
\end{equation}
Since \(s_4+1=-1-2i\omega\), comparison with one derivative in
\eqref{eq:type0a-five-cg-general} gives
\begin{equation}
  \frac{i}{4}\kappa(s_4+1)=-\frac{i\pi}{16}(1+2i\omega),
  \qquad \kappa=\frac{\pi}{4}.
  \label{eq:type0a-five-integrated-normalization}
\end{equation}
For five tachyons there are two extra integrated insertions,
giving the coefficient \((i/4)\kappa^2=i\pi^2/64\).
The delta-stripped amplitude is therefore
\begin{equation}
  \mathbfcal A^{(0)}_{1\to4,\mathrm{WS}}
  =
  \frac{i\pi^2}{64}\,g_s^5 C_{S^2}\,
  \omega \prod_{j=1}^4\omega_j\,
  (1+2i\omega)(2+2i\omega).
  \label{eq:type0a-five-worldsheet-result}
\end{equation}

\section{Free time-boson contractions}
\label{appD}

Put $z=z_1-z_2$ and introduce the unit-period Green function~\ncite{Polchinski:1998rq}
\begin{equation}
\mathcal{G}(z\mid\tau)
=\log\left|
  \frac{\theta_1(z\mid\tau)}{\theta_1'(0\mid\tau)}
\right|^2
-\frac{2\pi(\operatorname{Im}z)^2}{\tau_2},
\qquad
\bigl\langle X^0(z)X^0(0)\bigr\rangle
=\mathcal{G}(z\mid\tau).
\label{eq:time-boson-green}
\end{equation}
An additive constant in the Green function is fixed by the local
normal-ordering convention in \eqref{eq:time-boson-green}. Define
\begin{equation}
A=\partial_z\mathcal{G}
=\frac{\theta_1'(z\mid\tau)}{\theta_1(z\mid\tau)}
+\frac{2\pi i\,\operatorname{Im}z}{\tau_2},
\qquad
\bar A=\bar\partial_z\mathcal{G}.
\label{eq:time-boson-A}
\end{equation}
For the exponential insertions, Wick's theorem gives
\begin{equation}
\left\langle
  e^{i\omega X^0(z)}e^{-i\omega X^0(0)}
\right\rangle_X
=Z_X'(\tau)e^{\omega^2\mathcal{G}(z\mid\tau)},
\qquad
Z_X'=\frac{\mathcal{N}_X}{\sqrt{\tau_2}\,|\eta(\tau)|^2}.
\label{eq:time-boson-exponentials}
\end{equation}
The magnitude $\mathcal{N}_X=1/\sqrt{8\pi^2}$ is the usual Gaussian normalization per unit target volume at $\alpha'=2$. A common timelike continuation phase can be included in $\mathcal{N}_X$.
Let $\langle\cdot\rangle_\omega$ denote a bosonic expectation divided by the exponential correlator in \eqref{eq:time-boson-exponentials}. Then the expectation of the currents are given by,
\begin{equation}
\bigl\langle\partial X_1^0\bigr\rangle_\omega=-i\omega A,
\qquad
\bigl\langle\bar\partial X_1^0\bigr\rangle_\omega=-i\omega\bar A.
\label{eq:time-boson-single}
\end{equation}
There is also a connected mixed contraction. Away from the local coincident singularity,
\begin{equation}
\partial_z\bar\partial_z\mathcal{G}=-\frac{\pi}{\tau_2},
\qquad
\bigl\langle\partial X^0(z)\bar\partial X^0(w)\bigr\rangle_{X,\mathrm{reg}}
=\frac{\pi}{\tau_2}.
\label{eq:time-boson-mixed}
\end{equation}
The second identity differentiates at opposite endpoints, supplying the extra minus sign. With local plane normal ordering, this finite harmonic term remains at coincidence. Therefore,
\begin{equation}
\left\langle:\!\partial X_1^0\bar\partial X_1^0\!:\right\rangle_\omega
=-\omega^2 A\bar A+\frac{\pi}{\tau_2}.
\label{eq:time-boson-normal-ordered}
\end{equation}
Inserting \eqref{eq:time-boson-single} into the last two terms of (3.3) gives
\begin{equation}
i\omega\bigl\langle\partial X_1^0\bigr\rangle_\omega=\omega^2 A,
\qquad
-i\omega\bigl\langle\bar\partial X_1^0\bigr\rangle_\omega
=-\omega^2\bar A.
\label{eq:time-boson-linear-terms}
\end{equation}
The first term of (3.3) gives
$(\omega^2 A\bar A-\pi/\tau_2)V_1W_2$.
The $-\pi/\tau_2$ contribution is consequently not multiplied by $\omega^2$.

\bibliographystyle{utphysmodb}
\bibliography{REFM}

\end{document}